\documentclass[11pt]{article}
\usepackage[letterpaper,margin=1.02in]{geometry}
\usepackage[T1]{fontenc}
\usepackage{lmodern,amsmath,amssymb,amsthm,microtype,enumitem}
\usepackage[hidelinks]{hyperref}

\usepackage{tikz}
\usetikzlibrary{arrows.meta, decorations.pathreplacing}

\hypersetup{pdftitle={The Price of Universality in Prophet Inequalities}}
\newtheorem{theorem}{Theorem}
\newtheorem{lemma}[theorem]{Lemma}

\newtheorem{definition}[theorem]{Definition}
\newtheorem{calibrationclaim}{Claim}[theorem]

\theoremstyle{definition}
\newtheorem{example}{Example}
\newcommand{\E}{\mathbb E}
\newcommand{\Prob}{\mathbb P}
\newcommand{\ind}{\mathbf 1}
\newcommand{\cU}{\mathcal U}
\title{ The Price of Universality in Prophet Inequalities}
\author{
  Siddhartha Banerjee\thanks{School of Operations Research and Information Engineering, Cornell University, Ithaca, NY 14853. Email: \texttt{sbanerjee@cornell.edu}. Supported by AFOSR grant FA9550-23-1-0068.}
  \and
  Tianle Jiang\thanks{Department of Computer Science, Duke University, Durham, NC 27708-0129. Emails: \texttt{kamesh@cs.duke.edu}, \texttt{tianle.jiang@duke.edu}. Supported by NSF grant IIS-2402823.}
  \and
  Kamesh Munagala\footnotemark[2]
}
\date{}
\begin{document}
\maketitle

\begin{abstract}
In the classical prophet inequality for independent non-negative random variables, Samuel-Cahn's median threshold recovers half of the prophet's expected utility simultaneously for every arrival order and every nondecreasing utility. Viewed through this worst-case $1/2$ benchmark, universality appears free and static thresholds appear optimal.

We show that measuring universality instance by instance -- through the \emph{excess gain above $1/2$} -- reveals a sharper picture. Consider an instance where, for every fixed arrival order and every non-decreasing utility function, a dynamic program that knows both earns at least $1/2 + \delta$ of the prophet's expected utility. We prove that a \emph{single} randomized online stopping rule -- knowing only the item distributions and oblivious to both order and utility function -- earns at least a $1/2 + \delta/2$ fraction of the prophet's expected utility. 
Our rule is a novel generalization of static quantile thresholds that adapts the acceptance threshold to the set of labels of the items seen so far. For a given instance $I$, it does need as input a certified lower bound $\delta$ on the informed gain; we approximate the largest such gain, $\Delta(I)$, within a factor of $5$ in polynomial time using a LP relaxation and rounding scheme inspired by single machine scheduling. 

On the converse side, we show that being adaptive in this way matters: any rule whose decisions use only the current item's position, label, and value (even with randomization) 
does not have a bounded approximation to the excess gain objective. Finally, we show that our type of universality does carry a cost: any adaptive universal rule necessarily suffers some constant loss on $\delta$, even on a three-item instance.
\end{abstract}

\section{Introduction}
\label{sec:introduction}

In many sequential selection settings, such as filling a single position or awarding a fellowship, options arrive one by one in an arbitrary order and must be accepted or passed over on the spot. Even when everyone agrees on how to rank candidates from weakest to strongest, stakeholders (for instance, members of the selection committee) rarely agree on \emph{how much} better a standout is than a solid option. On a hiring committee, for instance, some members are content as soon as a candidate meets the bar, others care about overall quality, and still others are willing to hold out for a rare superstar; a funding panel evaluating proposals faces the same tension.

In economic terms, stakeholders share an ordinal ranking of candidate quality, while disagreeing on the cardinal utilities. Rather than committing to a single utility function -- or relying on knowing the order in which candidates arrive -- the decision-maker seeks a single robust selection policy that performs well simultaneously across all stakeholder utilities consistent with the ranking and all arrival orders of the candidates, measured against the corresponding value of the best candidate in hindsight.

Under the classical worst-case benchmark, the prophet inequality gives a remarkably simple answer. For independent nonnegative candidate qualities drawn from known distributions, Samuel-Cahn's median threshold rule sets a single fixed threshold at the median of the maximum quality~\cite{sc}. As implied by Brustle et al.~\cite[Lemma~3]{brustle2026competition}, this rule, with suitable tie breaking, recovers at least half of the prophet's expected utility simultaneously for \emph{every} nondecreasing utility function $u$ with $u(0)=0$ and \emph{every} arrival order of candidates. Strikingly, this factor of $1/2$ is the exact same worst-case guarantee achieved by an optimal backward-induction dynamic program tailored to a single known utility and a known arrival order. Viewed solely through the worst-case competitive ratio across all instances, therefore, utility- and order-universality appears completely free---and a single fixed threshold appears just as powerful as any adaptive online stopping rule.

Yet this apparent equivalence is an artifact of a coarse worst-case metric that evaluates every algorithm only on the hardest possible instances. On many specific instances $I$, an informed dynamic program that knows the arrival order and utility can strictly beat $1/2$ by an instance-dependent margin $\Delta(I) > 0$. Measuring only the universal worst-case ratio of $1/2$ neither distinguishes instances where substantial gains above $1/2$ are achievable from those where $1/2$ is tight, nor distinguishes simple fixed-threshold rules from richer adaptive stopping rules. This motivates a more nuanced, instance-wise question:
\begin{quote}
\emph{Can we measure the price of universality on each instance separately---by the fraction of the informed dynamic program's gain above $1/2$ that a single order- and utility-oblivious rule can retain---and what algorithmic structure is required to capture it?}
\end{quote}

\paragraph{Summary of contributions.} We answer both parts of this question. Measuring universality through the \emph{excess gain above $1/2$} uncovers a clean theory with four main takeaways:
\begin{itemize}
    \item \emph{Constant-factor retention via continuation envelopes (Theorem~\ref{thm:main}).} On \emph{every} instance $I$, a single randomized online stopping rule---knowing only the item distributions, and oblivious to both the arrival order and the utility---simultaneously achieves at least $1/2 + \Delta(I)/2$ of the prophet's expected utility across all fixed arrival orders and all nondecreasing utilities. Our policy  uses one continuation schedule and adapts its acceptance threshold to the set of item labels observed so far.
    \item \emph{Computing the informed gain (Theorem~\ref{thm:poly-calib}).}
The above algorithm requires (approximate) knowledge of $\Delta(I)$. For finite-support instances, we approximate $\Delta(I)$
within a factor of $5$ in polynomial time. The key idea
is to replace the informed gain by a proxy objective
that admits a structural simplification of the utility
function. This allows us to jointly relax and round
the arrival order and utility using techniques inspired
by single-machine scheduling.
    \item \emph{Why the history matters 
    (Theorem~\ref{thm:fixed-threshold}).} Even choosing a separate acceptance test for every item and every arrival position cannot approximate $\Delta(I)$ to any bounded factor. On the same instances, a rule that is adaptive in the simple sense that it remembers whether one particular item is a good approximation to $\Delta(I)$.
    \item \emph{Lower bound on price of universality (Theorem~\ref{thm:strict-loss}).} On a three-item instance, even the best adaptive universal rule retains a constant factor less than the full informed gain $\Delta(I)$.
\end{itemize}

\subsection{Model and main results}

An instance $I = (X_1,\ldots,X_n)$ consists of $n$ labeled items with independent nonnegative values drawn from known (possibly distinct) distributions, with prophet maximum $M = \max_{1\le i\le n} X_i$. A \emph{utility} is a nondecreasing function $u:[0,\infty)\to[0,\infty)$ with $u(0) = 0$. Let $\cU$ denote the class of all utilities satisfying $0 < \E[u(M)] < \infty$, and assume throughout that $\cU$ is nonempty (equivalently, $\Prob(M > 0) > 0$). In particular, $\cU$ includes every threshold indicator $v \mapsto \ind_{\{v \ge x\}}$ for targets $x > 0$ with $\Prob(M \ge x) > 0$. Items arrive sequentially in an oblivious permutation $\sigma$ of $\{1,\ldots,n\}$ fixed before the item values and any algorithmic randomness are drawn. At step $j$, the decision-maker observes the arriving item's label $i = \sigma(j)$ and realized value $X_i$, and must irrevocably accept $X_i$ (stopping the process) or reject it (continuing to step $j+1$); rejecting all items yields reward~$0$.

A \emph{universal online stopping rule} $P$ is calibrated solely from the $n$ item distributions, knowing neither the arrival permutation $\sigma$ nor the utility $u \in \cU$. At step $j$, it may base its (possibly randomized) accept/reject decision on the labels and values observed so far (and hence on which distributions remain in the pool), together with the current label $\sigma(j)$, value $X_{\sigma(j)}$, and private randomness, without knowing the future arrival order or the utility evaluating its reward. Writing $Y_P^\sigma$ for the stopped reward of a rule $P$ under order $\sigma$, a single universal policy $P$ is evaluated against $\E[u(M)]$ simultaneously across every permutation $\sigma$ and every utility $u \in \cU$.

We benchmark $P$ against an \emph{informed online dynamic program} that faces the exact same item distributions and sequential arrival process, but is told both the complete permutation $\sigma$ and the utility $u \in \cU$ before arrivals begin. Specifically, let $V_\sigma(u)$ denote the optimal expected utility achievable for the pair $(\sigma, u)$ via backward induction: upon observing $X_{\sigma(j)}$, the informed program compares $u(X_{\sigma(j)})$ against its optimal continuation value from the remaining items $\sigma(j+1),\ldots,\sigma(n)$. Thus, the sole informational advantage of the informed benchmark $V_\sigma(u)$ over the universal rule $P$ is advance knowledge of the order $\sigma$ and the utility $u$.

To compare these two benchmarks on the \emph{same fixed instance $I$}, define the informed and universal excess gains above the classical $1/2$ baseline by
\[
 \Delta(I) := \inf_{\sigma,\, u\in\cU} \frac{V_\sigma(u)}{\E[u(M)]} - \frac12,
 \qquad
 g^*(I) := \sup_P \inf_{\sigma,\, u\in\cU} \frac{\E[u(Y_P^\sigma)]}{\E[u(M)]} - \frac12.
\]
On every instance $I$, we have $0 \le g^*(I) \le \Delta(I) \le 1/2$, with the lower bound given by the median guarantee implied by~\cite[Lemma~3]{brustle2026competition}. 

\paragraph{Universal rule approximating $\Delta(I)$.} Our main theorem shows that a single universal online stopping rule always retains at least half of the informed gain $\Delta(I)$, with a sharper nonlinear guarantee that approaches full retention as $\Delta(I) \to 1/2$.

\begin{theorem}[Universal Retention of the Gain Above $1/2$]\label{thm:main}
Fix $0 \le \delta \le 1/2$. Suppose that $V_\sigma(u) \ge (1/2 + \delta)\E[u(M)]$ for every permutation $\sigma$ and every utility $u \in \cU$. Then there exists a single randomized online stopping rule $P$, independent of both $\sigma$ and $u$, such that
\[
 \E\bigl[u(Y_P^\sigma)\bigr] \ge \left(\frac12 + \Phi(\delta)\right)\E[u(M)]
 \qquad \text{for every permutation }\sigma\text{ and every }u \in \cU,
\]
where
\[
 \Phi(\delta) := \frac{\delta}{1 + \sqrt{1 - 4\delta^2}} \ge \frac{\delta}{2}.
\]
In particular, $\Delta(I)/2 \le \Phi(\Delta(I)) \le g^*(I) \le \Delta(I)$ for every instance $I$.
\end{theorem}

If the informed rule guarantees a factor $\beta = 1/2 + \delta$, our policy guarantees a factor
\[
 B := \frac{\sqrt{\beta}}{\sqrt{\beta} + \sqrt{1 - \beta}} = \frac12 + \Phi(\delta).
\]
As $\delta$ increases from $0$ to $1/2$, the retained fraction $\Phi(\delta)/\delta$ increases smoothly from $1/2$ to~$1$; in particular, a perfect informed guarantee ($\beta = 1$) implies a perfect universal guarantee ($B = 1$).

The main contribution in proving Theorem~\ref{thm:main} is a new class of stopping rules---the \emph{Continuation-Envelope Policies}, detailed in Section~\ref{sec:overview}---that adaptively generalize static quantile thresholds. Rather than fixing thresholds in advance, the policy uses the unordered set of earlier item labels (but not their realized values) to adjust its acceptance cutoff as items arrive.

\paragraph{Estimating $\Delta(I)$ efficiently.} The universal stopping rule proving Theorem~\ref{thm:main} requires knowledge of $\Delta(I)$ or a good lower bound for it.  For finite-support instances given explicitly with rational probabilities, we give a deterministic polynomial-time algorithm  that computes a $d \in [\Delta(I)/5, \Delta(I)]$. We prove the following theorem in Section~\ref{app:poly-calib}.

\begin{theorem}[Polynomial-Time Approximation of $\Delta(I)$]\label{thm:poly-calib}
Suppose $I = (X_1, \dots, X_n)$ consists of independent nonnegative random variables with explicitly given finite supports (with distinct support values supplied in sorted order) and rational probabilities, with $\mathbb{P}(M > 0) > 0$. There is a deterministic algorithm, running in time polynomial in the binary input length, that outputs  a rational number $d$ satisfying $\Delta(I)/5 \le d \le \Delta(I)$. 

Consequently, the policy proving Theorem~\ref{thm:main} guarantees at least $(1/2 + \Delta(I)/10)\,\mathbb{E}[u(M)]$ simultaneously for every permutation $\sigma$ and every utility $u \in \mathcal{U}$. Its acceptance probabilities are rational and computable in polynomial time at each arrival for explicit finite-support instances with rational support values and rational probabilities.
\end{theorem}

The running time has no dependence on $1/\Delta(I)$: the algorithm delivers a multiplicative approximation even when $\Delta(I)$ is exponentially small in the input length. The non-trivial aspect of this result is that it performs a sequence of reductions to construct a polynomial-size linear program inspired by single-machine completion time scheduling~\cite{HallSchulzShmoysWein1997,Potts1980} that jointly optimizes the utility and orderings, and then rounds the order and utility simultaneously while preserving the excess above~$1/2$ up to a constant factor. This joint relaxation-and-rounding approach based on scheduling theory may be of independent interest in other online stopping problems.

\paragraph{Impossibility results.} A next natural question is whether the dependence on earlier labels in the policy in Theorem~\ref{thm:main} is necessary.  Could a \emph{history-independent} rule---specifying an acceptance test for each label at each arrival position in advance, independent of the preceding labels---achieve a similar guarantee? Formally, such a policy uses the entire instance to draw a random table of tests: if item $i$ arrives in position $t$ and the policy is still searching, it applies the test at $(t,i)$ to the item's value. The tests may be arbitrary functions of value and may share all their randomness. This class encompasses randomized fixed thresholds, position-dependent thresholds, and item-specific thresholds, as well as the option of always accepting the last item.

\begin{theorem}[Impossibility for History-Independent Policies; proved in Appendix~\ref{sec:fixed-threshold}]\label{thm:fixed-threshold}
There is a sequence of instances $I_m$ on which a single adaptive rule earns a $1-o(1)$ fraction of the prophet's expected utility for every arrival order and every utility in $\cU$, while every random table of acceptance tests has worst-case ratio at most $1/2+o(1)$ as $m\to\infty$.
\end{theorem}
Thus $\Delta(I_m)\to 1/2$, while even the best such table retains a vanishing fraction of $\Delta(I_m)$. Our proof shows a class of instances where a separate test for each position and item does not suffice, while one bit of history --- whether a certain label has appeared --- suffices.

Finally, we ask whether an adaptive universal rule can avoid any loss on $\Delta(I)$ altogether. Even on three-item instances, a substantial constant-factor loss is unavoidable.

\begin{theorem}[Lower Bound on Approximation;  proved in Appendix~\ref{sec:strict-loss}]\label{thm:strict-loss}
There is a family of three-item instances $I_\varepsilon$ ($\varepsilon \in (0, 1/2)$) for which
\[
 \lim_{\varepsilon \downarrow 0} \left(\frac12 + \Delta(I_\varepsilon)\right) = \frac{1}{\sqrt{2}} \approx 0.7071,
 \qquad
 \lim_{\varepsilon \downarrow 0} \left(\frac12 + g^*(I_\varepsilon)\right) = \frac23 \approx 0.6667.
\]
Consequently, any universal constant $c$ satisfying $g^*(I) \ge c\,\Delta(I)$ on every instance must satisfy
$
 c \le (1 + \sqrt{2})/3 \approx 0.8047,
 $ equivalently, any $K$ satisfying $g^*(I) \ge \Delta(I)/K$ must satisfy $K \ge 3(\sqrt{2} - 1) \approx 1.2426$.
\end{theorem}

\begin{figure}[t]
\centering
\begin{tikzpicture}[
    >=Latex,
    font=\footnotesize,
    x=15.0cm, y=15.0cm
]
    \pgfmathsetmacro{\dQ}{1/sqrt(2)-0.5}
    \pgfmathsetmacro{\gQ}{1/6}

    \fill[gray!14]
        (0,0) -- (0,0.5) -- (0.5,0.5)
        -- (\dQ,\dQ) -- (\dQ,\gQ) -- cycle;
    \fill[red!18, fill opacity=0.45]
        (0,0) -- (\dQ,\gQ) -- (\dQ,\dQ) -- cycle;

    \fill[blue!9] (0,0)
        -- plot[domain=0:90, samples=80, variable=\t]
           ({0.5*sin(\t)}, {0.5*tan(\t/2)})
        -- (0.5,0) -- cycle;

    \draw[gray!45, dotted]
        (0,0.5) -- (0.5,0.5) -- (0.5,0);

    \draw[->, thick] (0,0) -- (0.525,0);
    \draw[->, thick] (0,0) -- (0,0.525);

    \node[below=21pt] at (0.25,0)
        {informed-gain lower bound $\delta$};
    \node[rotate=90] at (-0.068,0.25)
        {retained gain $c\delta$};

    \draw[black!35, densely dashed]
        (0,0) -- (\dQ,\dQ);
    \draw[black!75, thick]
        (\dQ,\dQ) -- (0.5,0.5);

    \draw[red!75!black, dashed, thick]
        (0,0) -- (\dQ,\gQ);
    \draw[red!65!black, densely dotted]
        (\dQ,\gQ) -- (\dQ,\dQ);

    \draw[gray!55, densely dotted]
        (\dQ,0) -- (\dQ,\gQ);
    \draw[gray!55, densely dotted]
        (0,\gQ) -- (\dQ,\gQ);

    \draw[blue!55!black, dashed, thick]
        (0,0) -- (0.5,0.25);
    \draw[blue!70!black, very thick]
        plot[domain=0:90, samples=80, variable=\t]
            ({0.5*sin(\t)}, {0.5*tan(\t/2)});

    \node[fill=red!75!black, draw=red!75!black,
          rotate=45, inner sep=2.0pt]
        (Q) at (\dQ,\gQ) {};
    \fill[blue!70!black] (0.5,0.5) circle (2.2pt);
    \node[fill=orange!85!black, draw=orange!70!black,
          inner sep=2.3pt]
        (T3) at (0.5,0) {};

    \node[below left=2pt] at (0,0) {$0$};

    \draw (\dQ,-0.008) -- (\dQ,0.008);
    \node[below=3pt, font=\scriptsize] at (\dQ,-0.004)
        {$\tfrac{1}{\sqrt{2}}{-}\tfrac12$};

    \draw (0.5,-0.008) -- (0.5,0.008);
    \node[below=3pt] at (0.5,-0.004) {$\tfrac12$};

    \draw (-0.008,\gQ) -- (0.008,\gQ);
    \node[left=3pt] at (-0.004,\gQ) {$\tfrac16$};

    \draw (-0.008,0.25) -- (0.008,0.25);
    \node[left=3pt] at (-0.004,0.25) {$\tfrac14$};

    \draw (-0.008,0.5) -- (0.008,0.5);
    \node[left=3pt] at (-0.004,0.5) {$\tfrac12$};

    \node[anchor=north west, align=left,
          gray!80!black, font=\scriptsize]
        at (0.018,0.488) {
        \textbf{Impossible region}\\
        Cannot exceed the informed gain
    };

    \node[anchor=north west, align=left,
          red!75!black, font=\scriptsize,
          fill=white, fill opacity=0.88, text opacity=1,
          draw=red!35, rounded corners=2pt, inner sep=3pt]
        (T4box) at (0.018,0.365) {
        \textbf{Thm.~\ref{thm:strict-loss}: Loss is unavoidable}\\
        $c\le (1+\sqrt{2})/3\approx 0.805$
    };
    \draw[->, red!75!black, thick]
        (T4box.south) -- (0.16,0.145);

    \node[rotate=45, black!75, font=\scriptsize]
        at (0.362,0.382)
        {full retention ($c=1$)};

    \node[rotate=42, align=center,
          black!65, font=\scriptsize]
        at (0.345,0.275) {
        \textbf{Open gap}\\
        Optimal guarantee unknown
    };

    \node[align=center, blue!60!black, font=\scriptsize]
        at (0.358,0.072) {
        \textbf{Guaranteed by}\\
        \textbf{Thm.~\ref{thm:main}}
    };

    \node[anchor=west, black!80, font=\scriptsize]
        (perf) at (0.545,0.500)
        {perfect retention $(\tfrac12,\tfrac12)$};
    \draw[->, black!70]
        (perf.west) -- (0.508,0.500);

    \node[anchor=west, blue!70!black, font=\scriptsize]
        (phicall) at (0.545,0.375)
        {nonlinear bound $\Phi(\delta)$};
    \draw[->, blue!70!black]
        (phicall.west) -- (0.48,0.375);

    \node[anchor=west, blue!55!black, font=\scriptsize]
        (lincall) at (0.545,0.250)
        {half retention $\delta/2$};
    \draw[->, blue!55!black]
        (lincall.west) -- (0.505,0.250);

    \node[anchor=west, orange!75!black,
          font=\scriptsize, align=left]
        (t3call) at (0.545,0.082) {
        \textbf{Thm.~\ref{thm:fixed-threshold}:}
        History-independent\\
        rules can lose the entire gain
    };
    \draw[->, orange!80!black, thick]
        (t3call.west) -- (0.506,0.008);

\end{tikzpicture}
\caption{Landscape of our guarantees for retaining the informed
gain above $1/2$.}
\label{fig:landscape}
\end{figure}
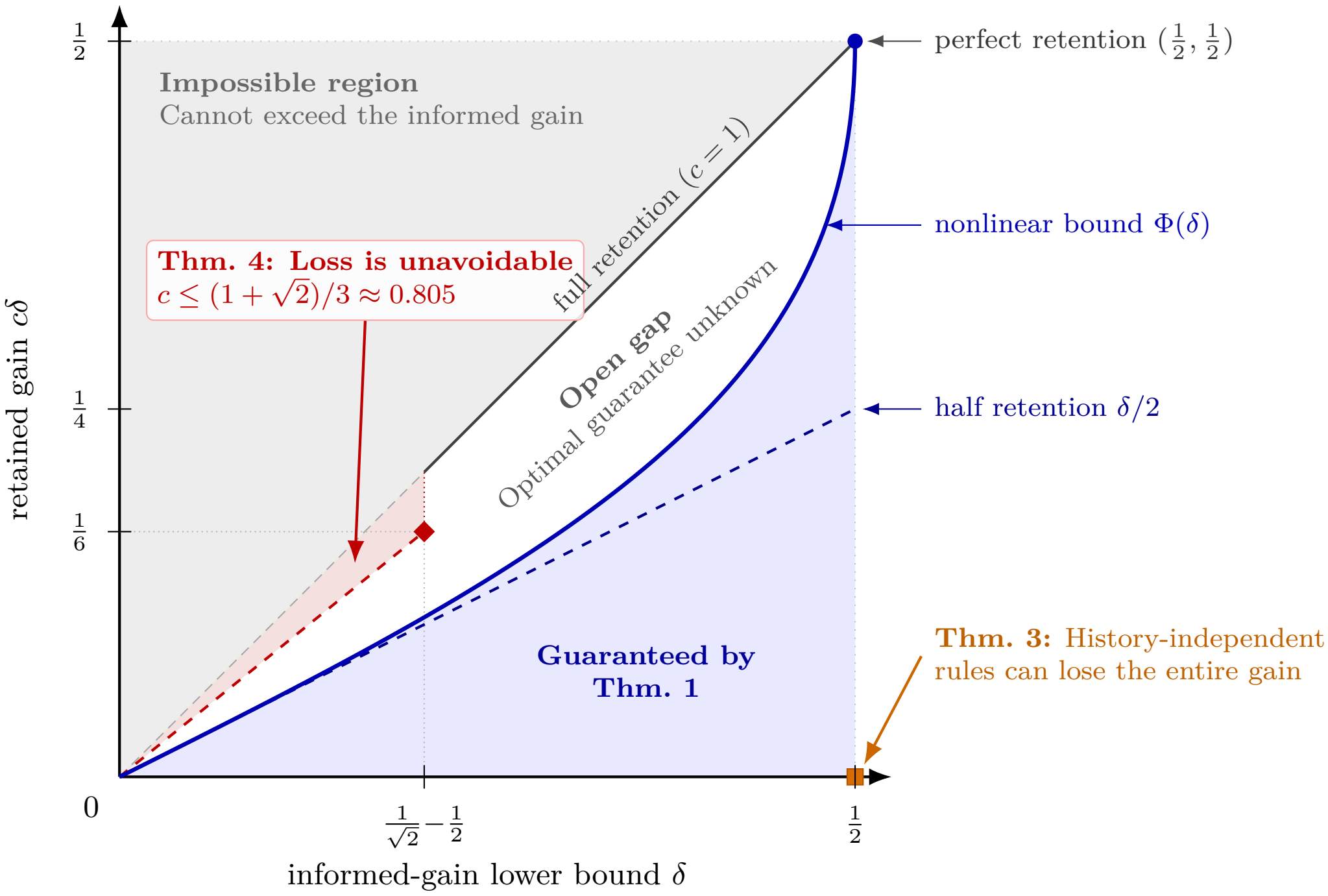

Figure~\ref{fig:landscape} summarizes the quantitative landscape
of our results. For each lower bound $\delta$ on the informed
gain, we consider how large a fraction $c$ of the informed gain
can be retained uniformly over all instances with
$\Delta(I)\ge\delta$, i.e., how large $c$ can be such that
$g^*(I)\ge c\Delta(I)$ on all such instances.
We plot $c\delta$ on the vertical axis so that full retention
lies on the diagonal and retaining half of the informed gain
corresponds to the dashed blue line.
Since $\Phi(\delta)/\delta$ is nondecreasing in $\delta$,
Theorem~\ref{thm:main} guarantees a retained fraction of at least
$\Phi(\delta)/\delta$ whenever $\Delta(I)\ge\delta$ (the solid
blue curve).
Conversely, Theorem~\ref{thm:strict-loss} shows that even an
adaptive universal rule cannot always retain more than a
$(1+\sqrt{2})/3$ fraction of the informed gain, ruling out
the red region for $\delta<1/\sqrt{2}-1/2$.
The unshaded region represents the gap in our understanding
of the optimal guarantee.
Finally, Theorem~\ref{thm:fixed-threshold} shows that
history-independent rules can lose nearly the entire informed
gain even as $\Delta(I)\to 1/2$ (the orange point).

Strikingly, neither source of uncertainty---utility or order---costs anything on its own under our benchmark. When the utility $u$ is known in advance, the target-based rule of Chen, Sun, and Tang~\cite[Lemma~3.1]{targets} applied to the transformed rewards $u(X_i)$ earns at least $\min_\sigma V_\sigma(u)$ in every arrival order. Conversely, when the arrival order $\sigma$ is known in advance, the type-coverage duality of Jiang, Ma, and Zhang~\cite[Section~2.1]{jiang2026tightness} (see also Lemma~\ref{lem:minimax} in Section~\ref{sec:tail-preliminaries}) produces a single randomized rule for that order with ratio at least $\inf_{u \in \cU} V_\sigma(u)/\E[u(M)]$ for every utility, again with zero loss. The  loss in Theorem~\ref{thm:strict-loss} therefore arises solely from the \emph{interaction} between unknown arrival orders and unknown utilities---a conflict that Theorem~\ref{thm:main} resolves up to a constant factor on the excess gain. 

We note that although each source of uncertainty alone incurs zero loss, achieving even a constant share of $\Delta(I)$ under both simultaneously is far from automatic. Joint universality must withstand an adversary that \emph{correlates} the arrival order with the quality target (as in Theorem~\ref{thm:strict-loss}), preventing the single-uncertainty arguments of~\cite{targets,jiang2026tightness}  from composing. Moreover, because Theorem~\ref{thm:main} preserves a constant share of the \emph{excess} above $1/2$ uniformly as $\Delta(I) \to 0$, hedging across specialized rules fails: any rule  dipping below $1/2$ by a fixed amount on some $(\sigma, u)$ swamps small values of $\Delta(I)$. This motivates the class of label-adaptive policies we construct. 

\subsection{The continuation-envelope policy and proof overview for Theorem~\ref{thm:main}}
\label{sec:overview}
Our main algorithmic contribution is the \emph{Continuation-Envelope Policy}---a new class of label-adaptive stopping rules that generalizes static quantile thresholds by adjusting its acceptance cutoff to the unordered set of item labels seen so far (without conditioning on earlier realized values). 

First, to guarantee the factor $B$ simultaneously for every nondecreasing utility $u \in \mathcal{U}$, it suffices to achieve the tail-probability bound $\Prob(Y_P^\sigma \ge x) \ge B \cdot \Prob(M \ge x)$ at every positive quality target~$x$. Now, two competing pressures shape the rule:
\begin{enumerate}[label=(\arabic*)]
    \item \emph{Upper (rare) targets:} Here the main hazard is stopping too early on a mediocre item and missing a rare prize later. Protecting these targets requires keeping the policy's \emph{continuation probability} (the probability of still searching) sufficiently \emph{large}.
    \item \emph{Lower (likely) targets:} Here the main hazard is waiting too long until the remaining items have little chance of reaching $x$. Protecting these targets requires keeping the continuation probability sufficiently \emph{small} as good items pass by.
\end{enumerate}

 For each set $S$ of seen labels, we prescribe a continuation probability $R(S)$, and at each arriving item~$i$ the policy spends its stopping probability $R(S) - R(S \cup \{i\})$ on the highest values of $X_i$. Imagine applying these acceptance tests to every item even after the policy stops, calling an item \emph{eligible} if it passes its test. Given any admissible vector of eligibility goals $(b_x)$, we ask that at least one eligible item have value at least~$x$ with probability at least $b_x$. Whenever the policy is still searching after~$S$ and no remaining item has value at least~$x$, no eligible item has value at least~$x$; for each~$x$, the probability of this failure event puts a simple necessary upper bound on $R(S)$, and we define $R(S)$ to be the largest continuation probability satisfying every such bound simultaneously. To balance both kinds of targets, our eventual choice of $b_x$ preserves the entire chance $\Prob(M \ge x)$ on rare prizes while settling for less on likely ones.

The heart of the proof separates \emph{how} to design a continuation schedule meeting a given set of quality goals from \emph{which} goals balance both kinds of targets to recover $\Delta(I)$. Three steps turn this continuation envelope into Theorem~\ref{thm:main}:
\begin{itemize}
    \item \emph{From continuation to eligibility (Section~\ref{subsec:eligible-prefix}).} For \emph{any} admissible choice of goals $(b_x)$, the target putting the tightest limit on $R(S)$ can only move down as items arrive. For any given~$x$, this identifies a single prefix determining the probability of seeing no eligible item of value at least~$x$. This step is the crux of our proof: it shows that the necessary bounds defining $R(S)$ are already \emph{sufficient} to meet every goal $b_x$ simultaneously, in every arrival order.
    \item \emph{From eligibility to acceptance (Section~\ref{subsec:first-eligible}).} For a likely target $x$, the danger is that the policy takes an eligible item below $x$ and misses a later one above it. We bound this loss by comparing the probability that the \emph{first} eligible item has value at least $x$ with the probability that \emph{some} eligible item has value at least $x$. For a rare target, every item of value at least $x$ qualifies, so the question is whether we wait long enough to see it.
    \item \emph{Comparing the continuation probabilities (Section~\ref{sec:gain}).} We compare against an order-aware rule from Lemma~\ref{lem:minimax}, which achieves factor $\beta=1/2+\delta$ at every target, since by assumption the order and utility aware dynamic program achieves this guarantee. We use the informed rule's continuation probabilities to give a lower bound on the probability that our policy is still searching after each prefix. Combined with the previous bounds, this completes the proof. 
\end{itemize}

Interestingly, our approach yields a class of policies for different choices of $b_x$. For a simple capped choice, we show in Appendix~\ref{app:samuel-cahn} that it recovers (under mild assumptions) the static median rule  of Samuel-Cahn~\cite{sc}. Hence, our policy can be rightly viewed as an adaptive generalization of quantile threshold policies that enables  universal approximations to gain over $1/2$.

\paragraph{Roadmap.} Section~\ref{sec:tail-preliminaries} translates both our policy's goal and the informed guarantee into bounds on the probability of clearing each target. Sections~\ref{sec:policy}--\ref{sec:gain} prove Theorem~\ref{thm:main} for finite supports and $\beta<1$, with an explicit stopping rule. Appendix~\ref{sec:general} handles the endpoint $\beta=1$ and extends Theorem~\ref{thm:main} to arbitrary nonnegative distributions by compactness. Section~\ref{app:poly-calib} shows how to compute a constant-factor lower bound on $\Delta(I)$ in polynomial time for explicit finite-support instances. Finally, Appendices~\ref{sec:fixed-threshold} and~\ref{sec:strict-loss} show why the history matters and prove the three-item lower bound, respectively. 

\subsection{Related work}

\paragraph{Fixed thresholds, stochastic dominance, and nonlinear utilities.}
The classical prophet inequality of Krengel and Sucheston (with the tight constant credited to Garling)~\cite{krengel1977semiamarts} shows that an online stopping rule can always recover at least half of the prophet's expected maximum, and Samuel-Cahn~\cite{sc} showed that a single fixed threshold at the median of the maximum attains this bound. For linear expected reward, entire intervals of fixed thresholds achieve $1/2$---including the half-mean and balanced-surplus rules unified by Zhang~\cite{zhang2026threshold}---and Goldenshluger, Malinovsky, and Zeevi~\cite{goldenshluger2026optimal} determine sharp single-threshold guarantees in the i.i.d.\ setting.

Moving from linear expectation to arbitrary increasing utilities relies on approximate first-order stochastic dominance: bounding the probability of clearing every quality target simultaneously transfers automatically to every $u \in \cU$. This distributional viewpoint appears in Correa, Saona, and Ziliotto~\cite{correa2021blind} for the random-order prophet-secretary problem, in Brustle et al.~\cite{brustle2026competition} for competition complexity, and in Ezra~\cite{ezra} for sample-based thresholds. In particular, the universal $1/2$ baseline for the median rule follows from~\cite[Lemma~3]{brustle2026competition}. 
At the same time, Theorem~\ref{thm:fixed-threshold} reveals a sharp departure from the classical $1/2$ regime: even a separate randomized acceptance test for each position and label can miss nearly all of the gain $\Delta(I)$ above $1/2$. In a complementary direction on nonlinear objectives, the work of~\cite{halpern2026welfare} studies i.i.d.\ prophet inequalities under $p$-mean welfare across agents' expected utilities; whereas their objective aggregates across agents, ours applies an arbitrary increasing utility $u \in \cU$ ex post to the stopped reward simultaneously for all $u$.

\paragraph{The online optimum and approximating the advantage over $1/2$.}
A prominent line of work benchmarks order-oblivious stopping rules directly against the optimal order-aware dynamic program rather than the offline prophet. Ezra, Feldman, Gravin, and Tang~\cite{order} introduced the \emph{order-competitive ratio}, proving for single-choice linear rewards that deterministic order-oblivious rules achieve $(\sqrt{5}-1)/2 \approx 0.618$ of the order-aware optimum; Chen, Sun, and Tang~\cite{targets} strictly improved this ratio via randomization (unified in~\cite{chen2026order}).

 We measure the loss on the \emph{gain above $1/2$} rather than on the full ratio. A constant fraction $c < 1$ of $1/2 + \Delta(I)$ can fall below $1/2$ whenever $\Delta(I)$ is small, whereas the median rule preserves $1/2$ while potentially missing the entire gain (for instance, on one item uniform on $[1,2]$ followed by $0$, an informed rule always takes the positive item, whereas the median threshold $3/2$ clears target~$1$ only half the time). This measure follows the ``advantage over a baseline'' perspective studied in combinatorial optimization by H{\aa}stad and Venkatesh~\cite{hastad2004advantage} (for linear equations mod~$2$) and Charikar and Wirth~\cite{charikar2004maximizing} (for Max-Cut and quadratic maximization). Theorem~\ref{thm:strict-loss} shows that some loss is unavoidable on a three-item instance, while Theorem~\ref{thm:main} gives one schedule that retains at least $\Delta(I)/2$ on every instance.

\paragraph{Beyond-worst-case prophet inequalities and arrival-order models.}
Several recent frameworks move beyond the classical $1/2$ barrier by relaxing the arrival order---as in the random-order prophet-secretary model~\cite{esfandiari2017prophet,ehsani2018prophet}---or by assuming structural properties that separate an instance from worst-case hardness, such as removing a few items before their values are drawn~\cite{liu2021variable} in the random-order model, bounding the relative variance of the maximum~\cite{loiseau2026refined}, or a robust competitive ratio across two  availability rates~\cite{itcs}. 
Our instance-wise benchmark takes a complementary, parameter-free perspective: rather than restricting the arrival order or imposing a specific distributional condition, Theorem~\ref{thm:main} automatically captures a constant share of whatever gain above $1/2$ an informed dynamic program can achieve on the instance at hand. As in the classical Bayesian prophet model (in contrast to sample-based settings~\cite{rubinstein2020samples}), our policy uses distributional knowledge under an oblivious arrival order.

\paragraph{Continuation probabilities and upper-tail implementation.}
Converting a prescribed schedule of continuation probabilities into conditional acceptance probabilities is standard in the magician and online contention resolution literature~\cite{alaei,lee-singla}, and spending that stopping probability on the highest realizations of the arriving item is the upper-tail principle behind Jiang, Ma, and Zhang's dual simplification~\cite{jiang2026tightness}. Our main contribution is the policy class itself: as outlined in Section~\ref{sec:overview}, the Continuation-Envelope Policy is a new adaptive generalization of quantile threshold rules whose decisions depend only on the set of seen labels. 
Similarly, prior work studies when to switch between two thresholds~\cite{ezra-garbuz} or how to set thresholds that decrease over time~\cite{correa2021blind}. We work backward: the eligibility goals~$b_x$ we want at each quality level tell us how often the policy can afford to keep looking after seeing any set of labels. Choosing the largest continuation probability consistent with every level forces the tightest constraint to decrease as items arrive, turning simple necessary bounds into sufficient guarantees across all quality levels and all arrival orders.

\section{Preliminaries: Target Rewards and Tail Probabilities}\label{sec:tail-preliminaries}
Throughout Sections~\ref{sec:tail-preliminaries}--\ref{sec:gain}, we assume that the items have finite support. In Sections~\ref{sec:policy}--\ref{sec:gain}, we give the stopping rule explicitly and prove Theorem~\ref{thm:main} for $\beta<1$. Appendix~\ref{sec:general} handles $\beta=1$ and extends the result to arbitrary nonnegative distributions, including continuous distributions. In this section, we define the notion of a target reward, and then show how to dispense with utilities via focusing on tail probabilities of the prophet above a target.

\subsection{Notation and target rewards}
Recall the setup and hypothesis of Theorem~\ref{thm:main}. We are given a fixed instance of $n$ independent nonnegative items $X_1,\ldots,X_n$ with known distributions and maximum $M = \max_i X_i$, and $\cU$ is the class of all nondecreasing utilities $u:[0,\infty)\to[0,\infty)$ with $u(0) = 0$ and $0 < \E[u(M)] < \infty$. The parameter $\delta \in [0,1/2]$ is the excess gain guaranteed by the informed benchmark: for every fixed arrival order $\sigma$ and every utility $u \in \cU$, the optimal dynamic program told both $\sigma$ and $u$ earns at least $\beta\,\E[u(M)]$, where
\[
 \beta := \frac12 + \delta \in \left[\frac12,1\right].
\]
Our goal is to construct a single randomized \emph{online stopping rule} $P$ that is oblivious to both the arrival order $\sigma$ and the utility $u$, yet earns at least $B \cdot \E[u(M)]$ for all $\sigma$ and $u \in \cU$ simultaneously, where
\[
 B = \frac{\sqrt{\beta}}{\sqrt{\beta} + \sqrt{1 - \beta}} = \frac12 + \Phi(\delta).
\]

Because each $X_i$ has finite support, let $\mathcal{X}$ be the finite set of all strictly positive values appearing in the support of at least one $X_i$; we call each $x \in \mathcal{X}$ a \emph{target}. For every target $x \in \mathcal{X}$ and item $i$, write
\[
 p_i(x) := \Prob(X_i \ge x), \qquad
 z_x := \Prob(M \ge x) > 0.
\]
By independence across items, $1 - z_x = \prod_{i=1}^n (1 - p_i(x))$.

\subsection{From utilities to tail probabilities}
Our first observation reduces the problem of competing across \emph{all} nondecreasing utilities $u \in \cU$ to approximating the prophet's tail probabilities $\Prob(M \ge x)$ simultaneously at every target $x \in \mathcal{X}$. Brustle et al.~\cite[Lemma~3]{brustle2026competition} use the same tail comparison to analyze threshold rules.

The reason this comparison works for every $u\in\cU$ is that, on a finite support, each such utility is a nonnegative sum of target indicators. Write $\mathcal X=\{x_1,\ldots,x_m\}$ with $0=x_0<x_1<\cdots<x_m$. For every possible reward $v\in\{0,x_1,\ldots,x_m\}$, we have
\begin{equation}
 u(v) = \sum_{a=1}^m \bigl(u(x_a) - u(x_{a-1})\bigr)\ind_{\{v \ge x_a\}}.
 \label{eq:telescope}
\end{equation}
Each increment $u(x_a)-u(x_{a-1})$ is nonnegative.

\begin{lemma}[Reduction to Target Tail Probabilities; Proved in Appendix~\ref{app:tail-preliminaries}] \label{lem:targets-to-utilities}
Fix any stopping rule $P$, any arrival permutation $\sigma$, and any factor $\gamma \in [0,1]$. Then
\[
 \E\bigl[u(Y_P^\sigma)\bigr] \ge \gamma\,\E\bigl[u(M)\bigr]
 \qquad \text{for every } u \in \cU
\]
if and only if
\[
 \Prob(Y_P^\sigma \ge x) \ge \gamma z_x
 \qquad \text{for every target } x \in \mathcal{X}.
\]
In particular, a single oblivious rule $P$ attains factor $\gamma$ simultaneously across all arrival orders and all utilities in $\cU$ if and only if it attains $\Prob(Y_P^\sigma \ge x) \ge \gamma z_x$ for every permutation $\sigma$ and every target $x \in \mathcal{X}$.
\end{lemma}

\subsection{Removing utilities from the order-aware dynamic program}\label{subsec:minimax}
Even for a fixed arrival order $\sigma$, the hypothesis of Theorem~\ref{thm:main} only guarantees a separate informed dynamic program for each individual utility $u \in \cU$. We now show that this implies a \emph{single} order-aware rule $P^\star_\sigma$ whose tail probabilities approximate the prophet's for every target.

The following lemma follows from the single-selection case of the
type-coverage duality in~\cite[Section~2.1]{jiang2026tightness}.
We give a direct minimax proof in Appendix~\ref{app:tail-preliminaries}.

\begin{lemma}[Simultaneous Comparison Rule for a Known Order~\cite{jiang2026tightness}]\label{lem:minimax}
Fix a permutation $\sigma$ and suppose $V_\sigma(u)\ge\beta\,\E[u(M)]$ for every $u\in\cU$. Then there exists a randomized online stopping rule $P^\star_\sigma$ (which may depend on $\sigma$, but not on the utility or target) such that
\[
 \Prob(Y_{P^\star_\sigma}^\sigma \ge x) \ge \beta z_x \qquad \text{for every target } x \in \mathcal{X}.
\]
\end{lemma}

Together, Lemmas~\ref{lem:targets-to-utilities} and~\ref{lem:minimax} let us work with target probabilities on both sides. Our goal is one rule $P$ with $\Prob(Y_P^\sigma \ge x)\ge Bz_x$ for every order $\sigma$ and target $x$. To prove this, we use the order-aware comparison rule $P^\star_\sigma$, which, for each target $x$, obtains a value at least $x$ with probability at least $\beta z_x$ in order $\sigma$.

\section{The Continuation Envelope Policy}\label{sec:policy}

We now build towards our policy. For a given probability of stopping at an item, accepting its highest realizations maximizes the chance of clearing every target at that step. The design question is therefore when to stop. For any stopping rule and any fixed arrival order, we define its \emph{continuation probability} after a prefix of arrivals to be the unconditional probability that it has not stopped on any item in that prefix---that is, that it rejects every item seen so far and is still searching when the next item arrives (with continuation probability~$1$ before the first arrival).

Recall that $p_i(x)=\Prob(X_i\ge x)$ is the probability that item $i$ has value at least $x$.

\begin{lemma}[Continuation probabilities and target rewards]\label{lem:continuation-tail}
Fix stopping rule $Q$, arrival order $\sigma$, and target $x\in\mathcal X$. Let $C_{j-1}$ be the continuation probability of $Q$ when item $\sigma(j)$ arrives. Then
\begin{equation}
 \Prob(Y_Q^\sigma\ge x)\le \sum_{j=1}^n C_{j-1} \cdot p_{\sigma(j)}(x).
 \label{eq:continuation-tail}
\end{equation}
Equality holds if $Q$ accepts every value at least $x$ whenever it is still searching.
\end{lemma}
\begin{proof}
To select a value at least $x$ at step $j$, the rule must reach that step and the arriving item must have value at least $x$. Reaching step $j$ depends only on the preceding items and the rule's private randomness, so it is independent of $X_{\sigma(j)}$. The probability that both events occur is therefore $C_{j-1} \cdot p_{\sigma(j)}(x)$. This is an upper bound on the probability of selecting a value at least $x$ at step $j$, and it is exact if the rule accepts every such value when reached. Summing over the disjoint events of selecting such a value at each step proves the claim.
\end{proof}

Suppose only the item in position $j$ can have a  value at least $x$. Then the prophet obtains a value at least $x$ with probability $p_{\sigma(j)}(x)$. A rule that accepts every such value whenever it is still searching does so with probability $C_{j-1}\cdot p_{\sigma(j)}(x)$. To do well on a rare high value that might arrive late, our policy must therefore do more than accept it when it appears: it must keep searching long enough to see it.

\paragraph{Our Policy.} Our universal policy $P$ is driven by a \emph{continuation schedule} $R(S) \in (0,1]$, defined below for every subset $S \subseteq \{1,\ldots,n\}$ of item labels. It prescribes the exact continuation probability after observing the items in $S$, depending only on the unordered set $S$ and not on the order in which its items arrived.

\begin{quote}
\textbf{The Universal Stopping Rule $P$:}
Maintain the unordered set $S$ of item labels seen so far, starting from $S=\varnothing$. When the next item $i\notin S$ arrives, if the policy is still searching, compute the conditional stopping probability
\[
 q(S,i) := 1 - \frac{R(S\cup\{i\})}{R(S)}
\]
and accept the highest realizations of $X_i$'s distribution whose total probability equals $q(S,i)$ (breaking ties at the cutoff value with an independent coin if needed). If the item is rejected, add $i$ to $S$ and continue. A probability of zero means always reject, and a probability of one means always accept.
\end{quote}

Notice how the rule separates \emph{when} to stop from \emph{what} to accept. For a prescribed continuation schedule, its implementation uses standard probability calibration~\cite{alaei,lee-singla} and upper-tail acceptance~\cite{jiang2026tightness}, our main algorithmic contribution is the design of the schedule $R(S)$ itself: it depends only on the unordered set $S$ of seen labels (so it requires no knowledge of the future arrival order), while balancing two competing pressures across all targets---stopping early enough to secure likely rewards, yet waiting long enough to catch rare high rewards. As far as we are aware, this label-adaptive policy design is novel.

\paragraph{Constructing the continuation schedule $R(S)$.}
To motivate our choice of $R(S)$, fix any candidate continuation schedule $R$ and any arrival permutation $\sigma$. At step $j$, let $S_{j-1} := \{\sigma(1),\ldots,\sigma(j-1)\}$ be the set of labels preceding item $i = \sigma(j)$. Because $S_{j-1}$ is determined solely by $\sigma$---independently of any realized values or earlier accept/reject decisions---the conditional stopping probability $q(S_{j-1}, i)$ and the corresponding randomized upper-tail test on $X_i$ (cutoff value and independent tie-breaking coin) are well-defined for every item $i$ in advance, regardless of whether the policy has already stopped earlier. Formally, we call item $i = \sigma(j)$ \emph{eligible} (under order $\sigma$) if its realized value $X_i$, together with its tie-breaking coin when $X_i$ equals the cutoff, passes this step-$j$ acceptance test. Under this definition, the online policy $P$ simply selects the \emph{first} eligible item in the order $\sigma$ (and selects nothing if no item is eligible).

For each target $x \in \mathcal{X}$, let $b_x$ be our desired lower bound on the probability that \emph{at least one} eligible item has value at least $x$. Throughout Sections~\ref{sec:policy} and~\ref{sec:eligible}, the goals $(b_x)_{x\in\mathcal X}$ may be any values satisfying
\[
 0 \le b_x \le z_x \quad (x \in \mathcal X), \qquad
 b_{\max} := \max_{x \in \mathcal X} b_x < 1.
\]

We call $x$ an \emph{upper target} when $b_x = z_x$, and a \emph{lower target} otherwise. For an upper target, setting $b_x = z_x = \Prob(M \ge x)$ demands that eligibility preserve the prophet's entire chance of reaching $x$ (leaving no room to reject a value $\ge x$). For a lower target, $b_x < z_x$ allows the policy to leave some realizations $\ge x$ ineligible so that it can keep searching for higher values.

The probability of selecting a value at least $x$ can be smaller than the probability that some eligible item has value at least $x$, since we take the first eligible item.
To translate the eligibility goals $b_x$ into bounds on the continuation probability, define
\[
 D_x(S):=\prod_{i\notin S}(1-p_i(x)).
\]
This is the probability that no \emph{unseen} item outside $S$ has value at least $x$ (with the empty product equal to~$1$ when no items remain). Now consider the prefix of the arrival order consisting of the items in $S$, and suppose the policy has unconditional probability $R$ of still searching after observing $S$. Because our rule stops at the first eligible item, still searching after $S$ is the exact event that \emph{no item in $S$ is eligible}. Since the arrival order is fixed before values are drawn, this event depends only on $\{X_i : i \in S\}$ and the policy's tie-breaking coins on $S$, so it is independent of the unseen values $\{X_i : i \notin S\}$.

Consequently, the joint event that (i)~no item in $S$ is eligible and (ii)~no unseen item outside $S$ has value at least $x$ occurs with probability exactly $R \cdot D_x(S)$. Whenever both~(i) and~(ii) occur, no item in $S$ is eligible at all and no item outside $S$ even has value at least $x$, so \emph{no eligible item anywhere in the sequence has value at least $x$}. Our goal is to have at least one eligible item reaching $x$ with probability at least $b_x$---equivalently, to have no such item with probability at most $1 - b_x$. Since the joint event above implies this failure, any schedule meeting the goal must satisfy
\[
 R \cdot D_x(S) \le 1 - b_x.
\]
(When $D_x(S) = 0$, some remaining item has value at least $x$ with probability~$1$, so this inequality holds automatically and places no upper bound on $R$.) 

\begin{definition}
We define $R(S)$ to be the \emph{largest} continuation probability satisfying every bound $R \cdot D_x(S)\le1-b_x$ simultaneously:
\begin{equation}
 \frac{1}{R(S)} := \max\left\{1,\ \max_{x\in\mathcal X}
                            \frac{D_x(S)}{1-b_x}\right\}.
 \label{eq:reach}
\end{equation}
\end{definition}

\paragraph{Remarks.} To treat the constant term~$1$ in~\eqref{eq:reach} uniformly without altering $\mathcal{X}$, write $\overline{\mathcal{X}} := \mathcal{X} \cup \{+\infty\}$ with $p_i(+\infty) := 0$ for all $i$, $z_\infty := b_\infty := 0$, and $D_\infty(S) := 1$; then~\eqref{eq:reach} reads simply $1/R(S) = \max_{x \in \overline{\mathcal{X}}} D_x(S)/(1 - b_x)$.
 Note further that $b_x\le b_{\max}<1$  makes each denominator in~\eqref{eq:reach} positive, and given the goals $(b_x)$, $R(S)$ depends only on the unordered set $S$ of seen labels and the known item distributions, not on the order in which $S$ arrived or the order in which the remaining items will arrive.

For a concrete step-by-step walkthrough of how $b_x$, $D_x(S)$, $R(S)$, and the resulting acceptance decisions behave on a three-item instance, see Appendix~\ref{app:example}.

Finally, it is important to note that the bounds $R(S)\cdot D_x(S) \le 1 - b_x$ used to define $R(S)$ are only \emph{necessary} conditions for achieving the eligibility probability $b_x$ for values at least $x$; proving that the policy with this choice of $R(S)$ actually achieves probability at least $b_x$ for every target $x$ and every arrival order is the main task of Section~\ref{sec:eligible} (Lemma~\ref{lem:eligible-prefix}).

\paragraph{Validity of $R(S)$.}
The next lemma verifies that $R(S)$ defines a valid algorithmic description of $P$, and further that $P$ realizes continuation probability exactly $R(S)$ for every input ordering.

\begin{lemma}[Implementing the Continuation Envelope]\label{lem:implement}
In every fixed arrival order, $P$ is well-defined and maintains continuation probability exactly $R(S)$ after seeing any set $S$ of labels. Moreover, $R(S)\ge 1-b_{\max} > 0$ for all $S$.
\end{lemma}
\begin{proof}
First we check that our specific function $R(S)$ in~\eqref{eq:reach} satisfies the three structural conditions required of any valid continuation schedule, and then we verify by induction that taking the highest values realizes $R(S)$.

For $q(S,i)=1-R(S\cup\{i\})/R(S)$ to lie in $[0,1]$ and define a valid schedule starting from probability~$1$, we verify three properties:
\begin{enumerate}[label=(\roman*)]
    \item \emph{Initial value $R(\varnothing)=1$:} By independence, $D_x(\varnothing)=\prod_{i=1}^n(1-p_i(x))=1-z_x$. Since $b_x\le z_x$, we have $D_x(\varnothing)\le 1-b_x$ for every $x$. Hence the constant term $1$ attains the maximum in~\eqref{eq:reach}.
    \item \emph{Monotonicity $R(S\cup\{i\})\le R(S)$:} Fix a subset $S$ and a label $i\notin S$. Removing $i$ from the complement of $S$ factors $D_x(S)$ as $D_x(S)=(1-p_i(x))D_x(S\cup\{i\})$. Thus $D_x(S\cup\{i\})\ge D_x(S)$ for every $x$. The maximum in~\eqref{eq:reach} can only increase, so its reciprocal can only decrease.
    \item \emph{Strict positivity $R(S)\ge 1-b_{\max} > 0$:} Since $D_x(S)\le 1$ and $b_x\le b_{\max}$, each ratio $D_x(S)/(1-b_x)$ is at most $1/(1-b_{\max})$. The constant term $1$ is also at most $1/(1-b_{\max})$, so the reciprocal of the maximum is at least $1-b_{\max}$.
\end{enumerate}
Combining (ii) and (iii) ensures that $q(S,i)$ is well-defined and lies in $[0,1]$.

The remainder of the proof applies to any continuation schedule satisfying~(i)--(iii), using the same principle of probability calibration as in~\cite{alaei,lee-singla}.  Fix an arrival order, let $S$ be the set of labels preceding item $i$, and write $q=q(S,i)$. Whether the policy is still searching when item $i$ arrives is independent of $X_i$. Conditional on still searching, it accepts $i$ with probability $q$. Thus, if it is still searching with probability $R(S)$ before $i$ arrives, it continues past $i$ with probability $R(S) \cdot (1-q)=R(S\cup\{i\})$. Starting from $R(\varnothing)=1$, induction gives the claimed continuation probabilities.
\end{proof}

\paragraph{Choosing the eligibility goals $(b_x)$ and online implementation.}
Section~\ref{sec:eligible} analyzes the Continuation-Envelope Policy for an arbitrary admissible vector $(b_x)$. Different choices of $(b_x)$ yield different stopping rules within this family. In Appendix~\ref{app:samuel-cahn}, we show that the flat cap $b_x := \min\{z_x, 1/2\}$ already recovers the universal $1/2$ guarantee and gives Samuel-Cahn's static median threshold rule~\cite{sc} whenever some target satisfies $z_x=1/2$. With the goals from Section~\ref{sec:gain}, the policy retains at least half of the informed gain $\Delta(I)$ for any arrival order and utility function.

For finite supports, once an admissible vector $(b_x)_{x \in \mathcal{X}}$ is fixed, the Continuation-Envelope Policy is directly computable online. Upon seeing label~$i$ after~$S$, we compute $R(S)$ and $R(S \cup \{i\})$ via~\eqref{eq:reach} using the tabulated tail probabilities for each target $x \in \mathcal{X}$. Evaluating the products over the remaining items takes $O(n|\mathcal{X}|)$ arithmetic operations per step, or $O(|\mathcal{X}|)$ if we update the products $D_x(S)$ incrementally.

\section{Bounds on Probability of Eligibility and Selection}\label{sec:eligible}
In this section, we analyze the Continuation-Envelope Policy for an arbitrary admissible eligibility vector $(b_x)_{x \in \mathcal{X}}$ and any fixed arrival order, first proving that in the policy some eligible item has value at least $x$ with probability at least $b_x$ simultaneously for all $x \in \mathcal X$, and then translating those eligibility guarantees into bounds on the value actually selected.

Fix an arbitrary arrival permutation $\sigma$ throughout Sections~\ref{sec:eligible} and~\ref{sec:gain}. Write $S_j := \{\sigma(1),\ldots,\sigma(j)\}$ for the set of labels seen in the first $j$ steps (with $S_0 := \varnothing$) and $R_j := R(S_j)$ for the policy's  continuation probability after step $j$. Denote by $a_j := R_j / R_{j-1}$ the probability that the item at step $j$ is ineligible, and let $f_j(t) := \Prob(X_{\sigma(j)} < t)$. 

We now analyze the eligibility tests defined in Section~\ref{sec:policy}. Because the arrival order $\sigma$ is fixed, each item's cutoff is predetermined, so eligibility depends only on that item's realized value and its independent tie-breaking coin. Hence eligibility events are independent across steps, and the policy $P$ simply selects the first eligible item.

Recall that $b_x$ was introduced only as a design parameter to define $R(S)$, not as an established lower bound on the probability of producing an item with value at least $x$. In~\eqref{eq:reach}, each constraint $R_m \cdot D_x(S_m) \le 1 - b_x$ bounds only one specific way of failing to produce an eligible item with value at least $x$---namely, having no eligible item at all in the first $m$ steps and no item of value at least  $x$ thereafter. A priori, a continuation schedule obeying these necessary constraints can still miss $x$ among its eligible items with probability strictly larger than $1 - b_x$, for example by making values strictly below $x$ eligible early while leaving some values at least $x$ ineligible later. (Likewise, $R_n \le 1 - b_x$ guarantees only that the policy stops with probability at least $b_x$, not that the eligible items clear $x$.)

We therefore separate the analysis of target $x$ into two steps. Subsection~\ref{subsec:eligible-prefix} proves that for our schedule $R(S)$, the necessary prefix constraints are in fact sufficient, establishing that the parameter $b_x$ is achieved as a genuine lower bound on the probability that \emph{at least one} eligible item has value at least $x$ (Lemma~\ref{lem:eligible-prefix}). Subsection~\ref{subsec:first-eligible} then passes from \emph{any} eligible item to the \emph{first} one, bounding the loss from stopping on an earlier eligible item below $x$ and showing that for every upper target ($b_x = z_x$), every item with value at least $x$ is eligible almost surely (Lemma~\ref{lem:first-eligible}).

\subsection{Probability bounds for eligible items}\label{subsec:eligible-prefix}
We first show that for the Continuation-Envelope schedule $R(S)$ in~\eqref{eq:reach}, the necessary prefix constraints are also sufficient, ensuring that $b_x$ is a lower bound on the probability that some eligible item has value at least $x$.

Fix a target $x \in \mathcal{X}$, and let $s_x$ be the probability that \emph{no} eligible item anywhere in the sequence has value at least $x$. For any split point $m \in \{0,\ldots,n\}$, consider the event that none of the first $m$ items is eligible and none of the remaining $n - m$ items has value at least $x$. As shown before, this event has probability $R_m \cdot D_x(S_m)$, and we get the lower bound $s_x \ge \max_{0 \le m \le n} R_m \cdot D_x(S_m)$.

We show surprisingly that the above inequality is always tight, which allows us to formally show that $b_x$ is a lower bound on the probability there is at least one eligible item in the sequence with value at least $x$, hence justifying the design choice made in the previous section. This lemma is non-obvious and forms the crux of our proof.

\begin{lemma}[Eligibility lemma]\label{lem:eligible-prefix}
For every target $x \in \mathcal{X}$,
\[
 s_x = \max_{0 \le m \le n} R_m \cdot D_x(S_m) \le 1 - b_x.
\]
\end{lemma}

\begin{proof}
Recall that $a_j := R_j / R_{j-1}$ is the probability that the item at step $j$ is ineligible, and $f_j(t) := \Prob(X_{\sigma(j)} < t) = 1 - p_{\sigma(j)}(t)$. Because the policy makes the highest $1 - a_j$ fraction of $X_{\sigma(j)}$'s distribution eligible, the item at step $j$ is eligible and has value $\ge x$ if and only if it lies in both the highest $1 - a_j$ fraction and the highest $1 - f_j(x)$ fraction. The probability of this intersection is $\min\{1 - a_j,\, 1 - f_j(x)\}$. Taking the complement, the probability of seeing no eligible item of value $\ge x$ at step $j$ is
\[
 e_j(x) := 1 - \min\{1 - a_j,\, 1 - f_j(x)\} = \max\{a_j,\, f_j(x)\}.
\]
By independence across steps, $s_x = \prod_{j=1}^n e_j(x)$. Notice that for any $m \in \{0,\ldots,n\}$, since $a_j \le e_j(x)$ and $f_j(x) \le e_j(x)$ at every step,
\[
 R_m \cdot D_x(S_m)
 = \left(\prod_{j=1}^m a_j\right)\left(\prod_{j=m+1}^n f_j(x)\right)
 \le \prod_{j=1}^n e_j(x) = s_x,
\]
using $R_0 = 1$ to telescope $\prod_{j=1}^m a_j = R_m$. It therefore suffices to find one split point $m \in \{0,\ldots,n\}$ for which $e_j(x) = a_j$ for all $j \le m$ and $e_j(x) = f_j(x)$ for all $j > m$.

\medskip\noindent\emph{Step 1: Bottleneck targets are monotone.}
For each $t \in \mathcal{X}$ and $j \in \{0,\ldots,n\}$, let $w_t(j) := D_t(S_j)/(1 - b_t)$ denote target $t$'s term in~\eqref{eq:reach}. Recall that to include the constant term $1$ in~\eqref{eq:reach} uniformly, we adjoined a dummy target $t = +\infty$ with $w_\infty(j) := 1$ and $f_j(+\infty) := 1$ for all $j$. Write
\[
 W_j := \max_{t \in \mathcal{X} \cup \{+\infty\}} w_t(j) = \frac{1}{R_j} \ge 1,
\]
and let the bottleneck target $t_j \in \mathcal{X} \cup \{+\infty\}$ be the \emph{smallest} target attaining this maximum at step $j$. Since removing item $\sigma(j)$ from the complement of $S_{j-1}$ factors $D_t(S_{j-1}) = f_j(t) D_t(S_j)$ (and $1 = 1 \cdot 1$ for $t = +\infty$), every $t \in \mathcal{X} \cup \{+\infty\}$ obeys the one-step update
\begin{equation}
 w_t(j-1) = f_j(t)\, w_t(j).
 \label{eq:target-update}
\end{equation}

We claim that $t_j \le t_{j-1}$ for every $j \in \{1,\ldots,n\}$. Set $t := t_{j-1}$ and consider any larger target $v \in \mathcal{X} \cup \{+\infty\}$ with $v > t$. By optimality of $t$ at step $j-1$, we have $w_t(j-1) = W_{j-1} \ge w_v(j-1)$. Because $W_{j-1} \ge 1 > 0$, equation~\eqref{eq:target-update} forces $f_j(t) > 0$. Moreover, $v > t$ implies $f_j(v) \ge f_j(t) > 0$. Dividing by these positive factors gives
\[
 w_t(j) = \frac{w_t(j-1)}{f_j(t)}
 \ge \frac{w_v(j-1)}{f_j(v)}
 = w_v(j).
\]
Thus, if any target $v > t$ attains the maximum $W_j$ at step $j$, then $t$ also attains $W_j$, so $v$ cannot be the \emph{smallest} maximizer. Hence $t_j \le t = t_{j-1}$.

\medskip\noindent\emph{Step 2: Sandwiching $a_j$ and locating the single split point $m$.}
Evaluating~\eqref{eq:target-update} at $t_j$ gives $W_{j-1} \ge w_{t_j}(j-1) = f_j(t_j) w_{t_j}(j) = f_j(t_j) W_j$; evaluating it at $t_{j-1}$ gives $W_{j-1} = w_{t_{j-1}}(j-1) = f_j(t_{j-1}) w_{t_{j-1}}(j) \le f_j(t_{j-1}) W_j$. Dividing by $W_j = 1/R_j > 0$ and recalling $a_j = R_j/R_{j-1} = W_{j-1}/W_j$ sandwiches $a_j$ between the two consecutive bottleneck targets:
\begin{equation}
 f_j(t_j) \le a_j = \frac{W_{j-1}}{W_j} \le f_j(t_{j-1}).
 \label{eq:between-targets}
\end{equation}
Because $t \mapsto f_j(t)$ is nondecreasing,~\eqref{eq:between-targets} determines $e_j(x) = \max\{a_j, f_j(x)\}$ at almost every step:
\begin{itemize}
    \item Whenever $t_j \ge x$, the left inequality of~\eqref{eq:between-targets} gives $a_j \ge f_j(t_j) \ge f_j(x)$, so $e_j(x) = a_j$.
    \item Whenever $t_{j-1} < x$, the right inequality of~\eqref{eq:between-targets} gives $a_j \le f_j(t_{j-1}) \le f_j(x)$, so $e_j(x) = f_j(x)$.
\end{itemize}
Since $t_0 \ge t_1 \ge \cdots \ge t_n$, there is at most one transition step $j$ satisfying $t_j < x \le t_{j-1}$. Specifically:
\begin{itemize}
    \item If $t_0 < x$, then $t_{j-1} < x$ for all $j$, and setting $m := 0$ gives $e_j(x) = f_j(x)$ for all $j > m$.
    \item If $t_n \ge x$, then $t_j \ge x$ for all $j$, and setting $m := n$ gives $e_j(x) = a_j$ for all $j \le m$.
    \item Otherwise, let $k \in \{0,\ldots,n-1\}$ be the unique index with $t_{k+1} < x \le t_k$. Then $e_j(x) = a_j$ for all $j \le k$ and $e_j(x) = f_j(x)$ for all $j \ge k+2$. Setting $m := k+1$ if $a_{k+1} \ge f_{k+1}(x)$ and $m := k$ otherwise assigns the single transition step $k+1$ to whichever side attains $\max\{a_{k+1}, f_{k+1}(x)\}$.
\end{itemize}
In all cases, we obtain $s_x = \prod_{j \le m} a_j \prod_{j > m} f_j(x) = R_m \cdot D_x(S_m)$. Together with the lower bound $s_x \ge R_{m'} \cdot D_x(S_{m'})$ for all $m'$, this proves $s_x = \max_{0 \le m' \le n} R_{m'} \cdot D_x(S_{m'})$. Finally, by~\eqref{eq:reach}, every term $R_{m'} \cdot D_x(S_{m'})$ is at most $1 - b_x$, completing the proof.
\end{proof}

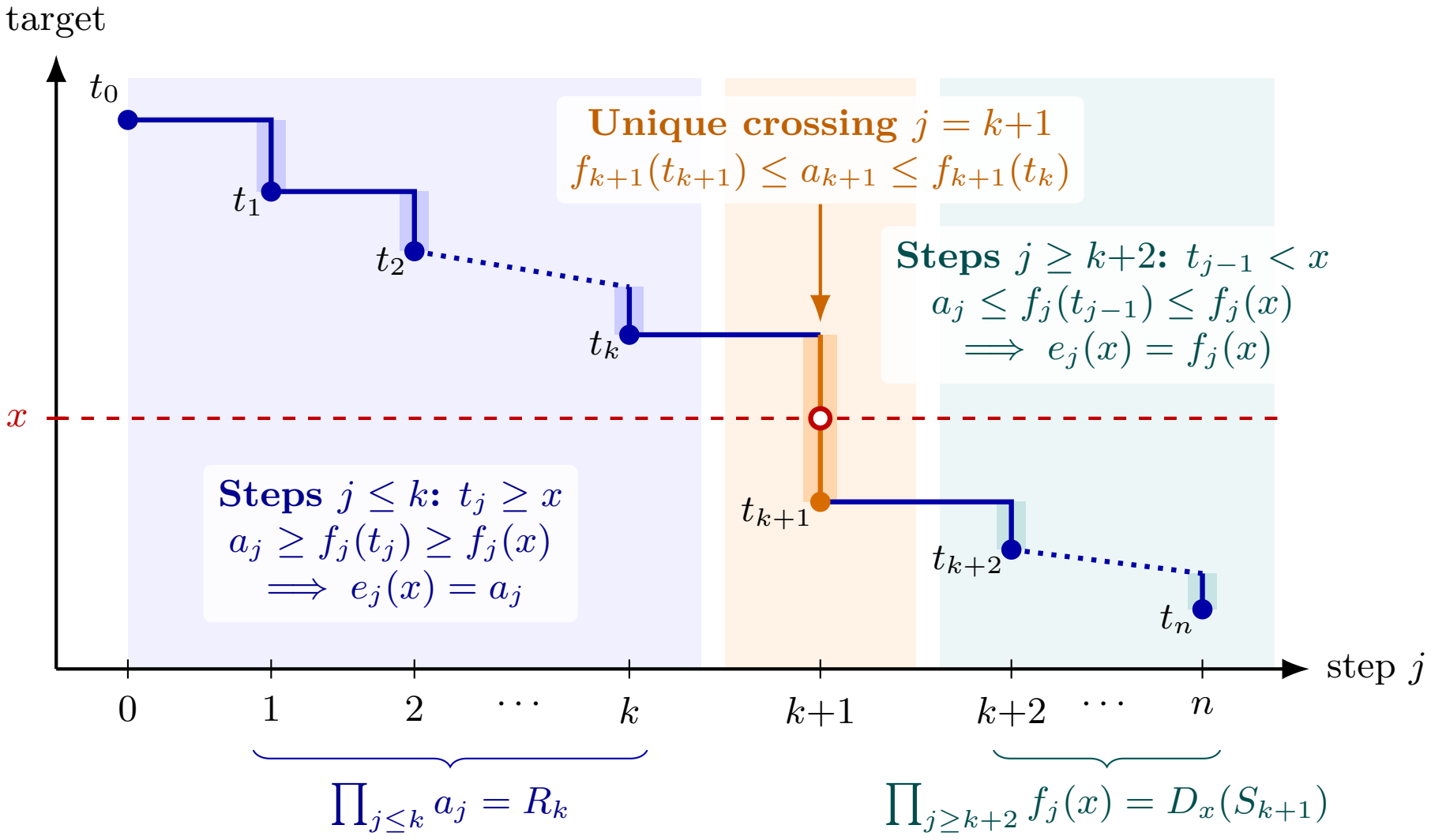
\begin{figure}[htbp]
\centering
\begin{tikzpicture}[
    >=Latex,
    font=\footnotesize,
    dot/.style={circle, fill=blue!65!black, inner sep=1.7pt}
]
    \fill[blue!6]   (0.6, 0.0) rectangle (5.4, 4.95);
    \fill[orange!10] (5.6, 0.0) rectangle (7.2, 4.95);
    \fill[teal!7]   (7.4, 0.0) rectangle (10.2, 4.95);

    \draw[->, thick] (0.0, 0.0) -- (10.5, 0.0) node[right] {step $j$};
    \draw[->, thick] (0.0, 0.0) -- (0.0, 5.15) node[above] {target};

    \draw[red!75!black, dashed, thick] (0.0, 2.1) -- (10.3, 2.1);
    \draw[red!75!black, thick] (-0.08, 2.1) -- (0.08, 2.1);
    \node[red!75!black, left] at (-0.1, 2.1) {$x$};

    \fill[blue!20]   (1.68, 4.0) rectangle (1.92, 4.6);
    \fill[blue!20]   (2.88, 3.5) rectangle (3.12, 4.0);
    \fill[blue!20]   (4.68, 2.8) rectangle (4.92, 3.2);
    \fill[orange!32] (6.26, 1.4) rectangle (6.54, 2.8);
    \fill[teal!22]   (7.88, 1.0) rectangle (8.12, 1.4);
    \fill[teal!22]   (9.48, 0.5) rectangle (9.72, 0.8);

    \draw[blue!65!black, very thick]
        (0.6, 4.6) -- (1.8, 4.6) -- (1.8, 4.0)
        -- (3.0, 4.0) -- (3.0, 3.5);
    \draw[blue!65!black, very thick, dotted] (3.0, 3.5) -- (4.8, 3.2);
    \draw[blue!65!black, very thick]
        (4.8, 3.2) -- (4.8, 2.8) -- (6.4, 2.8);
    \draw[orange!85!black, very thick] (6.4, 2.8) -- (6.4, 1.4);
    \draw[blue!65!black, very thick]
        (6.4, 1.4) -- (8.0, 1.4) -- (8.0, 1.0);
    \draw[blue!65!black, very thick, dotted] (8.0, 1.0) -- (9.6, 0.8);
    \draw[blue!65!black, very thick] (9.6, 0.8) -- (9.6, 0.5);

    \node[dot, label={[above left, inner sep=1.5pt]$t_0$}] at (0.6, 4.6) {};
    \node[dot, label={[below left, inner sep=1.5pt]$t_1$}] at (1.8, 4.0) {};
    \node[dot, label={[below left, inner sep=1.5pt]$t_2$}] at (3.0, 3.5) {};
    \node[dot, label={[below left, inner sep=1.5pt]$t_k$}] at (4.8, 2.8) {};
    \node[dot, fill=orange!85!black, label={[below left, inner sep=1.5pt]$t_{k+1}$}] at (6.4, 1.4) {};
    \node[dot, label={[below left, inner sep=1.5pt]$t_{k+2}$}] at (8.0, 1.0) {};
    \node[dot, label={[below left, inner sep=1.5pt]$t_n$}] at (9.6, 0.5) {};

    \filldraw[fill=white, draw=red!75!black, very thick] (6.4, 2.1) circle (2.3pt);

    \foreach \xpos/\lbl in {0.6/$0$, 1.8/$1$, 3.0/$2$, 4.8/$k$, 6.4/$k{+}1$, 8.0/$k{+}2$, 9.6/$n$} {
        \draw (\xpos, -0.08) -- (\xpos, 0.08);
        \node[below] at (\xpos, -0.1) {\lbl};
    }
    \node at (3.9, -0.3) {$\cdots$};
    \node at (8.8, -0.3) {$\cdots$};

    \node[align=center, text=blue!55!black, fill=white, fill opacity=0.85, text opacity=1,
          rounded corners=2pt, inner sep=3.5pt] at (2.8, 1.05) {
        \textbf{Steps $j \le k$:} $t_j \ge x$\\
        $a_j \ge f_j(t_j) \ge f_j(x)$\\
        $\implies e_j(x) = a_j$
    };

    \node[align=center, text=teal!60!black, fill=white, fill opacity=0.85, text opacity=1,
          rounded corners=2pt, inner sep=3.5pt] at (8.85, 3.05) {
        \textbf{Steps $j \ge k{+}2$:} $t_{j-1} < x$\\
        $a_j \le f_j(t_{j-1}) \le f_j(x)$\\
        $\implies e_j(x) = f_j(x)$
    };

    \node[align=center, text=orange!75!black, fill=white, fill opacity=0.9, text opacity=1,
          rounded corners=2pt, inner sep=3pt] (trans) at (6.4, 4.35) {
        \textbf{Unique crossing $j = k{+}1$}\\
        $f_{k+1}(t_{k+1}) \le a_{k+1} \le f_{k+1}(t_k)$
    };
    \draw[->, orange!80!black, thick] (trans.south) -- (6.4, 2.9);

    \draw[decorate, decoration={brace, amplitude=4pt, mirror}, blue!65!black]
        (1.65, -0.68) -- (4.95, -0.68)
        node[midway, below=4pt, blue!55!black] {$\prod_{j \le k} a_j = R_k$};
    \draw[decorate, decoration={brace, amplitude=4pt, mirror}, teal!65!black]
        (7.85, -0.68) -- (9.75, -0.68)
        node[midway, below=4pt, teal!60!black] {$\prod_{j \ge k+2} f_j(x) = D_x(S_{k+1})$};
\end{tikzpicture}
\caption{Geometric structure of
Lemma~\ref{lem:eligible-prefix}.
Because the bottleneck targets are nonincreasing
($t_0 \ge t_1 \ge \cdots \ge t_n$), for any target~$x$
there is at most one transition step satisfying
$t_j < x \le t_{j-1}$.
The shaded vertical bars represent the drop intervals
between consecutive bottleneck targets, whose images
under $f_j$ sandwich $a_j$ via~\eqref{eq:between-targets}.
In the illustrated case, the transition occurs at
$j=k+1$. Consequently,
$e_j(x)=\max\{a_j,f_j(x)\}$ reduces to $a_j$ on all
steps $j\le k$ and to $f_j(x)$ on all steps $j\ge k+2$.
Assigning the single transition step $k+1$ to whichever
side attains $\max\{a_{k+1},f_{k+1}(x)\}$ yields
$s_x=R_m\cdot D_x(S_m)$ for some $m\in\{k,k+1\}$.
If there is no transition, the corresponding split
is at $m=0$ or $m=n$.}
\label{fig:bottleneck-staircase}
\end{figure}

\subsection{Probability bounds for chosen items}\label{subsec:first-eligible}

Lemma~\ref{lem:eligible-prefix} guarantees that \emph{at least one} eligible item has value at least $x$ with probability $1 - s_x \ge b_x$. However, the online policy $P$ stops at the \emph{first} eligible item, so an earlier eligible item strictly below $x$ can preempt a later eligible item of value $\ge x$. The next lemma bounds this preemption loss and also extracts a sharp consequence for upper targets ($b_x = z_x$): every value $\ge x$ is eligible with probability~$1$.

In the bound below, intuitively, the ratio $R_n / s_x$ between the probability of seeing no eligible item and the probability of seeing none that has value at least $x$ bounds the preemption loss at every intermediate step.

\begin{lemma}[The chosen item bound]\label{lem:first-eligible}
In the fixed arrival order $\sigma$, every target $x \in \mathcal{X}$ satisfies
\[
 \Prob(Y_P^\sigma \ge x) \ge \frac{R_n}{s_x} \cdot (1 - s_x).
\]
Moreover, if $b_x = z_x$, then every item of value at least $x$ is eligible almost surely (so whenever $P$ encounters an item with value at least $x$, it accepts it with probability~$1$).
\end{lemma}

\begin{proof}
Fix a target $x \in \mathcal{X}$ and using the notation from the proof of Lemma~\ref{lem:eligible-prefix}, we abbreviate $e_j := e_j(x) = \max\{a_j, f_j(x)\}$. By Lemma~\ref{lem:implement}, we have $R_j \ge 1 - b_{\max} > 0$ for every $j$, which ensures $a_j = R_j/R_{j-1} > 0$, hence $0 < a_j \le e_j$ for every $j$ and $s_x = \prod_{j=1}^n e_j > 0$.

We compare the probability of two events by partitioning each according to the step $j \in \{1,\ldots,n\}$ at which it occurs:
\begin{itemize}
    \item \emph{The policy accepts a value $\ge x$:} This occurs at step $j$ if and only if the items at all earlier steps $\ell < j$ are ineligible (probability $\prod_{\ell < j} a_\ell$) and the item at step $j$ is eligible and has value $\ge x$ (probability $1 - e_j$). By independence across steps,
    \[
     \Prob(Y_P^\sigma \ge x) = \sum_{j=1}^n (1 - e_j) \prod_{\ell < j} a_\ell.
    \]
    \item \emph{At least one eligible item has value at least $x$:} The first such item occurs at step $j$ if and only if no eligible item at an earlier step $\ell < j$ has value $\ge x$ (probability $\prod_{\ell < j} e_\ell$) and the item at step $j$ is eligible and has value $\ge x$ (probability $1-e_j$). By independence,
    \[
     1 - s_x = \sum_{j=1}^n (1 - e_j) \prod_{\ell < j} e_\ell.
    \]
\end{itemize}
To compare the two sums term by term, factor each prefix product $\prod_{\ell < j} a_\ell$ relative to $\prod_{\ell < j} e_\ell$, following the prefix-product argument in~\cite{ezra}. Because every ratio $a_\ell / e_\ell$ lies in $(0, 1]$, extending the product of ratios from $\ell < j$ to all $n$ steps can only decrease it:
\[
 \prod_{\ell < j} a_\ell
 = \left(\prod_{\ell < j} \frac{a_\ell}{e_\ell}\right) \prod_{\ell < j} e_\ell
 \ge \left(\prod_{\ell = 1}^n \frac{a_\ell}{e_\ell}\right) \prod_{\ell < j} e_\ell
 = \frac{R_n}{s_x} \prod_{\ell < j} e_\ell,
\]
where the last equality uses $\prod_{\ell=1}^n a_\ell = R_n$ (since $R_0 = 1$) and $\prod_{\ell=1}^n e_\ell = s_x$. Substituting this uniform lower bound into the sum for $\Prob(Y_P^\sigma \ge x)$ yields
\[
 \Prob(Y_P^\sigma \ge x)
 \ge \frac{R_n}{s_x} \sum_{j=1}^n (1 - e_j) \prod_{\ell < j} e_\ell
 = R_n \frac{1 - s_x}{s_x}.
\]

Finally, suppose $b_x = z_x$. Because $e_j = \max\{a_j, f_j(x)\} \ge f_j(x)$ at every step $j$, combining independence with Lemma~\ref{lem:eligible-prefix} sandwiches $s_x$:
\[
 1 - z_x = \prod_{j=1}^n f_j(x) \le \prod_{j=1}^n e_j = s_x \le 1 - b_x = 1 - z_x.
\]
Moreover, $1 - z_x = 1 - b_x > 0$, so every factor $f_j(x)$ is strictly positive. Equality of the two positive products $\prod_{j=1}^n f_j(x) = \prod_{j=1}^n e_j$ with $e_j \ge f_j(x)$ forces $e_j = f_j(x)$ for every $j \in \{1,\ldots,n\}$. Thus at every step $j$, the probability that the item at step $j$ is eligible and has value $\ge x$ equals $1 - e_j = 1 - f_j(x) = \Prob(X_{\sigma(j)} \ge x)$. Hence $\Prob(X_{\sigma(j)} \ge x \text{ and item at step } j \text{ is ineligible}) = 0$: every realization of value at least $x$ is eligible almost surely, so if $P$ is still searching at step $j$ and $X_{\sigma(j)} \ge x$, it accepts the item with probability~$1$.
\end{proof}

\section{Choice of $(b_x)$ and the Proof of Theorem~\ref{thm:main}}\label{sec:gain}

In this section, we specify the eligibility goals $(b_x)_{x \in \mathcal{X}}$ and prove Theorem~\ref{thm:main} for finite-support instances with $\beta = 1/2 + \delta \in [1/2, 1)$ (the endpoint $\beta = 1$ follows by compactness in Appendix~\ref{sec:general}). Recall that the informed dynamic program guarantees factor $\beta = 1/2 + \delta$, and our goal is to achieve the factor
\[
 B := \frac{\sqrt{\beta}}{\sqrt{\beta} + \sqrt{1 - \beta}} = \frac12 + \Phi(\delta).
\]
By Lemma~\ref{lem:targets-to-utilities}, it suffices to ensure $\Prob(Y_P^\sigma \ge x) \ge B z_x$ for every arrival order $\sigma$ and every target $x \in \mathcal{X}$. Section~\ref{sec:eligible} allows us to choose any admissible eligibility goals $(b_x)_{x \in \mathcal{X}}$; we now determine how large to set each $b_x$.

\paragraph{How large does $b_x$ need to be?}
Protecting rare targets requires slack in the eligibility goals $b_x$ on likely targets. To see why we cannot simply set $b_x = z_x$ for every target, consider two independent items arriving in order $X_1, X_2$: item $X_1$ equals~$1$ with probability $0.99$ and~$0$ otherwise, while $X_2$ equals~$2$ with probability $p \in (0, 1)$ and~$0$ otherwise. At target~$1$, we have $1 - z_1 = 0.01(1 - p)$ and $D_1(S_1) = 1 - p$, so setting $b_1 = z_1$ immediately forces $R_1 \le (1 - z_1)/D_1(S_1) = 0.01$; because $X_2$ can independently equal~$0$, rejecting $X_1 = 1$ with any positive probability would keep the probability of an eligible positive item strictly below~$z_1$. The policy then reaches $X_2$ with probability at most~$0.01$, capturing at most $1\%$ of the prophet's probability of obtaining~$2$.

Suppose instead that we assume $b_{\max} \le B < 1$, an assumption we justify below. By Lemma~\ref{lem:implement}, the policy is still searching after the last item with probability $R_n \ge 1 - B$. Combining Lemma~\ref{lem:eligible-prefix} ($0 < s_x \le 1 - b_x$) with Lemma~\ref{lem:first-eligible} (noting that $(1 - s)/s$ decreases in $s > 0$), every target $x \in \mathcal{X}$ satisfies
\[
 \Prob(Y_P^\sigma \ge x)
 \ge R_n\,\frac{1 - s_x}{s_x}
 \ge (1 - B)\,\frac{b_x}{1 - b_x}.
\]
What is the smallest $b_x$ for which this lower bound equals $B z_x$? Setting $(1 - B)\frac{b_x}{1 - b_x} = B z_x$ and writing
\begin{equation}\label{eq:t-B-def}
 t := \frac{1 - B}{B} = \sqrt{\frac{1 - \beta}{\beta}} \in (0, 1],
\end{equation}
gives $b_x = \frac{z_x}{t + z_x}$. Because admissibility always requires $b_x \le z_x$, we cap this quantity by $z_x$ and define the eligibility goals
\begin{equation}\label{eq:eligible-goal}
 b_x := b(z_x), \qquad b(z) := \min\left\{ z,\; \frac{z}{t + z} \right\}.
\end{equation}
Both branches of $b(z)$ are nondecreasing on $[0, 1]$ and cross at $z = 1 - t$ (where $t + z = 1$). Consequently, $0 \le b_x \le z_x$ for every $x \in \mathcal{X}$ and
\[
 b_{\max} \le b(1) = \frac{1}{1 + t} = B < 1,
\]
confirming both admissibility and the assumed bound $b_{\max} \le B$ (so Lemma~\ref{lem:implement} gives $R_n \ge 1 - B$). Notice that the two branches partition $\mathcal{X}$ into \emph{lower targets} ($z_x > 1 - t$, where $b_x = \frac{z_x}{t + z_x} < z_x$) and \emph{upper targets} ($z_x \le 1 - t$, where $b_x = z_x$). The next lemma verifies that this choice already achieves the desired guarantee on every lower target.

\begin{lemma}[Lower-target bound]\label{lem:lower-target}
Suppose we run the Continuation-Envelope Policy~\eqref{eq:reach} with the goals~\eqref{eq:eligible-goal}. Then in every arrival order $\sigma$, every lower target $x \in \mathcal{X}$ (i.e., $z_x > 1 - t$) satisfies
\[
 \Prob(Y_P^\sigma \ge x) \ge B z_x.
\]
\end{lemma}
\begin{proof}
For a lower target, \(b_x/(1-b_x)=z_x/t\), so the preceding bound gives \(\Pr(Y_P^\sigma\ge x)\ge (1-B)z_x/t=Bz_x\).
\end{proof}

\paragraph{Bounding $R_j$ for upper targets.}
It remains to handle upper targets ($b_x = z_x$, i.e., $z_x \le 1 - t$). By Lemma~\ref{lem:first-eligible}, $P$ accepts every value at least~$x$ whenever it is still searching, so the equality case of Lemma~\ref{lem:continuation-tail} yields $\Prob(Y_P^\sigma \ge x) = \sum_{j=1}^n R_{j-1}\,p_{\sigma(j)}(x)$. Recall from Lemma~\ref{lem:minimax} that the order-aware comparison rule $P^\star_\sigma$ satisfies $\Prob(Y_{P^\star_\sigma}^\sigma \ge x) \ge \beta z_x$ for every $x \in \mathcal{X}$, and write $T_j$ for its continuation probability after step~$j$. We already have these two inequalities for $p_{\sigma(j)}(x)$:
\[
 \sum_{j=1}^n p_{\sigma(j)}(x) = \sum_{i=1}^n p_i(x) \ge z_x,
 \qquad\text{and}\qquad
 \sum_{j=1}^n T_{j-1}\,p_{\sigma(j)}(x) \ge \Prob(Y_{P^\star_\sigma}^\sigma \ge x) \ge \beta z_x,
\]
where the first inequality is using the union bound on $\{M \ge x\} = \bigcup_{i=1}^n \{X_i \ge x\}$ and the second inequality is using  Lemma~\ref{lem:continuation-tail} applied to $P^\star_\sigma$. Hence any prefix-wise lower bound of the form $R_j \ge a + c\,T_j$ (with $a, c \ge 0$) immediately delivers $\Prob(Y_P^\sigma \ge x) \ge (a + c\beta) z_x$. The next lemma gives a linear condition on $(b_x)$ that guarantees this bound.

\begin{lemma}[Continuation probability and upper-target bound]\label{lem:cont-bound}
Fix any admissible eligibility goals $(b_x)_{x \in \mathcal{X}}$, an arrival order $\sigma$, and an order-aware rule $P^\star_\sigma$ satisfying Lemma~\ref{lem:minimax} with continuation probabilities $T_j$ after step~$j$. Suppose $a, c \ge 0$ satisfy $a + c \le 1$ and
\begin{equation}\label{eq:affine-majorant}
 b_y \le (1 - a - c) + c\beta z_y \qquad \text{for every } y \in \mathcal{X}.
\end{equation}
Then the Continuation-Envelope Policy~\eqref{eq:reach} satisfies $R_j \ge a + c\,T_j$ for every $0 \le j \le n$. Consequently, every upper target $x \in \mathcal{X}$ (with $b_x = z_x$) satisfies
\[
 \Prob(Y_P^\sigma \ge x) \ge (a + c\beta) z_x.
\]
\end{lemma}
\begin{proof}
Fix any prefix $S_j$ ($0 \le j \le n$) and let $E_j^\star$ be the event that $P^\star_\sigma$ is still searching after step~$j$, so $T_j = \Prob(E_j^\star)$. Because $\sigma$ is fixed in advance, $E_j^\star$ depends only on the values already seen and $P^\star_\sigma$'s private coins, so it is independent of the unseen values $\{X_i : i \notin S_j\}$. For every target $y \in \mathcal{X}$, if $E_j^\star$ occurs and all unseen values lie below~$y$, then $Y_{P^\star_\sigma}^\sigma < y$; hence Lemma~\ref{lem:minimax} gives
\[
 T_j D_y(S_j) = \Prob\bigl(E_j^\star \cap \{X_i < y \text{ for all } i \notin S_j\}\bigr)
 \le \Prob(Y_{P^\star_\sigma}^\sigma < y) \le 1 - \beta z_y.
\]
Combining this with $D_y(S_j) \le 1$ and~\eqref{eq:affine-majorant} yields
\[
 (a + c\,T_j) D_y(S_j)
 \le a + c(1 - \beta z_y)
 = 1 - \bigl((1 - a - c) + c\beta z_y\bigr)
 \le 1 - b_y.
\]
Since $T_j \le 1$, we also have $a + c\,T_j \le a + c \le 1$. Thus the candidate $a + c\,T_j$ satisfies every constraint defining $R_j$ in~\eqref{eq:reach}, proving $R_j \ge a + c\,T_j$.

For any upper target $x \in \mathcal{X}$ ($b_x = z_x$), Lemma~\ref{lem:first-eligible} ensures that $P$ accepts every value at least~$x$ whenever reached. Applying the equality case of~\eqref{eq:continuation-tail} together with $R_{j-1} \ge a + c\,T_{j-1}$ and the two displayed inequalities preceding the lemma statement above gives
\[
 \Prob(Y_P^\sigma \ge x)
 = \sum_{j=1}^n R_{j-1}\,p_{\sigma(j)}(x)
 \ge a \sum_{j=1}^n p_{\sigma(j)}(x) + c \sum_{j=1}^n T_{j-1}\,p_{\sigma(j)}(x)
 \ge (a + c\beta) z_x. \qedhere
\]
\end{proof}

It remains to exhibit nonnegative $a, c$ with $a + c \le 1$ and $a + c\beta = B$ satisfying~\eqref{eq:affine-majorant} for our choice of $b(z)$ in~\eqref{eq:eligible-goal}.

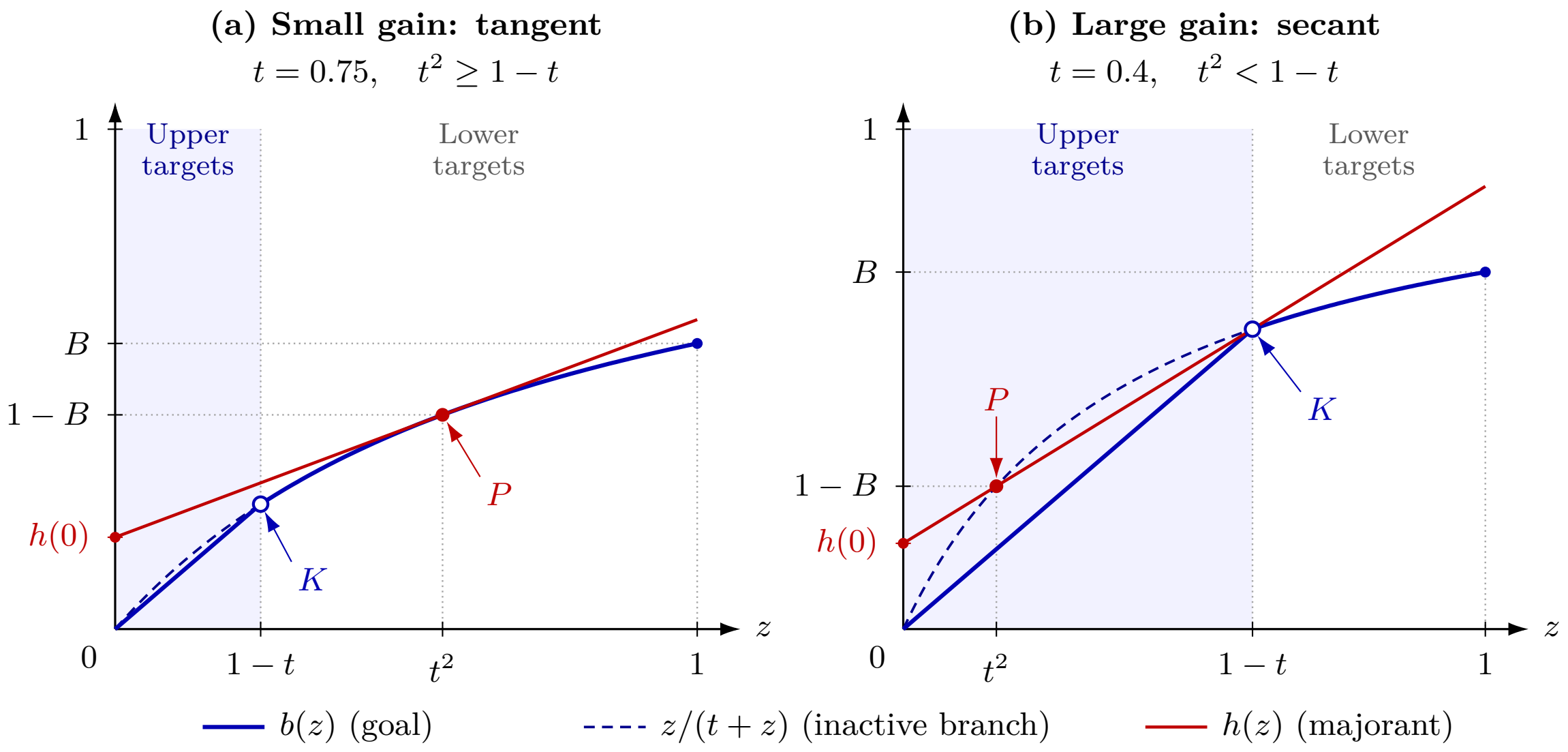
\begin{figure}[htbp]
\centering
\begin{tikzpicture}[
    x=1cm,y=1cm,
    font=\footnotesize,
    >={Latex[length=2mm,width=1.3mm]},
    goal/.style={blue!70!black,line width=1.15pt},
    auxiliary/.style={
        blue!55!black,densely dashed,line width=0.7pt
    },
    majorant/.style={red!75!black,line width=0.85pt},
    guide/.style={
        black!35,densely dotted,line width=0.45pt
    },
    axis/.style={black,line width=0.6pt,->},
    pointlabel/.style={font=\footnotesize,inner sep=1.5pt},
    region/.style={font=\scriptsize,align=center,inner sep=1pt}
]
    \foreach \tv/\shiftval/\panel in {0.75/0/1,0.4/7.65/2}{
        \begin{scope}[xshift=\shiftval cm,x=5.65cm,y=4.85cm]

            \pgfmathsetmacro{\kz}{1-\tv}
            \pgfmathsetmacro{\pz}{\tv*\tv}
            \pgfmathsetmacro{\bval}{1/(1+\tv)}
            \pgfmathsetmacro{\py}{1-\bval}

            \ifnum\panel=1\relax
                \pgfmathsetmacro{\slope}{1/(\tv*(1+\tv)^2)}
            \else
                \pgfmathsetmacro{\slope}{\bval}
            \fi

            \pgfmathsetmacro{\intercept}{\py-\slope*\pz}
            \pgfmathsetmacro{\hEnd}{\py+\slope*(1-\pz)}

            \coordinate (K) at (\kz,\kz);
            \coordinate (P) at (\pz,\py);

            \fill[blue!5] (0,0) rectangle (\kz,1);

            \draw[guide] (\kz,0) -- (\kz,1);
            \draw[guide] (\pz,0) -- (P) -- (0,\py);
            \draw[guide]
                (0,\bval) -- (1,\bval) -- (1,0);

            \draw[axis]
                (0,0) -- (1.075,0) node[right] {$z$};
            \draw[axis]
                (0,0) -- (0,1.055);

            \node[below left=1pt] at (0,0) {$0$};

            \foreach \xx/\lab in {
                \kz/{1-t},
                \pz/{t^2},
                1/{1}
            } {
                \draw (\xx,-0.015) -- (\xx,0.015);
                \node[below=3pt] at (\xx,0) {$\lab$};
            }

            \foreach \yy/\lab in {
                \py/{1-B},
                \bval/{B},
                1/{1}
            } {
                \draw (-0.013,\yy) -- (0.013,\yy);
                \node[left=3pt] at (0,\yy) {$\lab$};
            }

            \draw[red!75!black]
                (-0.013,\intercept) -- (0.013,\intercept);
            \node[left=3pt,red!75!black]
                at (0,\intercept) {$h(0)$};

            \draw[auxiliary,domain=0:\kz,samples=100]
                plot (\x,{\x/(\tv+\x)});

            \draw[goal] (0,0) -- (K);
            \draw[goal,domain=\kz:1,samples=120]
                plot (\x,{\x/(\tv+\x)});

            \draw[majorant]
                (0,\intercept) -- (1,\hEnd);

            \filldraw[
                fill=white,
                draw=blue!70!black,
                line width=0.8pt
            ] (K) circle[radius=2pt];

            \fill[red!75!black]
                (P) circle[radius=1.9pt];

            \fill[red!75!black]
                (0,\intercept) circle[radius=1.5pt];

            \fill[blue!70!black]
                (1,\bval) circle[radius=1.5pt];

            \node[region,blue!55!black]
                at ({\kz/2},0.955)
                {Upper\\[-1pt]targets};

            \node[region,black!65]
                at ({(1+\kz)/2},0.955)
                {Lower\\[-1pt]targets};

            \ifnum\panel=1\relax

                \node[pointlabel,red!75!black]
                    (pLabel) at (0.66,0.27) {$P$};

                \draw[->,red!75!black,shorten >=2.1pt]
                    (pLabel.north west) -- (P);

                \node[pointlabel,blue!70!black]
                    (kLabel) at (0.34,0.10) {$K$};

                \draw[->,blue!70!black,shorten >=2.2pt]
                    (kLabel.north west) -- (K);

                \node[align=center,font=\footnotesize]
                    at (0.5,1.16)
                    {\textbf{(a) Small gain: tangent}\\[2pt]
                     $t=0.75,\quad t^2\ge 1-t$};

            \else

                \node[pointlabel,red!75!black]
                    (pLabel) at (\pz,0.46) {$P$};

                \draw[->,red!75!black,shorten >=2.1pt]
                    (pLabel.south) -- (P);

                \node[pointlabel,blue!70!black]
                    (kLabel) at (0.72,0.44) {$K$};

                \draw[->,blue!70!black,shorten >=2.2pt]
                    (kLabel.north west) -- (K);

                \node[align=center,font=\footnotesize]
                    at (0.5,1.16)
                    {\textbf{(b) Large gain: secant}\\[2pt]
                     $t=0.4,\quad t^2<1-t$};

            \fi
        \end{scope}
    }

    \draw[goal] (0.85,-0.95) -- ++(0.60,0)
        node[right,black] {$b(z)$ (goal)};

    \draw[auxiliary] (4.55,-0.95) -- ++(0.60,0)
        node[right,black] {$z/(t+z)$ (inactive branch)};

    \draw[majorant] (10.0,-0.95) -- ++(0.60,0)
        node[right,black] {$h(z)$ (majorant)};

\end{tikzpicture}
\caption{Geometric interpretation of
Lemma~\ref{lem:affine-majorant}.
The concave eligibility goal $b(z)=\min\{z,z/(t+z)\}$
changes branch at $K=(1-t,1-t)$.
The shaded region corresponds to upper targets
($z\le 1-t$), where $b(z)=z$.
With $B=1/(1+t)$, all candidate lines
$h(z)=(1-B)+v(z-t^2)$, $v\in[0,B]$,
pass through $P=(t^2,1-B)$ on the curve $z/(t+z)$.
\textbf{(a)} For $t^2\ge 1-t$, the tangent to
$z/(t+z)$ at $P$ has slope $v=1/[t(1+t)^2]$
and majorizes $b(z)$ on $[0,1]$.
\textbf{(b)} For $t^2<1-t$, $P$ lies strictly above
the graph of $b$, and the secant through $P$ and $K$
has slope $v=B$ and majorizes $b(z)$ on $[0,1]$,
with equality at $K$.
In both cases $h(0)>0$, ensuring $a+c<1$.}
\label{fig:goal-curve}
\end{figure}

\begin{lemma}[Existence of linear weights $(a, c)$]\label{lem:affine-majorant}
There exist $a, c \ge 0$ with $a + c \le 1$ and $a + c\beta = B$ such that
\[
 b(z) \le (1 - a - c) + c\beta z \qquad \text{for all } z \in [0, 1].
\]
\end{lemma}
\begin{proof}
Our goal is to construct an affine majorant of $b(z)$ of
the form $h(z) := (1-a-c)+c\beta z$, where the weights
$a,c$ satisfy the conditions in the lemma.
To see what these conditions impose on the line, let
$v := c\beta$ denote its slope.
The requirement $a+c\beta=B$ then gives
$a=B-v$ and $c=v/\beta$, so the nonnegativity of $a,c$
is equivalent to $v\in[0,B]$.
Using $1/\beta-1=t^2$, we can therefore write
\[
    h(z)
    = 1-(B-v)-\frac{v}{\beta}+vz
    = (1-B)+v(z-t^2).
\]
The remaining condition $a+c\le 1$ is equivalent to
$h(0)\ge 0$.

Thus, we need to find a line passing through the fixed point
$P=(t^2,1-B)$, with slope $v\in[0,B]$ and nonnegative
intercept, that lies above $b(z)$ throughout $[0,1]$.
Recall that $B=1/(1+t)$, so
\[
    \frac{t^2}{t+t^2}=\frac{t}{1+t}=1-B.
\]
Hence $P$ lies on the concave curve $z/(t+z)$.
A natural candidate for the majorant is the tangent to this
curve at $P$, since $b(z)\le z/(t+z)$ everywhere.
However, the slope of this tangent is $1/[t(1+t)^2]$,
which lies in the admissible range $[0,B]$ precisely when
$t^2\ge 1-t$.

This suggests two constructions, illustrated in
Figure~\ref{fig:goal-curve}.
When $t^2\ge 1-t$, we take the tangent at $P$.
Otherwise, we take the largest admissible slope $v=B$;
the resulting line passes through both $P$ and the kink
$(1-t,1-t)$ where the two branches of $b(z)$ meet.
We verify below that both constructions yield the desired
majorant with a nonnegative intercept.

\begin{itemize}
    \item \emph{Case $t(1 + t) \ge 1$ (equivalently $t^2 \ge 1 - t$).} Set $v := \frac{1}{t(1 + t)^2}$, which satisfies $0 < v \le \frac{1}{1 + t} = B$. Then $h(0) = \frac{t}{1 + t} - \frac{t}{(1 + t)^2} = \frac{t^2}{(1 + t)^2} > 0$, and for every $z \in [0, 1]$,
    \[
     h(z) - b(z) \ge h(z) - \frac{z}{t + z} = \frac{(z - t^2)^2}{t(1 + t)^2(t + z)} \ge 0.
    \]
    \item \emph{Case $t(1 + t) < 1$ (equivalently $t^2 < 1 - t$).} Set $v := B = \frac{1}{1 + t}$ (so $a = 0$ and $c = B/\beta$), giving $h(z) = B(z + t - t^2)$ and $h(0) = B t(1 - t) > 0$. For $z \in [0, 1 - t]$, we have $b(z) = z$ and $h(z) - z = B t(1 - t - z) \ge 0$. For $z \in [1 - t, 1]$, we have $b(z) = z/(t + z)$ and
    \[
     h(z) - \frac{z}{t + z} = \frac{\bigl(z - (1 - t)\bigr)(z - t^2)}{(1 + t)(t + z)} \ge 0,
    \]
    since $z \ge 1 - t > t^2$. \qedhere
\end{itemize}
\end{proof}

\begin{proof}[Proof of Theorem~\ref{thm:main} for finite supports and $\beta < 1$]
Run the Continuation-Envelope Policy~\eqref{eq:reach} with eligibility goals $b_x = b(z_x)$ from~\eqref{eq:eligible-goal} and parameter $t$ from~\eqref{eq:t-B-def}. Fix any arrival permutation $\sigma$ and any target $x \in \mathcal{X}$: if $z_x > 1 - t$, Lemma~\ref{lem:lower-target}  gives $\Prob(Y_P^\sigma \ge x) \ge B z_x$; if $z_x \le 1 - t$, then $b_x = z_x$ and Lemmas~\ref{lem:cont-bound} and~\ref{lem:affine-majorant} yield $\Prob(Y_P^\sigma \ge x) \ge (a + c\beta) z_x = B z_x$. By Lemma~\ref{lem:targets-to-utilities}, $P$ achieves $\E[u(Y_P^\sigma)] \ge B\,\E[u(M)]$ simultaneously for every permutation $\sigma$ and every utility $u \in \cU$, and rationalizing $B - 1/2$ with $\beta = 1/2 + \delta$ gives
\[
 B - \frac12
 = \frac{\sqrt{\beta} - \sqrt{1 - \beta}}{2(\sqrt{\beta} + \sqrt{1 - \beta})}
 = \frac{2\beta - 1}{2\bigl(1 + 2\sqrt{\beta(1 - \beta)}\bigr)}
 = \frac{\delta}{1 + \sqrt{1 - 4\delta^2}}
 = \Phi(\delta). \qedhere
\]
\end{proof}

\paragraph{Dependence on $\beta$ and calibration of $\delta$.}
The eligibility goals $b_x$ in~\eqref{eq:eligible-goal} depend on $\beta = 1/2 + \delta$, where $\delta \in [0, \Delta(I)]$. Because $\Delta(I)$ is determined solely by the known item distributions, it can be computed upfront before arrivals begin, and supplying any certified lower bound $\delta \le \Delta(I)$ yields a universal guarantee of $1/2 + \Phi(\delta) \ge 1/2 + \delta/2$. In Section~\ref{app:poly-calib}, we show that for explicit finite-support instances with rational probabilities, a certified lower bound $d \in [\Delta(I)/5, \Delta(I)]$ can be computed in polynomial time, yielding a polynomial-time universal stopping rule with guarantee at least $1/2 + \Delta(I)/10$. The endpoint $\beta = 1$ (as well as arbitrary nonnegative distributions) is handled by compactness in Appendix~\ref{sec:general}.

\section{Polynomial-Time Approximation of $\Delta(I)$: Proof of Theorem~\ref{thm:poly-calib}}\label{app:poly-calib}
The Continuation-Envelope Policy can be calibrated using any certified lower bound on $\Delta(I)$. We now show how to compute such a lower bound that approximates $\Delta(I)$ within a constant factor.

Recall that $M = \max_{i=1}^n X_i$.  Computing $\Delta(I)$ requires minimizing the excess gain $V_\sigma(u)/\mathbb{E}[u(M)]-1/2$ jointly over
all $n!$ arrival orders and all monotone utilities
$u\in\mathcal{U}$. The main difficulty is that we
need a multiplicative approximation to this excess,
which can be arbitrarily small, rather than to the
competitive ratio itself.

We prove Theorem~\ref{thm:poly-calib} in two main steps. Subsections~\ref{app:excess-utility}---~\ref{app:single-step} relate $\Delta(I)$ to a simpler proxy objective that decouples the stopping value into a sum over items and restricts the upper part of the utility to a single step.
We show that this is without loss for this
proxy, and that its optimal value $\Psi_*$ satisfies
\[
    2\Delta(I)\le\Psi_*
    \le\frac{4\Delta(I)}{1-2\Delta(I)}
\]
whenever $\Delta(I)<1/2$.

Second, in Subsection~\ref{app:lp-relaxation}, we formulate a polynomial-size linear programming relaxation of the proxy problem. By simultaneously rounding the fractional arrival order and the lower part of the utility, we approximate $\Psi_*$ within a factor of $2$.
Finally, capping this LP value at~$1/2$ yields the $5$-approximation~$d$ and completes the proof of Theorem~\ref{thm:poly-calib}.

\subsection{The excess decomposition of utilities}\label{app:excess-utility}

Our goal is to approximate $\Delta(I) = \inf_{\sigma,\, u \in \mathcal{U}} \bigl(V_\sigma(u)/\mathbb{E}[u(M)] - 1/2\bigr)$ by searching for an adversarial arrival order~$\sigma$ and monotone utility $u \in \mathcal{U}$ whose ratio $V_\sigma(u)/\mathbb{E}[u(M)]$ is as close to~$1/2$ as possible.

Because the ratio $V_\sigma(u)/\mathbb{E}[u(M)]$ is unchanged when $u$ is multiplied by a positive constant, we can measure utilities against the reference value~$1$, and our proofs will perform various normalizations against this reference value. For instance, in the classical $1/2$-tight example---a deterministic item of value~$1$ followed by a rare item worth $1/\varepsilon$ with probability~$\varepsilon$---this normalization places the online optimum at~$1$ and the prophet's expected value near~$2$.

Throughout, the reference value $1$ remains fixed.
Whenever we rescale the entire utility, we take its
decomposition into the parts below and above $1$
after rescaling.

\paragraph{Splitting a utility into its parts below and above~$1$.} Our starting point is the classical threshold-surplus decomposition used in proofs of prophet inequalities
(see, e.g.,~\cite{sc,zhang2026threshold}).
We retain both parts of this decomposition explicitly,
since we will subsequently optimize over the shape of
the utility function.

For any utility $u \in \mathcal{U}$, define its part below~$1$ and its surplus above~$1$ by
\[
    B(x) := \min\{u(x), 1\} \in [0, 1], \qquad
    J(x) := (u(x) - 1)^+ \ge 0,
\]
so that $u(x) = B(x) + J(x)$. Conversely, if a utility is written as $u = \hat{B} + \hat{J}$ with $0 \le \hat{B} \le 1$, $\hat{J} \ge 0$, and $\hat{B}(x) = 1$ whenever $\hat{J}(x) > 0$, then necessarily $\hat{B}(x) = \min\{u(x), 1\}$ and $\hat{J}(x) = (u(x) - 1)^+$ (since $u(x) = \hat{B}(x) \le 1$ when $\hat{J}(x) = 0$, and $u(x) = 1 + \hat{J}(x) > 1$ when $\hat{J}(x) > 0$). Because $z \mapsto \min\{z, 1\}$ and $z \mapsto (z - 1)^+$ are nondecreasing and sum to~$z$, we have $u(M) = B(M) + J(M)$ pointwise, and hence
\begin{equation}\label{eq:max-split}
    \mathbb{E}[u(M)] = \mathbb{E}[B(M)] + \mathbb{E}[J(M)].
\end{equation}
Whenever a utility is specified only on the support values, we extend it to a nondecreasing step function on \([0,\infty)\) in the obvious way.

For any arrival order~$\sigma$, write
\[
    e_i := \mathbb{E}[J(X_i)], \qquad
    E := \sum_{i=1}^n e_i, \qquad
    s_i := \sum_{h \text{ after } i \text{ in } \sigma} e_h
\]
for item~$i$'s expected surplus above~$1$, the total expected surplus above~$1$ across all items, and the expected surplus above~$1$ from items arriving strictly after item~$i$ in~$\sigma$. Note that 
$$\mathbb E[J(M)] \le \sum_{i=1}^n \mathbb E[J(X_i)] = \sum_{i=1}^n e_i = E,$$
so that 
\begin{equation}\label{eq:1plusE} 
\mathbb E[u(M)] = \mathbb E[B(M)] + \mathbb E[J(M)] \le 1 + E,
\end{equation}
facts we will use repeatedly below.

\paragraph{Comparing Bellman increments and upper surpluses.}
Before defining our proxy objective, we establish a connection between the expected
upper surpluses and the backward-induction values of
the informed dynamic program, which will be crucial for bounding the approximation of the proxy objective. 

Fix a utility $u\in\mathcal{U}$ and an arrival order
$\sigma$, relabeling the items without loss of
generality as $1,\dots,n$. Set $s_0:=E$, so that
$s_{i-1}=s_i+e_i$ for every $i$.
Let
\[
    v_{n+1}:=0,\qquad
    v_i:=\mathbb{E}[\max\{u(X_i),v_{i+1}\}]
    \quad (i=n,\dots,1)
\]
be the backward-induction values of the informed
dynamic program. Thus,
\[
    0=v_{n+1}\le v_n\le\cdots\le v_1=V_\sigma(u).
\]
The Bellman increment $v_i-v_{i+1}$ measures the
additional expected utility from having access to
item $i$, rather than starting directly with the
remaining items, and satisfies
\[
    v_i-v_{i+1}
    =\mathbb{E}[(u(X_i)-v_{i+1})^+].
\]

The key observation is that for any continuation value
$t\in[0,1]$, we have the pointwise identity
\[
    (u(X_i)-t)^+
    =J(X_i)+(B(X_i)-t)^+.
\]
Indeed, if $u(X_i)\le 1$, then $J(X_i)=0$ and
$B(X_i)=u(X_i)$. Otherwise, $B(X_i)=1\ge t$
and both sides equal $1+J(X_i)-t$.
Taking expectations gives
\begin{equation}\label{eq:bellman-surplus-decomp}
    \mathbb{E}[(u(X_i)-t)^+]
    =e_i+\mathbb{E}[(B(X_i)-t)^+],
    \qquad t\in[0,1].
\end{equation}
Intuitively, whenever the continuation value is at
most $1$, the entire upper surplus contributes to
the expected improvement from the current item.
The lower part contributes only to the extent that
it exceeds the continuation value.

We will use two consequences of this observation,
corresponding to two different normalizations of the utility function.

\begin{lemma}[Normalizing the Total Upper Surplus]
\label{lem:bellman-surplus-bound}
Suppose $(u,\sigma)$ satisfies $E\le 1$. Then the suffix surplus sums
underestimate the actual Bellman continuation values:
\[
    v_{i+1}\ge s_i
    \qquad (i=0,\dots,n).
\]
Moreover,
\begin{equation}\label{eq:bellman-surplus-bound}
    E\le V_\sigma(u)
    \le E+\sum_{i=1}^n
        \mathbb{E}[(B(X_i)-s_i)^+].
\end{equation}
\end{lemma}

\begin{proof}
Since $E\le 1$, every suffix surplus $s_i$ lies in $[0,1]$.
We first establish $v_{i+1}\ge s_i$ by backward induction.
The base case is $v_{n+1}=s_n=0$.
For the induction step, suppose $v_{i+1}\ge s_i$.
By monotonicity of the Bellman update and
\eqref{eq:bellman-surplus-decomp} (where we use
$s_i\in[0,1]$),
\begin{align*}
    v_i
    &=\mathbb{E}[\max\{u(X_i),v_{i+1}\}]
    \ge\mathbb{E}[\max\{u(X_i),s_i\}]\\
    &=s_i+\mathbb{E}[(u(X_i)-s_i)^+]
    =s_i+e_i+\mathbb{E}[(B(X_i)-s_i)^+]\\
    &=s_{i-1}+\mathbb{E}[(B(X_i)-s_i)^+]
    \ge s_{i-1}.
\end{align*}
This completes the induction.

Since $v_{i+1}\ge s_i$, the expected improvement from
item $i$ at the actual continuation value $v_{i+1}$
is no larger than its expected improvement at the
reference continuation value $s_i$. Consequently,
\begin{align*}
    v_i-v_{i+1}
    &=\mathbb{E}[(u(X_i)-v_{i+1})^+]\\
    &\le\mathbb{E}[(u(X_i)-s_i)^+]
    =e_i+\mathbb{E}[(B(X_i)-s_i)^+],
\end{align*}
where the final equality follows
from~\eqref{eq:bellman-surplus-decomp}.
Summing over all items and using $v_1\ge s_0=E$
gives~\eqref{eq:bellman-surplus-bound}.
Thus, the positive-part terms bound the discrepancy
between the additive upper surplus $E$ and the actual
informed stopping value $V_\sigma(u)$.
\end{proof}

\begin{lemma}[Normalizing the Informed Stopping Value]
\label{lem:bellman-increments}
Suppose $(u,\sigma)$ satisfies $V_\sigma(u)\le 1$. Then the Bellman increments
satisfy
\begin{equation}\label{eq:bellman-inc}
    v_i-v_{i+1}
    =e_i+\mathbb{E}[(B(X_i)-v_{i+1})^+]
    \qquad (i=1,\dots,n).
\end{equation}
In particular, $e_i\le v_i-v_{i+1}$ for every $i$,
and $E\le V_\sigma(u)$.
\end{lemma}

\begin{proof}
Since $V_\sigma(u)=v_1\le 1$, every actual continuation
value $v_{i+1}$ lies in $[0,1]$, so we can apply
\eqref{eq:bellman-surplus-decomp} directly at
$t=v_{i+1}$ to obtain
\[
    v_i-v_{i+1}
    =\mathbb{E}[(u(X_i)-v_{i+1})^+]
    =e_i+\mathbb{E}[(B(X_i)-v_{i+1})^+],
\]
establishing~\eqref{eq:bellman-inc}.
In particular, the Bellman increments dominate the
expected upper surpluses coordinate-wise:
$e_i\le v_i-v_{i+1}$.
Summing over all items gives
\[
    V_\sigma(u)
    =E+\sum_{i=1}^n
        \mathbb{E}[(B(X_i)-v_{i+1})^+].
\]
Hence $E\le V_\sigma(u)$, and the difference between
the two quantities is exactly the total contribution
of the lower part to the Bellman increments.
\end{proof}

\subsection{Approximating $\Delta(I)$ by a proxy objective}\label{app:single-step-proxy} 
We now proceed to define our proxy objective for
$\Delta(I)$. Suppose we normalize $u$ so that $E=1$.
By~\eqref{eq:1plusE} and
\eqref{eq:bellman-surplus-bound}, we have
$\mathbb{E}[u(M)]\le 2$ and $V_\sigma(u)\ge 1$.
Thus, to construct a utility and arrival order for
which the informed competitive ratio is close to
$1/2$, we would like to achieve two properties
simultaneously:
\begin{enumerate}
    \item The prophet's expected utility is close to
    $2$, so that the deficit $2-\mathbb{E}[u(M)]$
    is small.

    \item The informed stopping value is close to
    $1$. By~\eqref{eq:bellman-surplus-bound}, a
    sufficient condition for this is that the total
    contribution of the lower part, as measured by
    the positive-part terms
    $\sum_{i=1}^n\mathbb{E}[(B(X_i)-s_i)^+]$,
    is small.
\end{enumerate}

This motivates defining, for any utility
$u\in\mathcal{U}$ with $E=1$ and arrival order
$\sigma$, the proxy objective
\begin{equation}\label{eq:proxy-def}
    \Psi(u, \sigma) := 2 - \mathbb{E}[u(M)] + \sum_{i=1}^n \mathbb{E}\bigl[(B(X_i) - s_i)^+\bigr].
\end{equation}

Our first lemma shows that $\Psi(u, \sigma)/2$ directly upper-bounds the excess gain above~$1/2$ of $(u, \sigma)$.

\begin{lemma}[Proxy Upper-Bounds the Excess Gain]\label{lem:proxy-lower}
For every utility $u \in \mathcal{U}$ with $E = 1$ and every arrival permutation~$\sigma$,
\begin{equation}\label{eq:proxy-witness}
    \Delta(I) \le \frac{V_\sigma(u)}{\mathbb{E}[u(M)]} - \frac12 \le \frac{\Psi(u, \sigma)}{2}.
\end{equation}
\end{lemma}
\begin{proof}
The first inequality follows from the definition
of $\Delta(I)$.
For the second, since $E=1$, applying
\eqref{eq:bellman-surplus-bound} gives
\[
    V_\sigma(u)
    \le 1+\sum_{i=1}^n
        \mathbb{E}[(B(X_i)-s_i)^+].
\]
Write $\mu:=\mathbb{E}[u(M)]$. By the definition
of $\Psi(u,\sigma)$, the preceding bound becomes
\[
    V_\sigma(u)
    \le\mu-\bigl(1-\Psi(u,\sigma)\bigr).
\]
Combining this with the trivial bound
$V_\sigma(u)\le\mu$ yields
\[
    V_\sigma(u)
    \le\mu-\bigl(1-\Psi(u,\sigma)\bigr)^+.
\]
Since $0<\mu\le 1+E=2$, dividing by $\mu$
and subtracting $1/2$ gives
\begin{align*}
    \frac{V_\sigma(u)}{\mu}-\frac12
    &\le\frac12
        -\frac{(1-\Psi(u,\sigma))^+}{\mu}
    \le\frac12
        -\frac{(1-\Psi(u,\sigma))^+}{2}
    =\frac{\min\{\Psi(u,\sigma),1\}}{2}
    \le\frac{\Psi(u,\sigma)}{2},
\end{align*}
as desired.
\end{proof}

\subsection{Restricting the class of utilities}\label{app:single-step}

Minimizing  $\Psi(u, \sigma)$ still requires searching over all arrival orders~$\sigma$ and all utilities $u \in \mathcal{U}$ with $E = 1$. We simplify this problem by restricting the part of the utility above~$1$ to a single step. We first show that this restriction is exact for the proxy objective, and then bound the resulting optimum from above in terms of $\Delta(I)$.

\paragraph{Single-step proxy objective.}
List the distinct strictly positive support values of~$I$ as $0 < x_1 < \dots < x_m$, and set $x_0 := 0$. Throughout this section, abbreviate
\[
    p_{i,\ell} := \mathbb{P}(X_i \ge x_\ell), \qquad
    z_\ell := \mathbb{P}(M \ge x_\ell) > 0
    \qquad (i \in \{1, \dots, n\},\; \ell \in \{1, \dots, m\}),
\]
and for each $k \in \{1, \dots, m\}$, set
\[
    \lambda_k := \sum_{i=1}^n p_{i,k} \ge z_k > 0, \qquad
    w_i^{(k)} := \frac{p_{i,k}}{\lambda_k} \quad (i = 1, \dots, n),
\]
so that $\sum_{i=1}^n w_i^{(k)} = 1$.

Restricting the part above~$1$ to a single step at one positive support value $x_k$ ($k \in \{1, \dots, m\}$) and scaling it so that $E = 1$ uniquely determines
\[
    J_k(x) := \frac{1}{\lambda_k}\,\mathbf{1}_{\{x \ge x_k\}}.
\]
Once $k$ is fixed, item~$i$'s expected surplus above~$1$ is $e_i = \mathbb{E}[J_k(X_i)] = w_i^{(k)}$ (summing to~$1$), and $\mathbb{E}[J_k(M)] = z_k/\lambda_k$. For $u = B + J_k$ to be a valid nondecreasing utility whose parts below and above~$1$ are $B$ and $J_k$, the function $B$ on $\{x_0, x_1, \dots, x_m\}$ must satisfy
\begin{equation}\label{eq:lp-B}
    B(x_0) = 0, \qquad
    0 \le B(x_1) \le B(x_2) \le \dots \le B(x_k) = 1, \qquad
    B(x_a) = 1 \quad (k \le a \le m).
\end{equation}
Conversely, for any $B$ satisfying~\eqref{eq:lp-B}, the utility $u = B + J_k$ is nondecreasing with $u(0) = 0$ and $0 < z_k/\lambda_k \le \mathbb{E}[u(M)] \le 1 + 1/\lambda_k < \infty$ (so $u \in \mathcal{U}$), its parts below and above~$1$ are $B$ and $J_k$ (since $B(x) = 1$ whenever $J_k(x) > 0$), and $E = 1$.

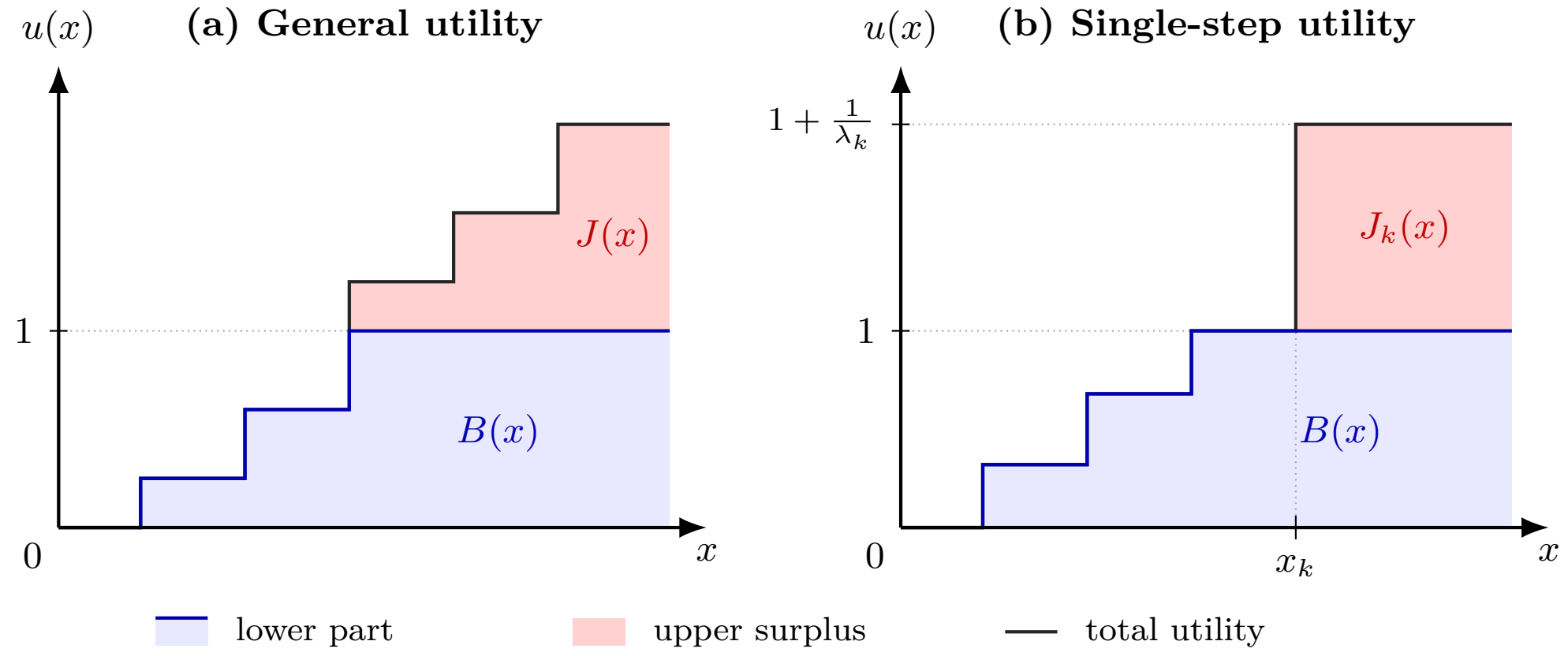
\begin{figure}[htbp]
\centering
\begin{tikzpicture}[
    >=Latex,
    font=\footnotesize,
    x=1.25cm, y=1.65cm
]

\begin{scope}

    \node[font=\footnotesize] at (2.05,2.55)
        {\textbf{(a) General utility}};

    \fill[blue!9]
        (0,0) -- (0.55,0)
        -- (0.55,0.25) -- (1.25,0.25)
        -- (1.25,0.60) -- (1.95,0.60)
        -- (1.95,1) -- (4.10,1)
        -- (4.10,0) -- cycle;

    \fill[red!18]
        (1.95,1)
        -- (1.95,1.25) -- (2.65,1.25)
        -- (2.65,1.60) -- (3.35,1.60)
        -- (3.35,2.05) -- (4.10,2.05)
        -- (4.10,1) -- cycle;

    \draw[gray!65, densely dotted]
        (0,1) -- (4.10,1);

    \draw[black!85, thick]
        (0,0) -- (0.55,0)
        -- (0.55,0.25) -- (1.25,0.25)
        -- (1.25,0.60) -- (1.95,0.60)
        -- (1.95,1.25) -- (2.65,1.25)
        -- (2.65,1.60) -- (3.35,1.60)
        -- (3.35,2.05) -- (4.10,2.05);

    \draw[blue!70!black, thick]
        (0,0) -- (0.55,0)
        -- (0.55,0.25) -- (1.25,0.25)
        -- (1.25,0.60) -- (1.95,0.60)
        -- (1.95,1) -- (4.10,1);

    \draw[->, thick] (0,0) -- (4.35,0)
        node[below] {$x$};
    \draw[->, thick] (0,0) -- (0,2.35)
        node[above] {$u(x)$};

    \node[below left] at (0,0) {$0$};
    \draw (-0.06,1) -- (0.06,1);
    \node[left] at (-0.06,1) {$1$};

    \node[blue!70!black] at (2.95,0.48)
        {$B(x)$};
    \node[red!75!black] at (3.72,1.48)
        {$J(x)$};

\end{scope}

\begin{scope}[shift={(5.65,0)}]

    \node[font=\footnotesize] at (2.05,2.55)
        {\textbf{(b) Single-step utility}};

    \fill[blue!9]
        (0,0) -- (0.55,0)
        -- (0.55,0.32) -- (1.25,0.32)
        -- (1.25,0.68) -- (1.95,0.68)
        -- (1.95,1) -- (4.10,1)
        -- (4.10,0) -- cycle;

    \fill[red!18]
        (2.65,1) -- (2.65,2.05)
        -- (4.10,2.05) -- (4.10,1)
        -- cycle;

    \draw[gray!65, densely dotted]
        (0,1) -- (4.10,1);
    \draw[gray!65, densely dotted]
        (2.65,0) -- (2.65,2.05);
    \draw[gray!65, densely dotted]
        (0,2.05) -- (2.65,2.05);

    \draw[black!85, thick]
        (0,0) -- (0.55,0)
        -- (0.55,0.32) -- (1.25,0.32)
        -- (1.25,0.68) -- (1.95,0.68)
        -- (1.95,1) -- (2.65,1)
        -- (2.65,2.05) -- (4.10,2.05);

    \draw[blue!70!black, thick]
        (0,0) -- (0.55,0)
        -- (0.55,0.32) -- (1.25,0.32)
        -- (1.25,0.68) -- (1.95,0.68)
        -- (1.95,1) -- (4.10,1);

    \draw[->, thick] (0,0) -- (4.35,0)
        node[below] {$x$};
    \draw[->, thick] (0,0) -- (0,2.35)
        node[above] {$u(x)$};

    \node[below left] at (0,0) {$0$};

    \draw (-0.06,1) -- (0.06,1);
    \node[left] at (-0.06,1) {$1$};

    \draw (-0.06,2.05) -- (0.06,2.05);
    \node[left, font=\scriptsize] at (-0.06,2.05)
        {$1+\frac{1}{\lambda_k}$};

    \draw (2.65,-0.06) -- (2.65,0.06);
    \node[below] at (2.65,-0.06) {$x_k$};

    \node[blue!70!black] at (2.95,0.48)
        {$B(x)$};
    \node[red!75!black, align=center] at (3.38,1.52)
        {$J_k(x)$};

\end{scope}

\begin{scope}[shift={(0.65,-0.53)}, font=\scriptsize]

    \fill[blue!9] (0,-0.07) rectangle (0.35,0.07);
    \draw[blue!70!black, thick] (0,0.07) -- (0.35,0.07);
    \node[anchor=west] at (0.43,0)
        {lower part};

    \fill[red!18] (2.80,-0.07) rectangle (3.15,0.07);
    \node[anchor=west] at (3.23,0)
        {upper surplus};

    \draw[black!85, thick] (5.70,0) -- (6.05,0);
    \node[anchor=west] at (6.13,0)
        {total utility};

\end{scope}

\end{tikzpicture}
\caption{Restricting the class of utilities.
(a) A general utility $u=B+J$, decomposed into its part
$B$ below $1$ (blue) and its surplus $J$ above $1$ (red).
(b) A single-step utility $u=B+J_k$, where
$J_k(x)=\lambda_k^{-1}\mathbf{1}\{x\ge x_k\}$.
The lower part $B$ remains nondecreasing and can be
optimized freely subject to $B(0)=0$ and $B(x)=1$
for $x\ge x_k$.}
\label{fig:single-step-utility}
\end{figure}

Figure~\ref{fig:single-step-utility} illustrates this
restriction: while the lower part $B$ retains its
flexibility, the entire surplus above $1$ is concentrated
in a single jump at $x_k$.

For each threshold $k \in \{1, \dots, m\}$, define the single-step proxy optimum
\begin{equation}\label{eq:psi-star}
    \Psi_k := \inf_{B,\, \sigma} \Psi(B + J_k, \sigma), \qquad
    \Psi_* := \min_{1 \le k \le m} \Psi_k,
\end{equation}
where the infimum runs over all arrival permutations~$\sigma$ and all lower parts~$B$ satisfying~\eqref{eq:lp-B}. By Lemma~\ref{lem:proxy-lower}, we immediately have $$2\Delta(I) \le \Psi_*.$$

\paragraph{The single-step restriction is without loss.} The next two lemmas show that the single-step
restriction is exact for the proxy objective.
For a fixed arrival order and threshold index,
we first optimize out the lower part $B$ to obtain
a linear expression in the expected upper
surpluses (Lemma~\ref{lem:lower-part-opt}).
Since the upper part of any utility with $E=1$
is a convex combination of the normalized single
steps $J_k$, this linearity allows us to replace
it with a single step, while re-optimizing $B$,
without increasing the proxy objective
(Lemma~\ref{lem:single-step-exact}). These lemmas reduce the search over all possible upper
parts of the utility to just $m$ choices of the
jump location.

In the next lemma, we fix an arrival order~$\sigma$,
relabeled without loss of generality as $1,\dots,n$,
and a threshold index $k\in\{1,\dots,m\}$.
We restrict the lower part $B$ to satisfy
\eqref{eq:lp-B} at threshold~$k$.
Our goal is to understand how the optimal choice
of $B$ depends on the weights defining the suffix
terms in the lower-part objective. 

The idea is to view $B$ as a collection of horizontal
utility layers between heights $0$ and $1$.
Since $B$ is nondecreasing, at any given height
$h\in(0,1)$ there is a quality threshold $x_\ell$
such that precisely the values at or above $x_\ell$
have lower utility exceeding $h$.
Moreover, since $B(x_k)=1$, this threshold must
satisfy $\ell\le k$.

Consider the contribution of such a layer to the
proxy objective. If the layer uses threshold
$x_\ell$, the prophet fails to reach this layer
with probability $1-z_\ell$, contributing to the
deficit in the prophet's expected utility.
On the other hand, suppose that only the items in
the suffix $i,i+1,\dots,n$ have continuation terms
below the height of this layer.
Then these are precisely the items that contribute
to the positive-part terms at this height, and
their total contribution is
$\sum_{j=i}^n p_{j,\ell}$.
Thus, the minimum cost per unit height when the
contributing items form the suffix $i,\dots,n$ is
\begin{equation}\label{eq:lower-part-coeff}
    c_i := \min_{1\le\ell\le k}
    \left(
        \underbrace{1-z_\ell}_{\text{prophet deficit}}
        +
        \underbrace{\sum_{j=i}^n p_{j,\ell}}
            _{\text{suffix contribution}}
    \right)
    \qquad (i=1,\dots,n).
\end{equation}

The following lemma shows that the expected upper
surpluses determine how much of the unit-height
utility interval is associated with each suffix.
By optimizing the lower utility, we can achieve
a cost of exactly $c_i$ per unit height on average
over the corresponding interval, giving a linear
expression in the surplus weights.

\begin{lemma}[Optimizing the Lower Part]\label{lem:lower-part-opt}
Fix an arrival order $\sigma$ and a threshold index
$k$, and let $c_1,\dots,c_n$ be the coefficients
defined in~\eqref{eq:lower-part-coeff}.
For any nonnegative weights $\omega_1, \dots, \omega_n$ summing to~$1$, set $\tau_i := \sum_{j=i+1}^n \omega_j$ ($i = 1, \dots, n$, with $\tau_n := 0$). Then
\begin{equation}\label{eq:lower-part-optimum}
    \min_{B \text{ satisfying }\eqref{eq:lp-B}}
    \left(1 - \mathbb{E}[B(M)] + \sum_{i=1}^n \mathbb{E}\bigl[(B(X_i) - \tau_i)^+\bigr]\right)
    = \sum_{i=1}^n \omega_i c_i.
\end{equation}
In particular, the minimum in~\eqref{eq:lower-part-optimum} is linear in the weights $(\omega_i)$, with nonnegative coefficients $(c_i)$ that depend only on~$\sigma$,~$k$, and the item distributions, and not on the utility function.
\end{lemma}

The preceding discussion suggests partitioning the
unit-height interval into bands between consecutive
suffix weights $\tau_i$. Each such band has height
$\omega_i$ and minimum cost per unit height $c_i$.
Optimizing the bands independently gives the desired
lower bound. The subtlety is that independently
chosen thresholds need not correspond to the height
layers of a single monotone utility. We show that
a weighted sum of the minimizing threshold indicators
nevertheless attains this lower bound.

\begin{proof}[Proof of Lemma~\ref{lem:lower-part-opt}]
Note first that $c_i \ge 0$ for every~$i$, since $z_\ell \le 1$ and $p_{j,\ell} \ge 0$. Set $\tau_0 := 1$; since $\sum_{j=1}^n \omega_j = 1$, we have $1 = \tau_0 \ge \tau_1 \ge \dots \ge \tau_n = 0$ and $\tau_{i-1} - \tau_i = \omega_i$ for every $i \in \{1, \dots, n\}$.

\emph{Lower bound.}
Fix any $B$ satisfying~\eqref{eq:lp-B}. For each height $h \in (0, 1)$, since $B(x_k) = 1 > h$, the set $\{\ell \in \{1, \dots, k\} : B(x_\ell) > h\}$ is nonempty, so we may define
\[
    \ell(h) := \min\bigl\{\ell \in \{1, \dots, k\} : B(x_\ell) > h\bigr\}.
\]
On the support $\{x_0, x_1, \dots, x_m\}$, we have $B(x) > h$ if and only if $x \ge x_{\ell(h)}$: if $x \ge x_{\ell(h)}$ then $B(x) \ge B(x_{\ell(h)}) > h$ by monotonicity of~$B$, while if $x < x_{\ell(h)}$ then either $x = x_0 = 0$ (giving $B(0) = 0 < h$) or $x = x_r$ for some $r < \ell(h)$ (giving $B(x_r) \le h$ by minimality of $\ell(h)$). Consequently, $\mathbb{P}(B(M) > h) = z_{\ell(h)}$ and $\mathbb{P}(B(X_j) > h) = p_{j,\ell(h)}$ for every $j \in \{1, \dots, n\}$.

Using the pointwise identities $\theta = \int_0^1 \mathbf{1}_{\{\theta > h\}}\,dh$ and $(\theta - \tau_j)^+ = \int_{\tau_j}^1 \mathbf{1}_{\{\theta > h\}}\,dh$ (valid for all $\theta, \tau_j \in [0, 1]$) and taking expectations yields
\[
    \mathbb{E}[B(M)] = \int_0^1 z_{\ell(h)}\,dh, \qquad
    \mathbb{E}\bigl[(B(X_j) - \tau_j)^+\bigr]
    = \int_{\tau_j}^1 p_{j,\ell(h)}\,dh
    = \int_0^1 \mathbf{1}_{\{\tau_j < h\}}\, p_{j,\ell(h)}\,dh.
\]
Combining these identities gives
\[
    1 - \mathbb{E}[B(M)] + \sum_{j=1}^n \mathbb{E}\bigl[(B(X_j) - \tau_j)^+\bigr]
    = \int_0^1 \left(1 - z_{\ell(h)} + \sum_{j : \tau_j < h} p_{j,\ell(h)}\right) dh.
\]
Partition $(0, 1)$ into the intervals $(\tau_i, \tau_{i-1})$ for $i = 1, \dots, n$, ignoring their finitely many endpoints (and any empty intervals with $\omega_i = 0$). Whenever $h \in (\tau_i, \tau_{i-1})$, every $j \ge i$ satisfies $\tau_j \le \tau_i < h$ whereas every $j < i$ satisfies $\tau_j \ge \tau_{i-1} > h$, so $\{j : \tau_j < h\} = \{i, i+1, \dots, n\}$. By~\eqref{eq:lower-part-coeff}, the integrand on $(\tau_i, \tau_{i-1})$ is therefore at least~$c_i$, and integrating over all~$n$ intervals gives
\begin{align*}
    1 - \mathbb{E}[B(M)] + \sum_{j=1}^n \mathbb{E}\bigl[(B(X_j) - \tau_j)^+\bigr]
    & = \sum_{i=1}^n \int_{\tau_i}^{\tau_{i-1}} \left(1 - z_{\ell(h)} + \sum_{j=i}^n p_{j,\ell(h)}\right) dh \\
    & \ge \sum_{i=1}^n (\tau_{i-1} - \tau_i) c_i 
     = \sum_{i=1}^n \omega_i c_i.
\end{align*}

\begin{figure}[htbp]
\centering
\begin{tikzpicture}[
    >=Latex,
    font=\footnotesize,
    x=1cm, y=4.4cm
]
    \def\lowband{0.45}
    \def\highband{0.75}
    \def\sliceheight{0.60}

    \fill[blue!9]
        (0,\lowband) rectangle (4.50,\highband);
    \draw[gray!60, densely dotted]
        (0,\lowband) -- (4.50,\lowband);
    \draw[gray!60, densely dotted]
        (0,\highband) -- (4.50,\highband);
    \draw[gray!55, densely dotted]
        (0,1) -- (3.50,1);

    \draw[gray!60, densely dotted]
        (2.40,0) -- (2.40,\sliceheight);
    \draw[gray!50, densely dotted]
        (3.50,0) -- (3.50,1);

    \draw[blue!70!black, very thick]
        (0,0) -- (0.65,0)
        -- (0.65,0.18) -- (1.50,0.18)
        -- (1.50,0.38) -- (2.40,0.38)
        -- (2.40,0.69) -- (3.50,0.69)
        -- (3.50,1) -- (4.50,1);
    \node[above, blue!70!black]
        at (4.05,1) {$B(x)$};

    \draw[red!75!black, dashed, thick]
        (0,\sliceheight) -- (2.40,\sliceheight);
    \draw[red!75!black, very thick]
        (2.40,\sliceheight) -- (4.50,\sliceheight);
    \fill[red!75!black]
        (2.40,\sliceheight) circle (1.6pt);
    \node[red!75!black, below, font=\scriptsize]
        at (3.46,\sliceheight) {$B(x)>h$};

    \draw[->, thick] (0,0) -- (4.72,0)
        node[below] {$x$};
    \draw[->, thick] (0,0) -- (0,1.12)
        node[above] {height};

    \node[left=2pt] at (0,1) {$\tau_0=1$};
    \node[left=2pt] at (0,\highband) {$\tau_{i-1}$};
    \node[left=2pt, red!75!black]
        at (0,\sliceheight) {$h$};
    \node[left=2pt] at (0,\lowband) {$\tau_i$};
    \node[below left=2pt] at (0,0) {$\tau_n=0$};

    \draw (2.40,-0.015) -- (2.40,0.015);
    \node[below=3pt] at (2.40,0) {$x_{\ell(h)}$};
    \draw (3.50,-0.015) -- (3.50,0.015);
    \node[below=3pt] at (3.50,0) {$x_k$};

    \draw[<->, blue!70!black, thick]
        (4.75,\lowband) -- (4.75,\highband);
    \node[right=2pt, blue!70!black]
        at (4.75,\sliceheight) {$\omega_i$};

    \begin{scope}[shift={(6.05,0)}]

        \node[anchor=west, font=\footnotesize]
            at (0,0.98) {
                \textbf{At height $h\in(\tau_i,\tau_{i-1})$:}
            };

        \node[anchor=west, gray!80!black]
            at (0,0.83) {Arrival order};

        \node[
            draw=gray!45,
            fill=gray!9,
            rounded corners=2pt,
            minimum width=2.15cm,
            minimum height=0.58cm
        ] (inactive) at (1.08,0.67)
            {$1,\dots,i-1$};

        \node[
            draw=blue!55!black,
            fill=blue!9,
            rounded corners=2pt,
            minimum width=2.15cm,
            minimum height=0.58cm
        ] (active) at (3.55,0.67)
            {$i,\dots,n$};

        \draw[->, gray!70]
            (inactive.east) -- (active.west);

        \node[align=center, gray!80!black,
              font=\scriptsize]
            at (1.08,0.51) {
                Inactive items\\
                $\tau_j>h$
            };

        \node[align=center, blue!70!black,
              font=\scriptsize]
            at (3.55,0.51) {
                Contributing items\\
                $\tau_j<h$
            };

        \node[anchor=west] at (0,0.30)
            {Cost per unit height at threshold $x_{\ell(h)}$:};

        \node[anchor=west] at (0,0.05) {
            $\underbrace{1-z_{\ell(h)}}
                _{\text{prophet deficit}}
            +
            \underbrace{\displaystyle\sum_{j=i}^n
                p_{j,\ell(h)}}
                _{\text{suffix contribution}}$
        };

    \end{scope}

\end{tikzpicture}
\caption{Height-layer decomposition of the lower-part
objective in Lemma~\ref{lem:lower-part-opt}.
A horizontal slice at height $h$ determines the threshold
$x_{\ell(h)}$ at which the lower utility first exceeds $h$:
the solid red segment corresponds to values with
$B(x)>h$.
The shaded height band $(\tau_i,\tau_{i-1})$ has height
$\omega_i=\tau_{i-1}-\tau_i$.
Throughout this band, only items $i,\dots,n$ contribute
to the positive-part terms, since these are precisely
the items with $\tau_j<h$.
Although the quality threshold $x_{\ell(h)}$ may vary
within the band, the contributing suffix remains fixed.
Minimizing the cost per unit height over all feasible
quality thresholds gives the coefficient $c_i$.}
\label{fig:lower-part-layers}
\end{figure}
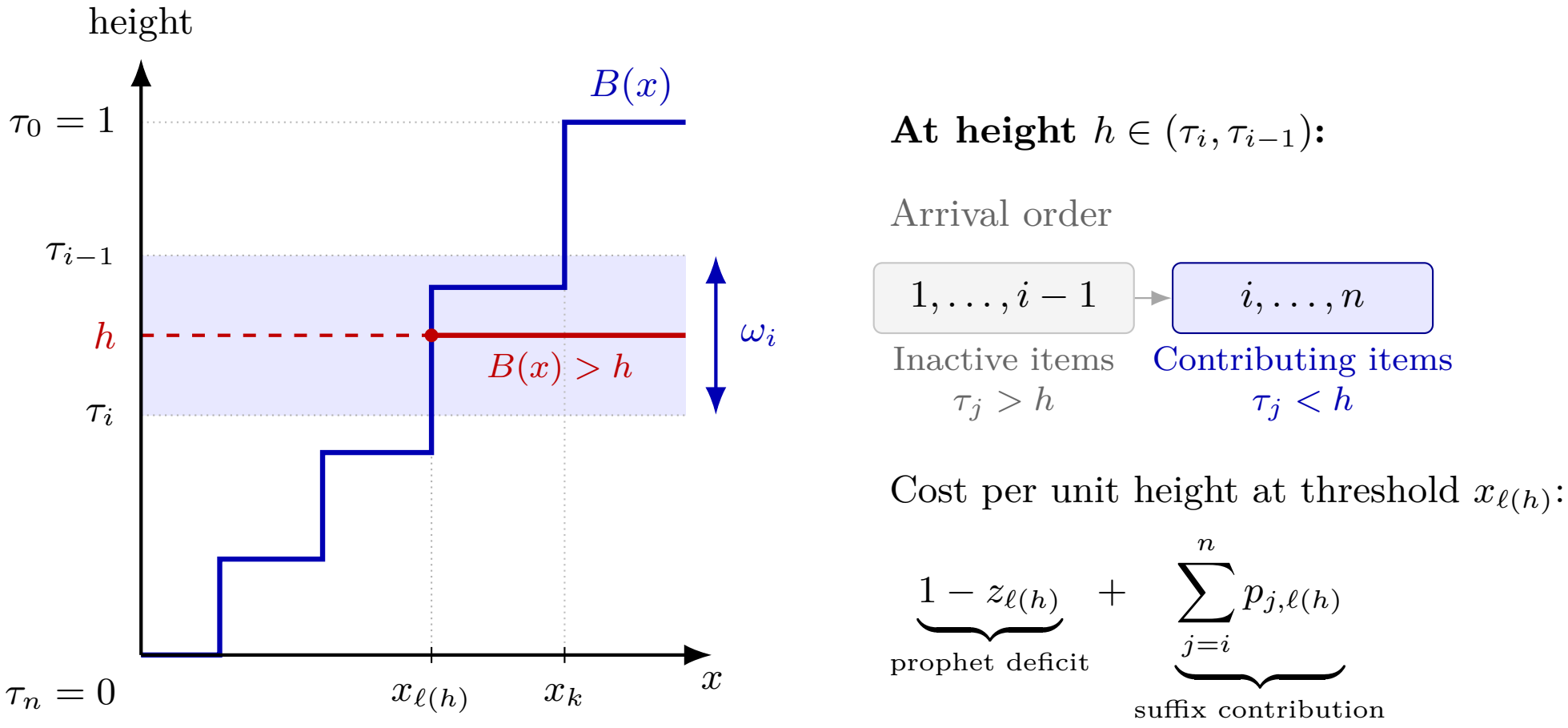

\emph{Attainment.}
For each $i \in \{1, \dots, n\}$, choose an index $\ell_i \in \{1, \dots, k\}$ attaining the minimum in~\eqref{eq:lower-part-coeff}, so that $c_i = 1 - z_{\ell_i} + \sum_{j=i}^n p_{j,\ell_i}$, and define
\[
    B^\star(x) := \sum_{i=1}^n \omega_i\,\mathbf{1}_{\{x \ge x_{\ell_i}\}}
    \qquad (x \in \{x_0, x_1, \dots, x_m\}).
\]
Because the weights $\omega_i$ are nonnegative and sum to~$1$, and $1 \le \ell_i \le k$ for every~$i$, the function $B^\star$ is nondecreasing with $B^\star(x_0) = 0$, $0 \le B^\star \le 1$, and $B^\star(x_a) = 1$ for all $a \ge k$; thus $B^\star$ satisfies~\eqref{eq:lp-B} (whether or not the indices~$\ell_i$ are ordered). By linearity of expectation and $\sum_{i=1}^n \omega_i = 1$, we have $1 - \mathbb{E}[B^\star(M)] = 1 - \sum_{i=1}^n \omega_i z_{\ell_i} = \sum_{i=1}^n \omega_i(1 - z_{\ell_i})$. Meanwhile, since $\tau_j = \sum_{i=j+1}^n \omega_i$, every item $j \in \{1, \dots, n\}$ satisfies
\[
    B^\star(X_j) - \tau_j
    = \sum_{i=1}^j \omega_i\,\mathbf{1}_{\{X_j \ge x_{\ell_i}\}}
      + \sum_{i=j+1}^n \omega_i\bigl(\mathbf{1}_{\{X_j \ge x_{\ell_i}\}} - 1\bigr)
    \le \sum_{i=1}^j \omega_i\,\mathbf{1}_{\{X_j \ge x_{\ell_i}\}},
\]
as the second sum is nonpositive. Since the right-hand side is nonnegative, taking positive parts preserves the inequality. Taking expectations, summing over $j = 1, \dots, n$, and exchanging the order of summation gives
\[
    \sum_{j=1}^n \mathbb{E}\bigl[(B^\star(X_j) - \tau_j)^+\bigr]
    \le \sum_{j=1}^n \sum_{i=1}^j \omega_i p_{j,\ell_i}
    = \sum_{i=1}^n \omega_i \sum_{j=i}^n p_{j,\ell_i}.
\]
Adding $1 - \mathbb{E}[B^\star(M)] = \sum_{i=1}^n \omega_i(1 - z_{\ell_i})$ yields
\[
    1 - \mathbb{E}[B^\star(M)] + \sum_{j=1}^n \mathbb{E}\bigl[(B^\star(X_j) - \tau_j)^+\bigr]
    \le \sum_{i=1}^n \omega_i \left(1 - z_{\ell_i} + \sum_{j=i}^n p_{j,\ell_i}\right)
    = \sum_{i=1}^n \omega_i c_i.
\]
Together with the lower bound above, this proves~\eqref{eq:lower-part-optimum}.
\end{proof}

Note that in the above proof, although the minimizing thresholds $\ell_i$ are
chosen independently for the different indices $i$, their
weighted sum defines a feasible lower part that attains
the height-layer lower bound. The key consequence of Lemma~\ref{lem:lower-part-opt}
is that optimizing out the lower part $B$ makes its
contribution linear in the surplus weights. We now
exploit this linearity to show that the single-step
restriction on the upper part is without loss for
the proxy objective.

\begin{lemma}[Lossless Single-Step Restriction]\label{lem:single-step-exact}
For every fixed arrival order~$\sigma$, restricting the upper part of the utility to a single step does not change the optimal proxy value:
\[
    \inf_{\substack{u \in \mathcal{U} \\ E = 1}} \Psi(u, \sigma)
    = \min_{1 \le k \le m}\; \inf_{B \text{ satisfying }\eqref{eq:lp-B}} \Psi(B + J_k, \sigma).
\]
In particular, $\inf_{u \in \mathcal{U},\, \sigma : E = 1} \Psi(u, \sigma) = \Psi_*$.
\end{lemma}

\begin{proof}
Fix an arrival order~$\sigma$, relabeled without loss of generality as $1, \dots, n$, and fix any utility $u = B + J \in \mathcal{U}$ with $E = 1$. Since $E = 1 > 0$ and $J(0) = 0$, there is a smallest support index $k \in \{1, \dots, m\}$ with $J(x_k) > 0$. Then $u(x_k) > 1$ and hence $B(x_a) = 1$ for every $a \ge k$, so $B$ satisfies~\eqref{eq:lp-B} at threshold~$k$.

We next write $J$ as a convex combination of the normalized single steps $J_r(x) = \lambda_r^{-1}\mathbf{1}_{\{x \ge x_r\}}$ for $r \in \{k, \dots, m\}$. Because $J$ is nondecreasing and $J(x_0) = \dots = J(x_{k-1}) = 0$, the terms with $r < k$ in the telescoping identity~\eqref{eq:telescope} vanish, leaving
\[
    J(x) = \sum_{r=k}^m \bigl(J(x_r) - J(x_{r-1})\bigr)\,\mathbf{1}_{\{x \ge x_r\}}
    \qquad (x \in \{x_0, x_1, \dots, x_m\}).
\]
Replacing each indicator by $\mathbf{1}_{\{x \ge x_r\}} = \lambda_r J_r(x)$ and defining the weights
\[
    \nu_r := \bigl(J(x_r) - J(x_{r-1})\bigr)\lambda_r \ge 0 \qquad (r = k, \dots, m),
\]
which are nonnegative since $J$ is nondecreasing and $\lambda_r > 0$, gives the representation $J(x) = \sum_{r=k}^m \nu_r J_r(x)$ on $\{x_0, x_1, \dots, x_m\}$.

Recall that for each normalized single step~$J_r$, we have $\mathbb{E}[J_r(X_i)] = p_{i,r}/\lambda_r = w_i^{(r)}$ and $\mathbb{E}[J_r(M)] = z_r/\lambda_r$. Evaluating $J = \sum_{r=k}^m \nu_r J_r$ at $X_i$ and at $M$ and taking expectations by linearity therefore yields
\[
    e_i = \mathbb{E}[J(X_i)] = \sum_{r=k}^m \nu_r w_i^{(r)} \quad (i = 1, \dots, n),
    \qquad
    \mathbb{E}[J(M)] = \sum_{r=k}^m \nu_r \frac{z_r}{\lambda_r}.
\]
Finally, summing the identity for~$e_i$ over $i = 1, \dots, n$, exchanging the order of summation, and using $E = 1$ together with $\sum_{i=1}^n w_i^{(r)} = 1$ gives
\[
    1 = \sum_{i=1}^n e_i
      = \sum_{i=1}^n \sum_{r=k}^m \nu_r w_i^{(r)}
      = \sum_{r=k}^m \nu_r \sum_{i=1}^n w_i^{(r)}
      = \sum_{r=k}^m \nu_r.
\]
Hence $(\nu_r)_{r=k}^m$ is a probability distribution on $\{k, \dots, m\}$, so $J$ is indeed a convex combination of $J_k, \dots, J_m$.

Let $c_1, \dots, c_n$ be the coefficients in~\eqref{eq:lower-part-coeff} for threshold~$k$. Applying Lemma~\ref{lem:lower-part-opt} with $\omega_i = e_i$ (so $\tau_i = s_i$) and substituting the expressions for $e_i$ and $\mathbb{E}[J(M)]$ gives
\begin{equation}\label{eq:psi-convex-lower}
    \Psi(u, \sigma)
    \ge 1 - \mathbb{E}[J(M)] + \sum_{i=1}^n e_i c_i
    = \sum_{r=k}^m \nu_r \left(1 - \frac{z_r}{\lambda_r} + \sum_{i=1}^n w_i^{(r)} c_i\right).
\end{equation}
The RHS is a convex combination and can be re-interpreted as the  proxy value of a single-step utility. For this, we re-optimize the
lower part separately for each $J_r$. Crucially, we retain
the original threshold $k$ when applying Lemma~\ref{lem:lower-part-opt},
so that the coefficients $c_i$ remain unchanged.
This is feasible because $r\ge k$: a lower part that equals
$1$ at and above $x_k$ also equals $1$ at and above $x_r$.

Specifically, applying Lemma~\ref{lem:lower-part-opt} with
weights $\omega_i=w_i^{(r)}$ and suffix sums
$s_i^{(r)}:=\sum_{j=i+1}^n w_j^{(r)}$ produces a lower
part $B^{(r)}$ satisfying~\eqref{eq:lp-B} at threshold $k$ such that
\[
    1-\mathbb E[B^{(r)}(M)]
    +\sum_{i=1}^n
        \mathbb E[(B^{(r)}(X_i)-s_i^{(r)})^+]
    =\sum_{i=1}^n w_i^{(r)}c_i.
\]
Since $r \ge k$, $B^{(r)}$ equals~$1$ at and above~$x_r$ as well, so it satisfies~\eqref{eq:lp-B} at threshold~$r$, making $B^{(r)} + J_r$ a valid single-step utility with $\Psi(B^{(r)} + J_r, \sigma) = 1 - z_r/\lambda_r + \sum_{i=1}^n w_i^{(r)} c_i$. Substituting this into~\eqref{eq:psi-convex-lower} yields
\[
    \Psi(u, \sigma)
    \ge \sum_{r=k}^m \nu_r \Psi(B^{(r)} + J_r, \sigma)
    \ge \min_{k \le r \le m} \Psi(B^{(r)} + J_r, \sigma).
\]
Thus restricting to single-step utilities cannot increase the infimum of $\Psi(u, \sigma)$ for any fixed~$\sigma$; the reverse inequality is immediate because every single-step utility $B + J_r$ lies in~$\mathcal{U}$ with $E = 1$. Taking the infimum over all arrival orders~$\sigma$ gives $\inf_{u \in \mathcal{U},\, \sigma : E = 1} \Psi(u, \sigma) = \Psi_*$.
\end{proof}

\paragraph{Upper bound on $\Psi_*$.}
Having shown that the single-step restriction is exact for the proxy, we now bound $\Psi_*$ from above in terms of $\Delta(I)$ whenever $\Delta(I) < 1/2$. (For $\Delta(I)$ near~$1/2$, $\Psi_*$ itself can grow with~$n$, which is why Subsection~\ref{app:lp-relaxation} caps the final estimator at~$1/2$.)

\begin{lemma}[Single-Step Upper Bound on $\Psi_*$]\label{lem:single-step-upper}
If $\Delta(I) < 1/2$, then
\[
    \Psi_* \le \frac{4\Delta(I)}{1 - 2\Delta(I)}.
\]
\end{lemma}

\begin{proof}
To relate a near-worst utility--order pair $(u, \sigma)$ to the proxy objective, we normalize $u$ so that $V_\sigma(u) = 1$ (rather than $E = 1$) and bridge the two normalizations via the Bellman increments: these increments form a probability vector whose suffix sums are the continuation values, allowing us to apply~\eqref{eq:lower-part-optimum} to them and then transfer the bound to the expected upper surpluses.

Because $\Delta(I) < 1/2$, by definition of $\Delta(I)$ we may fix a pair $(u, \sigma)$ with
\[
    \frac{V_\sigma(u)}{\mathbb{E}[u(M)]} = \frac12 + \gamma,
    \qquad
    \Delta(I) \le \gamma < \frac12,
\]
where $\gamma$ can be chosen arbitrarily close to $\Delta(I)$. Since $\mathbb{E}[u(M)] > 0$ and $1/2 + \gamma > 0$, we have $V_\sigma(u) > 0$; rescaling~$u$ by $1/V_\sigma(u)$ preserves $u \in \mathcal{U}$ and gives $V_\sigma(u) = 1$ together with
\[
    \mu := \mathbb{E}[u(M)] = \frac{2}{1 + 2\gamma} > 1.
\]
Relabel the items without loss of generality so that the arrival order~$\sigma$ is $1, 2, \dots, n$.

\emph{Step 1: Bellman increments.}
\emph{Step 1: Bellman increments.}
Since we have normalized $V_\sigma(u)=1$, the
Bellman increments
$
    \omega_i:=v_i-v_{i+1}
$
are nonnegative, sum to $v_1-v_{n+1}=1$, and have
suffix sums $\tau_i=\sum_{j=i+1}^n\omega_j=v_{i+1}$.
Moreover, applying~\eqref{eq:bellman-inc} gives
\[
    v_i-v_{i+1}
    =e_i+\mathbb{E}[(B(X_i)-v_{i+1})^+]
    \ge e_i
    \qquad (i=1,\dots,n).
\]
Thus, the Bellman increments form a probability
vector that dominates the expected upper surpluses
coordinate-wise. Summing the identity over all
items gives $E\le 1$ and
\begin{equation}\label{eq:bellman-sum}
    \sum_{i=1}^n
        \mathbb{E}[(B(X_i)-v_{i+1})^+]
    =1-E.
\end{equation}

On the other hand, from~\eqref{eq:max-split}
and $\mathbb{E}[J(M)]\le E$, we have
$\mu\le 1+E$. Since $\mu>1$, combining these
bounds gives
\[
    0<\mu-1\le E\le 1.
\]

We next exploit the fact that the Bellman
increments sum to $1$ and dominate the expected
upper surpluses to apply the linear
characterization of the optimal lower part.

\emph{Step 2: Comparing Bellman increments and upper surpluses.}
Because $E > 0$ and $J(0) = 0$, there is a smallest positive support index $k \in \{1, \dots, m\}$ with $J(x_k) > 0$. By monotonicity of~$u$, we have $u(x_a) > 1$ and hence $B(x_a) = 1$ for every $a \ge k$, so $B$ satisfies~\eqref{eq:lp-B} at threshold~$k$. Let $c_1, \dots, c_n \ge 0$ be the corresponding coefficients from~\eqref{eq:lower-part-coeff}.

Applying~\eqref{eq:lower-part-optimum} at threshold~$k$ with these weights, upper-bounding the minimum at the original feasible lower part~$B$, and substituting~\eqref{eq:bellman-sum} yields
\begin{align*}
    \sum_{i=1}^n (v_i - v_{i+1}) c_i
    &= \min_{\widetilde{B} \text{ satisfying }\eqref{eq:lp-B}}
       \left(1 - \mathbb{E}[\widetilde{B}(M)] + \sum_{i=1}^n \mathbb{E}\bigl[(\widetilde{B}(X_i) - v_{i+1})^+\bigr]\right) \\
    &\le 1 - \mathbb{E}[B(M)] + \sum_{i=1}^n \mathbb{E}\bigl[(B(X_i) - v_{i+1})^+\bigr]
     = 2 - E - \mathbb{E}[B(M)].
\end{align*}
Since $e_i \le v_i - v_{i+1}$ by~\eqref{eq:bellman-inc} and every $c_i \ge 0$, it follows that
\begin{equation}\label{eq:upper-weight-bound}
    \sum_{i=1}^n e_i c_i
    \le \sum_{i=1}^n (v_i - v_{i+1}) c_i
    \le 2 - E - \mathbb{E}[B(M)].
\end{equation}

\emph{Step 3: Bounding $\Psi_*$.}
We now renormalize to make the total expected upper
surplus equal to $1$. To do so, we rescale only the
upper part to $J/E$, which leaves the first
positive-surplus index $k$ (and hence the
coefficients $c_i$) unchanged.

For any lower part $\widetilde{B}$ satisfying
\eqref{eq:lp-B} at threshold $k$, define the utility
$\widetilde{u}:=\widetilde{B}+J/E$ on the support
values and extend it monotonically as in
Subsection~\ref{app:excess-utility}.
Since $\widetilde{B}(x)=1$ whenever $J(x)>0$ on
the support, the two terms are precisely the
parts of $\widetilde{u}$ below and above $1$,
respectively.

Moreover, $\widetilde{u} \in \mathcal{U}$ (since $0 < z_k \le \mathbb{E}[\widetilde{B}(M)] \le \mathbb{E}[\widetilde{u}(M)] = \mathbb{E}[\widetilde{B}(M)] + \mathbb{E}[J(M)]/E \le 2$), and its expected upper surpluses are $e_i/E$, summing to~$1$, with suffix sums $s_i/E$, hence satisfying the preconditions of Lemma~\ref{lem:single-step-exact}.

By Lemma~\ref{lem:single-step-exact}, $\Psi_*$ is at most the proxy value of every such utility $\widetilde{B} + J/E$. Minimizing over $\widetilde{B}$ via~\eqref{eq:lower-part-optimum} at threshold~$k$ (with weights $\omega_i = e_i/E$ and suffix sums $\tau_i = s_i/E$), and then applying~\eqref{eq:upper-weight-bound} and~\eqref{eq:max-split}, gives
\begin{align*}
    \Psi_*
    & \le \min_{\widetilde{B} \text{ satisfying }\eqref{eq:lp-B}} \Psi\Bigl(\widetilde{B} + \frac{J}{E},\, \sigma\Bigr) \\
    &= 1 - \frac{\mathbb{E}[J(M)]}{E}
       + \min_{\widetilde{B} \text{ satisfying }\eqref{eq:lp-B}}
         \left(1 - \mathbb{E}[\widetilde{B}(M)] + \sum_{i=1}^n \mathbb{E}\!\left[\left(\widetilde{B}(X_i) - \frac{s_i}{E}\right)^+\right]\right) \\
    &= 1 - \frac{\mathbb{E}[J(M)]}{E} + \frac{1}{E}\sum_{i=1}^n e_i c_i \\
    &\le 1 - \frac{\mathbb{E}[J(M)]}{E} + \frac{2 - E - \mathbb{E}[B(M)]}{E}
     = \frac{2 - \mu}{E}.
\end{align*}
Since $0 < \mu - 1 \le E \le 1$, we have $1 < \mu \le 2$ (so $2 - \mu \ge 0$), and substituting $\mu = 2/(1 + 2\gamma)$ yields
\[
    \Psi_*
    \le \frac{2 - \mu}{E}
    \le \frac{2 - \mu}{\mu - 1}
    = \frac{2 - 2/(1 + 2\gamma)}{2/(1 + 2\gamma) - 1}
    = \frac{4\gamma}{1 - 2\gamma}.
\]
Because $\gamma \in [\Delta(I), 1/2)$ can be chosen arbitrarily close to $\Delta(I) < 1/2$, letting $\gamma \downarrow \Delta(I)$ establishes $\Psi_* \le 4\Delta(I)/(1 - 2\Delta(I))$.
\end{proof}

\subsection{A polynomial-time $2$-approximation to $\Psi_k$ via LP rounding}\label{app:lp-relaxation}

Computing $\Psi_k$ in~\eqref{eq:psi-star} directly still requires optimizing over all $n!$ arrival orders~$\sigma$. To approximate $\Psi_k$ in polynomial time, we relax the arrival order to fractional pairwise precedences and round the order and lower utility simultaneously.

Fix a threshold index $k \in \{1, \dots, m\}$, so that the upper part of the utility is fixed to the single step $J_k(x) = \lambda_k^{-1}\mathbf{1}_{\{x \ge x_k\}}$ and the lower part~$B$ is required to satisfy~\eqref{eq:lp-B} (in particular, $B(x_a) = 1$ for all $a \ge k$). Under $J_k$, item~$j$'s expected upper surplus is $e_j = w_j^{(k)}$, and these weights satisfy $\sum_{j=1}^n w_j^{(k)} = 1$. In any arrival order~$\sigma$, partitioning the items relative to item~$i$ into those strictly before~$i$, item~$i$ itself, and those strictly after~$i$ yields $1 = \sum_{j \text{ before } i \text{ in } \sigma} w_j^{(k)} + w_i^{(k)} + s_i$, and hence the inclusive prefix weight $1 - s_i$ satisfies
\[
    1 - s_i = w_i^{(k)} + \sum_{j \text{ before } i \text{ in } \sigma} w_j^{(k)}.
\]

\paragraph{Ordering variables.} Towards writing an LP relaxation that jointly optimizes the ordering and the single-step lower utility function $B$, we introduce fractional pairwise precedence variables $y_{ij}$ ($i \ne j$ in $\{1, \dots, n\}$) satisfying
\begin{equation}\label{eq:lp-y}
    y_{ij} \ge 0 \quad (i \ne j), \qquad
    y_{ij} + y_{ji} = 1 \quad (1 \le i < j \le n),
\end{equation}
where $y_{ij} = 1$ represents item~$i$ arriving before item~$j$ in~$\sigma$. Replacing the indicator that $j$ arrives before~$i$ by $y_{ji}$ yields the relaxed prefix weight
\begin{equation}\label{eq:lp-q}
    q_i := w_i^{(k)} + \sum_{j \ne i} w_j^{(k)} y_{ji} \qquad (i = 1, \dots, n),
\end{equation}
which always lies in $[0, 1]$ (since $y_{ji} \in [0, 1]$ and $\sum_{j=1}^n w_j^{(k)} = 1$) and equals $1 - s_i$ for any integral arrival order (so $-s_i = q_i - 1$).

Our ordering relaxation is inspired by the classical
linear-ordering formulation for single-machine scheduling
due to Potts~\cite{Potts1980}; see also
\cite[Section~2.1]{HallSchulzShmoysWein1997}.
The normalized surplus weights play the role of
processing times, and the prefix weights play the
role of completion times. We retain only the pairwise consistency constraints
of the classical formulation, dispensing with the
transitivity constraints.  Unlike in the classical scheduling problem,
however, we must jointly optimize the arrival order
and the lower utility $B$. The key idea in our rounding
is that the distortion in the prefix weights can be
absorbed by simultaneously rounding the lower utility.

\paragraph{Objective and LP formulation.}
For an actual arrival order, we have $s_i=1-q_i$.
In the relaxation, we replace the actual suffix
weight $s_i$ by its fractional counterpart $1-q_i$,
which also lies in $[0,1]$.
Making this substitution and using
$\mathbb{E}[(B+J_k)(M)]
=\mathbb{E}[B(M)]+z_k/\lambda_k$
in~\eqref{eq:proxy-def} defines our relaxation
objective for any pair $(B,y)$
satisfying~\eqref{eq:lp-B}
and~\eqref{eq:lp-y}--\eqref{eq:lp-q}:
\begin{equation}\label{eq:lp-Ck}
    C_k(B, y)
    := 2 - \frac{z_k}{\lambda_k} - \mathbb{E}[B(M)]
       + \sum_{i=1}^n \mathbb{E}\bigl[(B(X_i) + q_i - 1)^+\bigr],
\end{equation}
with optimal value
\begin{equation}\label{eq:lp-Ck-opt}
    C_k := \min_{B,\, y} C_k(B, y)
\end{equation}
over all $(B, y)$ satisfying~\eqref{eq:lp-B} and~\eqref{eq:lp-y}--\eqref{eq:lp-q}. Finally, define
\begin{equation}\label{eq:lp-L}
    L := \min\left\{\frac12,\; \min_{1 \le k \le m} C_k\right\}.
\end{equation}
The cap at $1/2$ exploits the trivial upper bound
$\Delta(I)\le 1/2$, and will allow us to obtain a
uniform multiplicative approximation even when
$\Delta(I)$ is large.

We first verify that each subproblem~\eqref{eq:lp-Ck-opt} is well-defined and solvable exactly in polynomial time by linear programming.

\begin{lemma}[Polynomial-Time Computation of $C_k$]\label{lem:lp-compute}
For every $k \in \{1, \dots, m\}$, the minimum $C_k$ in~\eqref{eq:lp-Ck-opt} is finite and attained. Moreover, for finite-support instances given explicitly with sorted support values and rational probabilities, a deterministic algorithm running in time polynomial in the binary input length computes the exact rational value $C_k$ together with a rational optimal solution $(B^{(k)}, y^{(k)})$ satisfying~\eqref{eq:lp-B} and~\eqref{eq:lp-y}--\eqref{eq:lp-q} of polynomial bit length.
\end{lemma}
\begin{proof}
Fix $k \in \{1, \dots, m\}$. We linearize~\eqref{eq:lp-Ck-opt} by introducing the decision variables $B(x_0), \dots, B(x_m)$, $y_{ij}$ ($i \ne j$), $q_i$ ($1 \le i \le n$), and nonnegative auxiliary variables $\eta_{i,a}$ ($1 \le i \le n$, $0 \le a \le m$) representing the positive parts $(B(x_a) + q_i - 1)^+$:
\begin{equation}\label{eq:lp-explicit}
\begin{aligned}
    \min_{B,\, y,\, q,\, \eta} \quad
    & 2 - \frac{z_k}{\lambda_k}
      - \sum_{a=1}^k \bigl(B(x_a) - B(x_{a-1})\bigr) z_a
      + \sum_{i=1}^n \sum_{a=0}^m \mathbb{P}(X_i = x_a)\, \eta_{i,a} \\
    \text{subject to} \quad
    & B(x_0) = 0, \qquad B(x_a) = 1 && (k \le a \le m), \\
    & B(x_{a-1}) \le B(x_a) && (1 \le a \le k), \\
    & y_{ij} \ge 0 && (1 \le i, j \le n,\; i \ne j), \\
    & y_{ij} + y_{ji} = 1 && (1 \le i < j \le n), \\
    & q_i = w_i^{(k)} + \sum_{j \ne i} w_j^{(k)} y_{ji} && (1 \le i \le n), \\
    & \eta_{i,a} \ge B(x_a) + q_i - 1, \qquad \eta_{i,a} \ge 0 && (1 \le i \le n,\; 0 \le a \le m).
\end{aligned}
\end{equation}

We verify that~\eqref{eq:lp-explicit} has the same optimal value and optimal $(B, y)$ solutions as~\eqref{eq:lp-Ck-opt}. For any $(B, y)$ satisfying~\eqref{eq:lp-B} and~\eqref{eq:lp-y}--\eqref{eq:lp-q}, we have $B(x_a) - B(x_{a-1}) = 0$ for $a > k$, so the telescoping identity~\eqref{eq:telescope} gives
\[
    \mathbb{E}[B(M)] = \sum_{a=1}^k \bigl(B(x_a) - B(x_{a-1})\bigr) z_a.
\]
Moreover, because every atom probability $\mathbb{P}(X_i = x_a)$ is nonnegative, minimizing the objective of~\eqref{eq:lp-explicit} over $\eta$ for fixed $(B, y, q)$ sets $\eta_{i,a} = (B(x_a) + q_i - 1)^+$ on every pair $(i, a)$ with $\mathbb{P}(X_i = x_a) > 0$ (while pairs with $\mathbb{P}(X_i = x_a) = 0$ contribute~$0$ regardless of $\eta_{i,a}$), giving
\[
    \min_{\eta} \sum_{i=1}^n \sum_{a=0}^m \mathbb{P}(X_i = x_a)\, \eta_{i,a}
    = \sum_{i=1}^n \sum_{a=0}^m \mathbb{P}(X_i = x_a)\bigl(B(x_a) + q_i - 1\bigr)^+
    = \sum_{i=1}^n \mathbb{E}\bigl[(B(X_i) + q_i - 1)^+\bigr].
\]
Hence the optimal value of~\eqref{eq:lp-explicit} equals $C_k = \min_{B, y} C_k(B, y)$, and the $(B, y)$ components of any optimal solution to~\eqref{eq:lp-explicit} minimize $C_k(B, y)$.

The LP~\eqref{eq:lp-explicit} is feasible: setting $B(x_a) = \mathbf{1}_{\{a \ge k\}}$, $y_{ij} = 1/2$, $q_i = (1 + w_i^{(k)})/2$, and $\eta_{i,a} = (B(x_a) + q_i - 1)^+$ satisfies all constraints. It is also bounded below by~$0$, since $z_k/\lambda_k \le 1$, $\mathbb{E}[B(M)] \le 1$, and $\eta_{i,a} \ge 0$. Because every feasible, bounded linear program attains its optimum, $C_k$ is finite and attained.

Finally, we verify polynomial size and rational bit length. Let $\Gamma_i$ be the product of the denominators of the explicitly given rational atom probabilities of~$X_i$, and let $\Gamma := \prod_{i=1}^n \Gamma_i$, so that $\log \Gamma = \sum_{i=1}^n \log \Gamma_i$ is linear in the binary input length. For every $i \in \{1, \dots, n\}$ and $\ell \in \{1, \dots, m\}$, both $\mathbb{P}(X_i = x_\ell)$ and $p_{i,\ell}$ are integer multiples of $1/\Gamma_i$. Consequently, $z_\ell = 1 - \prod_{i=1}^n (1 - p_{i,\ell})$ is an integer multiple of $1/\Gamma$ in $(0, 1]$, and $\Lambda_k := \Gamma \lambda_k$ is a positive integer at most $n\Gamma$. Thus $z_k/\lambda_k = (\Gamma z_k)/\Lambda_k$ and every weight $w_i^{(k)} = (\Gamma p_{i,k})/\Lambda_k$ are rational numbers of $O(\log(2n\Gamma))$ bits, computable in polynomial time. Because $n$ and $m$ are bounded by the input length,~\eqref{eq:lp-explicit} has $O(n^2 + nm)$ variables and constraints with rational coefficients of polynomial bit length. Solving~\eqref{eq:lp-explicit} with a deterministic polynomial-time exact rational LP algorithm therefore returns the exact rational optimum $C_k$ and a rational optimal solution $(B^{(k)}, y^{(k)})$ of polynomial bit length.
\end{proof}

\paragraph{Rounding and approximation.} We now show that $C_k$ approximates $\Psi_k$ within a factor of~$2$. Given any feasible LP solution $(B, y)$ for index~$k$, sorting the relaxed prefix weights $q_i$ in nondecreasing order produces an arrival order~$\sigma$ whose true prefix weights grow by at most a factor of~$2$, and truncating $B$ via $\widehat{B}(x) := (2B(x) - 1)^+$ absorbs that distortion at a factor-$2$ cost in the proxy. We elaborate below.

\begin{lemma}[Simultaneous Rounding and $2$-Approximation to $\Psi_*$]\label{lem:lp-round}
For every $k \in \{1, \dots, m\}$,
\[
    C_k \le \Psi_k \le 2C_k.
\]
In particular, $\min_{1 \le k \le m} C_k \le \Psi_* \le 2\min_{1 \le k \le m} C_k$.
\end{lemma}
\begin{proof}
Fix $k\in\{1,\ldots,m\}$ and abbreviate $w_i:=w_i^{(k)}$. We first show the easy direction. Every arrival permutation $\sigma$ induces a feasible integral
precedence vector $y$ by setting $y_{ij}=1$ if $i$ precedes $j$
in $\sigma$ and $y_{ij}=0$ otherwise.
The corresponding prefix weights satisfy
$q_i=1-s_i$, where $s_i$ is the expected surplus above $1$
arriving strictly after item $i$ under utility $B+J_k$.
Hence, for every feasible lower part $B$,
\[
    C_k\le C_k(B,y)=\Psi(B+J_k,\sigma).
\]
Taking the infimum over all such $(B,\sigma)$ gives
$C_k\le \Psi_k$.

\medskip \noindent {\em Upper bound ($\Psi_k\le 2C_k$).}
Fix any feasible solution $(B,y)$ of the LP with relaxed prefix weights $q_i$.
Our rounding has two steps -- rounding the order and rounding the utility $B$. The first part follows the classical completion-time
rounding of Hall et al.~\cite[Lemma~2.1]{HallSchulzShmoysWein1997},
interpreting $w_i$ as processing times and $q_i$ as fractional
completion times. Indeed, for every subset $S \subseteq \{1, \dots, n\}$, substituting $q_i = w_i + \sum_{j \ne i} w_j y_{ji}$ and dropping the nonnegative terms with $j \notin S$ (since $w_i, w_j, y_{ji} \ge 0$) gives
\begin{align*}
    \sum_{i \in S} w_i q_i
    &= \sum_{i \in S} w_i^2 + \sum_{i \in S} \sum_{j \ne i} w_i w_j y_{ji} \\
    &\ge \sum_{i \in S} w_i^2 + \sum_{\substack{i, j \in S \\ i \ne j}} w_i w_j y_{ji} \\
    &= \sum_{i \in S} w_i^2 + \sum_{\substack{i, j \in S \\ i < j}} w_i w_j (y_{ji} + y_{ij})
     = \sum_{i \in S} w_i^2 + \sum_{\substack{i, j \in S \\ i < j}} w_i w_j,
\end{align*}
where the third line groups each ordered pair $(i, j)$ with $(j, i)$ and applies $y_{ji} + y_{ij} = 1$. Using the identity $\bigl(\sum_{i \in S} w_i\bigr)^2 = \sum_{i \in S} w_i^2 + 2\sum_{\substack{i, j \in S \\ i < j}} w_i w_j$ to substitute $\sum_{\substack{i, j \in S \\ i < j}} w_i w_j = \frac12\bigl((\sum_{i \in S} w_i)^2 - \sum_{i \in S} w_i^2\bigr)$ then yields
\[
    \sum_{i \in S} w_i q_i
    \ge \frac12\left(\left(\sum_{i \in S} w_i\right)^2 + \sum_{i \in S} w_i^2\right).
\]

For the rounding, we sort the items in non-decreasing order of $q_i$ to obtain an arrival permutation~$\sigma$. Relabeling the items without loss of generality so that $\sigma$ is $1, \dots, n$ (hence $q_1 \le q_2 \le \dots \le q_n$), let $r_i := \sum_{j=1}^i w_j \in [0, 1]$ denote the actual inclusive prefix weights. Applying the preceding inequality to the prefix $S = \{1, \dots, i\}$ gives
\[
    q_i r_i = \sum_{j=1}^i w_j q_i \ge \sum_{j=1}^i w_j q_j \ge \frac12\, r_i^2,
\]
so $r_i \le 2q_i$ for every $i \in \{1, \dots, n\}$. (This also holds trivially  when $r_i = 0$ since $q_i \ge 0$.)

Note that $r_i$ is the actual inclusive prefix
weight in the rounded arrival order, rather than
simply twice the fractional prefix weight $q_i$.
Since the weights are nonnegative and sum to $1$,
we also have $r_i\le1$. Combining the two bounds,
\[
    0\le r_i\le\min\{1,2q_i\}.
\]
Consequently, the actual suffix weight in the
rounded order satisfies
\[
    s_i=1-r_i\ge\max\{0,1-2q_i\}.
\]
We will use both bounds on $r_i$ when rounding
the lower utility.

The rest of the rounding deviates from completion time scheduling. The bound $r_i\le 2q_i$ does not by itself give
a multiplicative bound on the proxy objective. Indeed, a term $(B(X_i)+q_i-1)^+$ that vanishes in the fractional solution can become positive after replacing $q_i$ by $r_i$. To round the $B$ produced by the LP, we set
\begin{equation}
    \widehat B(x):=(2B(x)-1)^+.
\end{equation}
Since $B$ is nondecreasing, vanishes at $0$, takes values in
$[0,1]$, and equals $1$ at and above $x_k$, the same properties
hold for $\widehat B$. Thus $\widehat B+J_k$ is a feasible
single-step utility.

Since $r_i\le 1$ and $r_i\le 2q_i$, we have the pointwise bound
\[
\begin{aligned}
    \bigl(\widehat B(X_i)+r_i-1\bigr)^+
    &=
    \bigl(2B(X_i)+r_i-2\bigr)^+
    \le
    2\bigl(B(X_i)+q_i-1\bigr)^+.
\end{aligned}
\]
Similarly,
\[
    1-\widehat B(M)
    =
    \min\{1,2(1-B(M))\}
    \le 2(1-B(M)).
\]
Under the rounded arrival order $\sigma$, the expected surplus
above $1$ arriving strictly after item $i$ is $s_i=1-r_i$.
Using the preceding two inequalities and
$1-z_k/\lambda_k\ge 0$, we obtain
\[
\begin{aligned}
    \Psi_k
    &\le \Psi(\widehat B+J_k,\sigma)\\
    &=
    \left(1-\frac{z_k}{\lambda_k}\right)
    +1-\mathbb E[\widehat B(M)]
    +\sum_i\mathbb E
        \bigl[(\widehat B(X_i)+r_i-1)^+\bigr]\\
    &\le
    2\left(
        1-\frac{z_k}{\lambda_k}
        +1-\mathbb E[B(M)]
        +\sum_i\mathbb E
            \bigl[(B(X_i)+q_i-1)^+\bigr]
    \right)\\
    &=2C_k(B,y).
\end{aligned}
\]
Minimizing over all feasible pairs $(B,y)$ yields
$\Psi_k\le 2C_k$.
Taking the minimum of $C_k\le\Psi_k\le 2C_k$ over
$k\in\{1,\ldots,m\}$ completes the proof.
\end{proof}

Let \(Q:=\min_{1\le k\le m}C_k\), choose a threshold \(k^\ast\) attaining this minimum, and apply the rounding procedure to an optimal solution of its LP. The resulting utility–order pair satisfies
\[
\Psi_\ast
\le
\Psi(\widehat B+J_{k^\ast},\sigma)
\le
2Q
\le
2\Psi_\ast.
\]
Thus the procedure returns a feasible factor-\(2\) approximation to the single-step proxy problem.

\subsection{Completing the proof of Theorem~\ref{thm:poly-calib}}

\begin{proof}[Proof of Theorem~\ref{thm:poly-calib}]
For each $k \in \{1, \dots, m\}$, apply Lemma~\ref{lem:lp-compute} to compute the exact rational optimal value $C_k$ in deterministic polynomial time. Set $L := \min\{1/2, \min_{1 \le k \le m} C_k\}$ and output the rational number $d := L/5$.

We now verify that $\Delta(I) \le L \le 5\Delta(I)$, which immediately implies $\Delta(I)/5 \le d \le \Delta(I)$ for $d = L/5$. Recall that $0 \le \Delta(I) \le 1/2$ on every instance.

\emph{Lower bound ($\Delta(I) \le L$).}
By Lemma~\ref{lem:proxy-lower}, every single-step utility $B + J_k$ and arrival order~$\sigma$ satisfy $2\Delta(I) \le \Psi(B + J_k, \sigma)$; taking the infimum over $(B, \sigma)$ and then the minimum over $k \in \{1, \dots, m\}$ gives $2\Delta(I) \le \Psi_*$. Combining this with the upper inequality $\Psi_* \le 2\min_{1 \le k \le m} C_k$ from Lemma~\ref{lem:lp-round} yields
\[
    2\Delta(I) \le \Psi_* \le 2\min_{1 \le k \le m} C_k,
\]
and dividing by~$2$ gives $\Delta(I) \le \min_{1 \le k \le m} C_k$. Because we also have $\Delta(I) \le 1/2$, taking the minimum of the two upper bounds on $\Delta(I)$ shows that
\[
    \Delta(I) \le \min\left\{\frac12,\; \min_{1 \le k \le m} C_k\right\} = L.
\]

\emph{Upper bound ($L \le 5\Delta(I)$).}
The single-step upper bound $\Psi_* \le 4\Delta(I)/(1 - 2\Delta(I))$ from Lemma~\ref{lem:single-step-upper} grows large as $\Delta(I) \to 1/2$ and meets the cap~$1/2$ at $\Delta(I) = 1/10$. We therefore split into two cases at $1/10$:
\begin{itemize}
    \item \emph{Case 1: $\Delta(I) \ge 1/10$.} Here the cap in~\eqref{eq:lp-L} directly gives
    $
        L \le \frac12 \le 5\Delta(I).
    $
    \item \emph{Case 2: $\Delta(I) < 1/10$.} In particular, $\Delta(I) < 1/2$, so Lemma~\ref{lem:single-step-upper} applies. Using the definition of~$L$, the lower inequality $\min_{1 \le k \le m} C_k \le \Psi_*$ from Lemma~\ref{lem:lp-round}, and Lemma~\ref{lem:single-step-upper}, we obtain
    \[
        L \le \min_{1 \le k \le m} C_k
          \le \Psi_*
          \le \frac{4\Delta(I)}{1 - 2\Delta(I)}.
    \]
    Because $\Delta(I) < 1/10$, the above directly yields
        $L \le \frac{4\Delta(I)}{4/5} = 5\Delta(I).
    $
\end{itemize}
In both cases $\Delta(I) \le L \le 5\Delta(I)$, so $d = L/5$ satisfies $\Delta(I)/5 \le d \le \Delta(I)$.

It remains to implement the policy using rational
arithmetic. Directly calibrating the policy in
Section~\ref{sec:gain} with $\delta=d$ may introduce
irrational parameters through the square root in
the definition of $t$. However, it suffices to retain
half of the certified gain $d$, i.e., to achieve a
universal competitive ratio of $(1+d)/2$.

Recall from Section~\ref{sec:gain} that the policy
achieves a competitive ratio of $1/(1+t)$ when
calibrated with parameter $t$. To obtain the desired
rational guarantee, we therefore set
\[
    t:=\frac{1-d}{1+d},
    \qquad\text{so that}\qquad
    \frac{1}{1+t}=\frac{1+d}{2}.
\]
Solving the relation
$t^2=(1/2-\delta')/(1/2+\delta')$ for the
corresponding informed-gain parameter gives
\[
    \delta':=\frac{d}{1+d^2}\le d\le\Delta(I).
\]
Thus, $\delta'$ is a valid calibration parameter
for Theorem~\ref{thm:main}, and this choice yields
the desired competitive ratio using rational
arithmetic.

To verify polynomial bit complexity, note that
each suffix probability $D_x(S)$ and tail probability
$z_x=1-D_x(\varnothing)$ has denominator dividing
the product of the input probability denominators.
Since $d$ is rational of polynomial bit length,
so is $t$. Consequently,~\eqref{eq:eligible-goal}
and~\eqref{eq:reach} yield rational eligibility goals
and continuation probabilities of polynomial bit
length. For rational support values, the conditional
stopping probability, cutoff value, and tie-breaking
probability are all rational and computable in
polynomial time at each arrival.
\end{proof}

\section{Open Questions}\label{sec:conclusion}

Our results leave several natural open questions. First, our bounds place the optimal worst-case share of the informed gain between $1/2$ and $(1+\sqrt{2})/3 \approx 0.805$. Can larger instances force a much steeper loss, or can the continuation-envelope analysis retain a larger constant fraction?
Second, our policy uses the full set of labels seen so far, whereas on the instances in Appendix~\ref{sec:fixed-threshold} it suffices to remember whether a single distinguished label has appeared. Can a rule that remembers only a constant number of bits about earlier arrivals retain a constant share of the gain on every instance? Third, our policy's eligibility goals $b_x$ depend on a lower bound $\delta \le \Delta(I)$, which Section~\ref{app:poly-calib} computes to within a factor of~$5$ in polynomial time for explicit finite-support distributions; it remains open whether a  rule can bypass estimating $\Delta(I)$ altogether. 

Finally, because our policy's future decisions depend only on the unordered set $S$ of seen labels and fresh randomness (ignoring past realized values), a straightforward backward-induction argument over~$S$ shows that our guarantee holds against an adversary that can choose its next label adaptively based on past labels and values; it remains open whether constant-factor gain retention survives against an \emph{almighty} adversary that sees future realizations before ordering them, or extends to multi-item and matroid prophet inequalities.

\section*{Generative AI Disclosure}
The authors conceptualized the universal prophet inequality and the framework of approximating the gain above $1/2$, formulating and refining the theorem statements in Section~\ref{sec:introduction}. The algorithms, lower bound constructions, and all proofs are due to GPT-6 and GPT-6.2 Astra, which also assisted with the literature search. Reaching the final results took many iterations of searching for the right algorithm, counterexamples, and guarantees, as well as simplifying and re-factoring the arguments and improving the bounds. The authors subsequently spent many iterations with Gemini-4 Neon and GPT-6.2 Astra to refine the exposition and bring out the key ideas clearly. All proofs, claims, and references were verified by the authors, who take full responsibility for this work.

\newpage

\appendix

\section{Proofs from Section~\ref{sec:tail-preliminaries}}\label{app:tail-preliminaries}
This appendix provides the proofs of the target-reduction lemma (Lemma~\ref{lem:targets-to-utilities}) and the fixed-order minimax comparison lemma (Lemma~\ref{lem:minimax}) stated in Section~\ref{sec:tail-preliminaries}.

\begin{proof}[Proof of Lemma~\ref{lem:targets-to-utilities}]
Because every threshold indicator $v \mapsto \ind_{\{v \ge x\}}$ for $x \in \mathcal{X}$ is nondecreasing, vanishes at~$0$, and has expectation $z_x \in (0,1]$, it belongs to $\cU$; hence the ``only if'' direction is immediate.

For the ``if'' direction, fix $u\in\cU$ and use the telescoping identity~\eqref{eq:telescope} for the possible values of $Y_P^\sigma$ and $M$. For $v = 0$ every indicator vanishes and both sides equal~$0$; for $v = x_k$ with $1 \le k \le m$, the sum runs from $a = 1$ to $k$ and telescopes to $u(x_k) - u(x_0) = u(x_k)$. Since $u$ is nondecreasing, every increment $u(x_a) - u(x_{a-1})$ is nonnegative. Taking expectations on both sides of~\eqref{eq:telescope}, applying $\Prob(Y_P^\sigma \ge x_a) \ge \gamma z_{x_a}$ at each target $x_a$, and summing yields
\begin{align*}
 \E\bigl[u(Y_P^\sigma)\bigr]
 &= \sum_{a=1}^m \bigl(u(x_a) - u(x_{a-1})\bigr)\Prob(Y_P^\sigma \ge x_a) \\
 &\ge \gamma \sum_{a=1}^m \bigl(u(x_a) - u(x_{a-1})\bigr) z_{x_a}
 = \gamma\,\E\bigl[u(M)\bigr]. \qedhere
\end{align*}
\end{proof}

\begin{proof}[Proof of Lemma~\ref{lem:minimax}]
Fix a permutation $\sigma$. We set up a finite two-player zero-sum game between a stopping-rule player (Player~1, the maximizer) and a target-choosing adversary (Player~2, the minimizer):
\begin{itemize}
    \item \emph{Pure strategies of Player~1:} A \emph{deterministic online stopping rule} $Q$ for the fixed order $\sigma$ specifies, for each step $j \in \{1,\ldots,n\}$ and each possible history of observed values $(x_{\sigma(1)}, \ldots, x_{\sigma(j)})$ reached without stopping earlier, whether to accept $X_{\sigma(j)}$ or continue. Since there are finitely many items and each $X_i$ has finite support, there are only finitely many possible observation histories, so the set $\mathcal{Q}_\sigma$ of all deterministic online stopping rules for order $\sigma$ is finite. A \emph{mixed strategy} $P$ for Player~1 is a probability distribution over $\mathcal{Q}_\sigma$---which is a valid randomized online stopping rule (it draws a deterministic rule $Q \sim P$ before arrivals using private randomness and executes $Q$).
    \item \emph{Pure strategies of Player~2:} Player~2 chooses a target $x$ from the finite set $\mathcal{X}$. A \emph{mixed strategy} for Player~2 is a probability distribution $w = (w_x)_{x \in \mathcal{X}}$ over $\mathcal{X}$.
    \item \emph{Payoff:} For any deterministic rule $Q \in \mathcal{Q}_\sigma$ and target $x \in \mathcal{X}$, the payoff to Player~1 is the tail ratio $\Prob(Y_Q^\sigma \ge x) / z_x$.
\end{itemize}

Fix any mixed strategy $w = (w_x)_{x \in \mathcal{X}}$ for Player~2. By linearity of expectation, the expected payoff of any deterministic rule $Q \in \mathcal{Q}_\sigma$ against $w$ is
\[
 \sum_{x \in \mathcal{X}} w_x \frac{\Prob(Y_Q^\sigma \ge x)}{z_x}
 = \E\left[\sum_{x \in \mathcal{X}} \frac{w_x}{z_x}\ind_{\{Y_Q^\sigma \ge x\}}\right]
 = \E\bigl[u_w(Y_Q^\sigma)\bigr],
 \qquad\text{where}\qquad
 u_w(v) := \sum_{x \in \mathcal{X}} \frac{w_x}{z_x}\ind_{\{v \ge x\}}.
\]
Because every target $x \in \mathcal{X}$ is strictly positive and $w_x / z_x \ge 0$, the function $u_w$ is nondecreasing with $u_w(0) = 0$. Moreover,
\[
 \E\bigl[u_w(M)\bigr] = \sum_{x \in \mathcal{X}} \frac{w_x}{z_x}\Prob(M \ge x) = \sum_{x \in \mathcal{X}} w_x = 1,
\]
so $u_w \in \cU$.

Now consider Player~1's best response to this fixed utility $u_w$ under the known order $\sigma$. By standard backward induction, the optimal dynamic program computes the expected continuation utility $v_{j+1}$ from the remaining items $\sigma(j+1),\ldots,\sigma(n)$ and accepts item $\sigma(j)$ if and only if $u_w(X_{\sigma(j)}) \ge v_{j+1}$. This decision rule is completely deterministic (in fact, it depends only on the step $j$ and the current value $X_{\sigma(j)}$), so it belongs to Player~1's pure strategy set $\mathcal{Q}_\sigma$ and attains expected utility $V_\sigma(u_w)$. By the hypothesis of the lemma,
\[
 \max_{Q \in \mathcal{Q}_\sigma} \sum_{x \in \mathcal{X}} w_x \frac{\Prob(Y_Q^\sigma \ge x)}{z_x}
 = \max_{Q \in \mathcal{Q}_\sigma} \E\bigl[u_w(Y_Q^\sigma)\bigr]
 = V_\sigma(u_w)
 \ge \beta\,\E\bigl[u_w(M)\bigr]
 = \beta.
\]
Since this holds for every distribution $w$ over $\mathcal{X}$, taking the minimum over $w$ and applying von Neumann's minimax theorem to this finite zero-sum game yields
\[
 \max_{P} \min_{x \in \mathcal{X}} \frac{\Prob(Y_P^\sigma \ge x)}{z_x}
 = \max_{P} \min_{w} \E_{Q \sim P}\!\left[\sum_{x \in \mathcal{X}} w_x \frac{\Prob(Y_Q^\sigma \ge x)}{z_x}\right]
 = \min_{w} \max_{Q \in \mathcal{Q}_\sigma} \sum_{x \in \mathcal{X}} w_x \frac{\Prob(Y_Q^\sigma \ge x)}{z_x}
 \ge \beta,
\]
where $P$ ranges over all probability distributions on $\mathcal{Q}_\sigma$ and $w$ ranges over all probability distributions on $\mathcal{X}$. Choosing a maximizing distribution $P^\star_\sigma$ gives a single randomized online stopping rule for order $\sigma$ satisfying $\Prob(Y_{P^\star_\sigma}^\sigma \ge x) \ge \beta z_x$ for every $x \in \mathcal{X}$.
\end{proof}

\section{A Worked Three-Item Example of the Continuation Envelope}\label{app:example}

To build intuition for the eligibility goals $b_x$ in~\eqref{eq:eligible-goal}, the suffix-failure probabilities $D_x(S)$, the continuation schedule $R(S)$, and the induced acceptance decisions, we trace the Continuation-Envelope Policy on a three-item instance with two positive targets $\mathcal{X} = \{1, 2\}$.

\paragraph{The instance and its informed gain.}
Consider three independent items with complementary roles:
\begin{itemize}
    \item \emph{Item~$1$ (strong generalist):} $X_1$ takes value~$2$ with probability~$1/4$, value~$1$ with probability~$1/2$, and value~$0$ with probability~$1/4$ (so $p_1(2) = 1/4$ and $p_1(1) = 3/4$).
    \item \emph{Item~$2$ (safe baseline):} $X_2 \equiv 1$ deterministically (so $p_2(2) = 0$ and $p_2(1) = 1$).
    \item \emph{Item~$3$ (risky specialist):} $X_3$ takes value~$2$ with probability~$1/5$ and value~$0$ with probability~$4/5$ (so $p_3(2) = p_3(1) = 1/5$).
\end{itemize}
The prophet's tail probabilities are $z_1 = \Prob(M \ge 1) = 1$ (since $X_2 \equiv 1$) and
\[
 z_2 = \Prob(M \ge 2) = 1 - \left(1 - \frac14\right)(1 - 0)\left(1 - \frac15\right) = 1 - \frac35 = \frac25.
\]

We first verify that this instance has informed gain at least $\delta = 1/4$ (i.e., $\beta = 1/2 + \delta = 3/4$). By Lemma~\ref{lem:targets-to-utilities}, it suffices to exhibit, for each of the six arrival orders, one stopping rule that clears target~$1$ with probability at least $\frac34 z_1 = \frac34$ and target~$2$ with probability at least $\frac34 z_2 = \frac{3}{10}$:
\begin{itemize}
    \item If $X_2$ arrives last, accept any~$2$ and otherwise take $X_2 = 1$ at the end (clearing both targets with ratio~$1$).
    \item If $X_1$ arrives last, skip $X_2$, accept $X_3 = 2$, and otherwise take $X_1$ (clearing target~$2$ with probability $\frac15 + \frac45\cdot\frac14 = z_2$, and target~$1$ with probability $\frac15 + \frac45\cdot\frac34 = \frac45 > \frac34$).
    \item In order $(X_2, X_1, X_3)$, skip $X_2$, accept $X_1 \ge 1$, and otherwise accept $X_3 = 2$ (clearing target~$1$ with probability $\frac34 + \frac14\cdot\frac15 = \frac45$ and target~$2$ with probability $\frac14 + \frac14\cdot\frac15 = \frac{3}{10} = \frac34 z_2$).
    \item In order $(X_1, X_2, X_3)$, accept $X_1 = 2$, accept $X_2 = 1$ with probability $2/3$, and otherwise accept $X_3 = 2$ (clearing target~$1$ with probability $\frac14 + \frac34\cdot\frac23 + \frac34\cdot\frac13\cdot\frac15 = \frac45$ and target~$2$ with probability $\frac14 + \frac34\cdot\frac13\cdot\frac15 = \frac{3}{10} = \frac34 z_2$).
\end{itemize}
Thus $V_\sigma(u) \ge \frac34 \E[u(M)]$ for every permutation $\sigma$ and every $u \in \cU$, so we may run the Continuation-Envelope Policy with $\delta = 1/4$ ($\beta = 3/4$). By~\eqref{eq:t-B-def}, $t = 1/\sqrt{3}$ and our target guarantee is $B = (3-\sqrt{3})/2 \approx 0.634$.

\paragraph{Setting the eligibility parameters $b_x$.}
The branches of~\eqref{eq:eligible-goal} meet at $1-t = 1-1/\sqrt{3}$. Write $s := 1-B = (\sqrt{3}-1)/2$.
\begin{itemize}
    \item \emph{Upper (rare) target $x = 2$:} Since $z_2 = 2/5 < 1-t$, we set $b_2 = z_2 = \frac25$ (leaving allowance $1 - b_2 = \frac35$). The policy demands full eligibility on the rare prize~$2$.
    \item \emph{Lower (likely) target $x = 1$:} Since $z_1 = 1 > 1-t$, we set $b_1 = 1/(1+t) = B$ (leaving allowance $1-b_1 = s$). Unlike target~$2$, target~$1$ allows slack so the policy is not forced to stop immediately on the first~$1$ it sees.
\end{itemize}

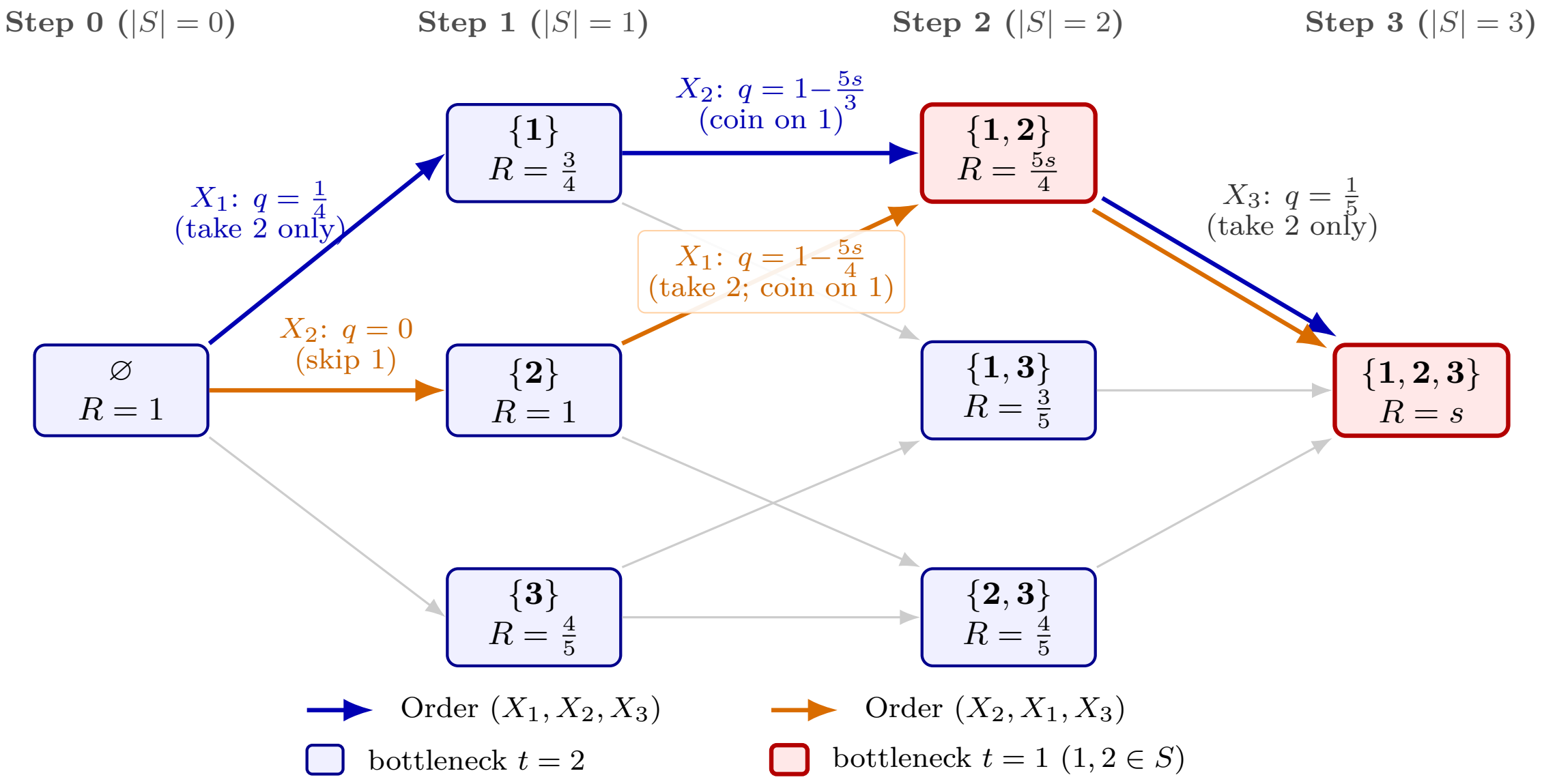
\begin{figure}[htbp]
\centering
\begin{tikzpicture}[
    >=Latex,
    font=\footnotesize,
    nodeT2/.style={
        rectangle, rounded corners=3pt, draw=blue!55!black, fill=blue!6,
        thick, minimum width=1.68cm, minimum height=0.88cm, align=center,
        inner sep=3pt
    },
    nodeT1/.style={
        rectangle, rounded corners=3pt, draw=red!70!black, fill=red!9,
        very thick, minimum width=1.68cm, minimum height=0.88cm, align=center,
        inner sep=3pt
    },
    bgEdge/.style={->, gray!40, semithick},
    p1Edge/.style={->, blue!70!black, very thick},
    p2Edge/.style={->, orange!85!black, very thick},
    elbl/.style={font=\scriptsize, align=center, inner sep=2pt}
]
    \node[font=\scriptsize\bfseries, black!70] at (0.0,  3.55) {Step 0 ($|S|=0$)};
    \node[font=\scriptsize\bfseries, black!70] at (4.0,  3.55) {Step 1 ($|S|=1$)};
    \node[font=\scriptsize\bfseries, black!70] at (8.6,  3.55) {Step 2 ($|S|=2$)};
    \node[font=\scriptsize\bfseries, black!70] at (12.6, 3.55) {Step 3 ($|S|=3$)};

    \node[nodeT2] (S0)   at (0.0,   0.0) {$\boldsymbol{\varnothing}$\\$R = 1$};

    \node[nodeT2] (S1)   at (4.0,   2.3) {$\mathbf{\{1\}}$\\$R = \tfrac34$};
    \node[nodeT2] (S2)   at (4.0,   0.0) {$\mathbf{\{2\}}$\\$R = 1$};
    \node[nodeT2] (S3)   at (4.0,  -2.2) {$\mathbf{\{3\}}$\\$R = \tfrac45$};

    \node[nodeT1] (S12)  at (8.6,   2.3) {$\mathbf{\{1,2\}}$\\$R = \tfrac{5s}{4}$};
    \node[nodeT2] (S13)  at (8.6,   0.0) {$\mathbf{\{1,3\}}$\\$R = \tfrac35$};
    \node[nodeT2] (S23)  at (8.6,  -2.2) {$\mathbf{\{2,3\}}$\\$R = \tfrac45$};

    \node[nodeT1] (S123) at (12.6,  0.0) {$\mathbf{\{1,2,3\}}$\\$R = s$};

    \draw[bgEdge] (S0.south east)  -- (S3.west);
    \draw[bgEdge] (S1.south east)  -- (S13.north west);
    \draw[bgEdge] (S2.south east)  -- (S23.north west);
    \draw[bgEdge] (S3.north east)  -- (S13.south west);
    \draw[bgEdge] (S3.east)        -- (S23.west);
    \draw[bgEdge] (S13.east)       -- (S123.west);
    \draw[bgEdge] (S23.north east) -- (S123.south west);

    \draw[p1Edge] (S0.north east) -- (S1.west);
    \draw[p1Edge] (S1.east)       -- (S12.west);

    \draw[p2Edge] (S0.east)       -- (S2.west);
    \draw[p2Edge] (S2.north east) -- (S12.south west);

    \draw[p1Edge, transform canvas={xshift=1.3pt, yshift=1.6pt}]
        (S12.south east) -- (S123.north west);
    \draw[p2Edge, transform canvas={xshift=-1.3pt, yshift=-1.6pt}]
        (S12.south east) -- (S123.north west);

    \node[elbl, blue!70!black] at (1.35, 1.72)
        {$X_1$: $q = \tfrac14$\\[-1pt](take $2$ only)};
    \node[elbl, blue!70!black] at (6.30, 2.78)
        {$X_2$: $q = 1{-}\tfrac{5s}{3}$\\[-1pt](coin on $1$)};

    \node[elbl, orange!80!black] at (2.18, 0.42)
        {$X_2$: $q = 0$\\[-1pt](skip $1$)};
    \node[elbl, orange!80!black, fill=white, fill opacity=0.92, text opacity=1,
          draw=orange!35, rounded corners=2pt, inner sep=2.5pt] at (6.30, 1.15)
        {$X_1$: $q = 1{-}\tfrac{5s}{4}$\\[-1pt](take $2$; coin on $1$)};

    \node[elbl, black!80] at (11.35, 1.75)
        {$X_3$: $q = \tfrac15$\\[-1pt](take $2$ only)};

    \begin{scope}[shift={(1.8, -3.10)}, font=\scriptsize]
        \draw[p1Edge] (0.0, 0) -- (0.65, 0)
            node[right=3pt, black] {Order $(X_1, X_2, X_3)$};
        \draw[p2Edge] (4.5, 0) -- (5.15, 0)
            node[right=3pt, black] {Order $(X_2, X_1, X_3)$};

        \draw[blue!55!black, fill=blue!6, thick, rounded corners=1.5pt]
            (0.0, -0.62) rectangle (0.35, -0.34);
        \node[right=3pt] at (0.35, -0.48) {bottleneck $t = 2$};
        \draw[red!70!black, fill=red!9, very thick, rounded corners=1.5pt]
            (4.5, -0.62) rectangle (4.85, -0.34);
        \node[right=3pt] at (4.85, -0.48) {bottleneck $t = 1$ ($1, 2 \in S$)};
    \end{scope}
\end{tikzpicture}
\caption{Subset lattice of continuation probabilities $R(S)$ for the three-item instance in Appendix~\ref{app:example}, where $s = 1 - B = (\sqrt{3}-1)/2$. Each node displays the unordered set $S$ of seen labels and its continuation probability $R(S)$, shaded blue when upper target~$2$ binds and red once both items protecting lower target~$1$ ($X_1$ and $X_2$) have appeared so that target~$1$ takes over as the bottleneck. Highlighted paths trace the orders $(X_1, X_2, X_3)$ (blue) and $(X_2, X_1, X_3)$ (orange) with conditional acceptance probabilities $q(S, i) = 1 - R(S \cup \{i\})/R(S)$: although the two orders make completely different decisions on $X_1$ and $X_2$, they converge to the identical state $\{1, 2\}$ and share the same final transition at $X_3$.}
\label{fig:three-item-lattice}
\end{figure}

\paragraph{Step-by-step trace in the fixed order $(X_1, X_2, X_3)$.}
At each prefix $S_j = \{1,\ldots,j\}$, we compute the suffix non-appearance probabilities $D_x(S_j) = \prod_{k > j}(1 - p_k(x))$, their constraint ratios $w_x(j) = D_x(S_j)/(1 - b_x)$, the continuation probability $R_j = 1/\max\{1, w_2(j), w_1(j)\}$, the bottleneck target value $t_j$ achieving the inner maximum, and the conditional acceptance probability $q(S_{j-1}, j) = 1 - R_j/R_{j-1}$:

\begin{center}
\renewcommand{\arraystretch}{1.25}
\begin{tabular}{@{}c c c c c c c c c@{}}
\hline
Step $j$ & Seen $S_j$ & $D_2(S_j)$ & $D_1(S_j)$ & $w_2(j)$ & $w_1(j)$ & $R_j$ & Bottleneck $t_j$ & $q(S_{j-1}, j)$ \\
\hline
$0$ & $\varnothing$ & $3/5$ & $0$ & $1$ & $0$ & $1$ & $2$ & --- \\
$1$ & $\{1\}$ & $4/5$ & $0$ & $4/3$ & $0$ & $3/4$ & $2$ & $1/4$ \\
$2$ & $\{1,2\}$ & $4/5$ & $4/5$ & $4/3$ & $4/(5s)$ & $5s/4$ & $1$ & $1-5s/3$ \\
$3$ & $\{1,2,3\}$ & $1$ & $1$ & $5/3$ & $1/s$ & $s$ & $1$ & $1/5$ \\
\hline
\end{tabular}
\end{center}

Reading the table step by step shows how the envelope balances waiting for~$2$ against securing~$1$:
\begin{enumerate}
    \item \emph{At item~$1$ ($X_1$):} While $X_2 \equiv 1$ is still unseen, $D_1(\{1\}) = 0$, so target~$1$ exerts \emph{no} downward pressure on $R_1$ ($w_1(1) = 0$). Only target~$2$ binds ($t_1 = 2$), setting $R_1 = 3/4$ and $q(\varnothing, 1) = 1/4$. Spending probability~$1/4$ on the highest values of $X_1$ means the policy \textbf{accepts $X_1 = 2$ with probability~$1$ and rejects $X_1 \in \{0,1\}$}. Intuitively, because a safe~$1$ is still waiting in the unseen pool, the policy refuses to settle for $X_1 = 1$.
    \item \emph{At item~$2$ ($X_2 \equiv 1$):} Once $X_2$ is about to leave the pool, only the risky item~$X_3$ remains, so $D_1(\{1,2\})$ jumps from $0$ to $4/5$. Target~$1$'s ratio jumps to $w_1(2) = \frac{4/5}{s} = \frac{4}{5s} > \frac43 = w_2(2)$: the \textbf{bottleneck shifts downward} from $t_1 = 2$ to $t_2 = 1$, pulling $R_2$ down to $5s/4$ and giving $q(\{1\}, 2) = 1 - \frac{5s/4}{3/4} = 1 - 5s/3$. The policy \textbf{accepts $X_2 = 1$ with probability $1-5s/3$} (via its tie-breaking coin) and continues past it with probability $5s/3$. Intuitively, this is the hedge: passing $X_2$ risks ending up with $X_3 = 0$, so the policy locks in $X_2 = 1$ often enough to protect target~$1$, while still preserving continuation probability $R_2 = 5s/4$ to hunt for $X_3 = 2$.
    \item \emph{At item~$3$ ($X_3$):} After the last item, $D_1(S_3) = D_2(S_3) = 1$, leaving final continuation probability $R_3 = s = 1 - B$ and $q(\{1,2\}, 3) = 1 - \frac{s}{5s/4} = \frac15 = \Prob(X_3 = 2)$. The policy \textbf{accepts $X_3 = 2$ with probability~$1$} and rejects $X_3 = 0$.
\end{enumerate}

\paragraph{Checking the guarantees.}
In this order, every realization of value~$2$ is accepted whenever reached (matching Lemma~\ref{lem:first-eligible} for upper targets), giving
\[
 \Prob(Y_P^\sigma \ge 2)
 = R_0 \cdot \frac14 + R_2 \cdot \frac15
 = \frac{1+s}{4}
 = \frac{1+\sqrt{3}}{8}
 = \frac{5(1+\sqrt{3})}{16}\, z_2
 \approx 0.854\, z_2
 \ge B z_2.
\]
Meanwhile, because the policy never accepts~$0$, it secures a value of at least~$1$ whenever it stops:
\[
 \Prob(Y_P^\sigma \ge 1) = 1 - R_3 = 1-s = B z_1.
\]
Raising $b_1$ from the flat Samuel-Cahn cap $1/2$ to $B$ lowers $R_2$ from $5/8$ to $5s/4$. The chance of securing a positive value rises from $1/2$ to $B$, while the ratio at target~$2$ remains above $B$.

\paragraph{How the same schedule $R(S)$ adapts to a different order.}
Because $R(S)$ depends only on the unordered set~$S$, the exact same formula automatically adjusts if the safe item arrives \emph{first}, in order $(X_2, X_1, X_3)$:
\begin{itemize}
    \item After $X_2$ arrives ($S_1 = \{2\}$), both $X_1$ and $X_3$ remain unseen, so $D_1(\{2\}) = \frac14\cdot\frac45 = \frac15$ gives $w_1 = \frac{1/5}{s} = \frac{1}{5s} < 1$ and $D_2(\{2\}) = \frac35$ gives $w_2 = 1$. Hence $R(\{2\}) = 1$ and $q(\varnothing, 2) = 0$: the policy \textbf{rejects $X_2 = 1$ with probability~$1$}, because $X_1$ still provides strong protection for target~$1$.
    \item Next, $X_1$ arrives ($S_2 = \{1,2\}$), reusing the exact same value $R(\{1,2\}) = 5s/4$ from the table above. Now $q(\{2\}, 1) = 1 - 5s/4$. Spending probability $1-5s/4$ on the highest realizations of $X_1$ (where $\Prob(X_1 = 2) = 1/4$ and $\Prob(X_1 = 1) = 1/2$), the policy \textbf{accepts $X_1 = 2$ with probability~$1$ and accepts $X_1 = 1$ with probability $\frac{1-5s/4-1/4}{1/2} = \frac{3-5s}{2} \approx 0.585$}.
    \item Finally, at $X_3$, $q(\{1,2\}, 3) = \frac15$ again accepts $X_3 = 2$ with probability~$1$.
\end{itemize}
Even though the decisions at $X_1$ and $X_2$ changed completely, the policy achieves the exact same tail probabilities $\Prob(Y_P^\sigma \ge 2) = \frac{1+\sqrt{3}}{8}$ and $\Prob(Y_P^\sigma \ge 1) = B z_1$.

\section{Specializing the Continuation Envelope to Samuel-Cahn's Rule}\label{app:samuel-cahn}

In this appendix, we instantiate the Continuation-Envelope Policy's Equation~\eqref{eq:reach} with the flat cap $b_x := \min\{z_x, 1/2\}$, showing that it universally recovers the classical $1/2$ guarantee and coincides identically with Samuel-Cahn's static median threshold rule~\cite{sc} whenever some target $x^* \in \mathcal{X}$ satisfies $z_{x^*} = 1/2$.

\begin{lemma}[Specialization to the median rule]\label{lem:samuel-cahn}
Fix a finite-support instance and define the Continuation-Envelope Policy $P$ via~\eqref{eq:reach} with parameters $b_x := \min\{z_x, 1/2\}$ for all $x \in \mathcal{X}$. Then:
\begin{enumerate}[label=(\roman*)]
    \item $P$ achieves $\E[u(Y_P^\sigma)] \ge \frac12 \E[u(M)]$ simultaneously for every arrival permutation $\sigma$ and every utility $u \in \cU$.
    \item If there exists a target $x^* \in \mathcal{X}$ with $z_{x^*} = \Prob(M \ge x^*) = 1/2$, then $P$ coincides with Samuel-Cahn's static median threshold rule: in every arrival order, whenever $P$ is still searching and item $i$ arrives, it accepts $i$ if and only if $X_i \ge x^*$ (almost surely, with no randomization).
\end{enumerate}
\end{lemma}

\begin{proof}
For $b_x = \min\{z_x, 1/2\}$, every target  $x$ satisfies $0 \le b_x \le z_x$ and $b_{\max} \le 1/2 < 1$. Thus Lemmas~\ref{lem:implement}--\ref{lem:first-eligible} apply to~$P$, and since $1 - b_{\max} \ge 1/2$ by definition, we have $R(S) \ge 1 - b_{\max} \ge 1/2$ for every subset $S \subseteq \{1,\ldots,n\}$.

\medskip\noindent\emph{Part~(i).}
Fix any permutation $\sigma$ and any target $x \in \mathcal{X}$.
\begin{itemize}
    \item If $z_x \le 1/2$, then $b_x = z_x$. By Lemma~\ref{lem:first-eligible}, every item of value at least $x$ is eligible almost surely, so $P$ accepts every value at least $x$ whenever it is still searching. Applying the equality case of Lemma~\ref{lem:continuation-tail}, $R_{j-1} \ge 1/2$, and the union bound on $\{M \ge x\} = \bigcup_{i=1}^n \{X_i \ge x\}$ yields
    \[
     \Prob(Y_P^\sigma \ge x)
     = \sum_{j=1}^n R_{j-1}\, p_{\sigma(j)}(x)
     \ge \frac12 \sum_{j=1}^n p_{\sigma(j)}(x)
     = \frac12 \sum_{i=1}^n p_i(x)
     \ge \frac12 z_x.
    \]
    \item If $z_x > 1/2$, then $b_x = 1/2$. Lemma~\ref{lem:eligible-prefix} gives $s_x \le 1 - b_x = 1/2$, and since $(1-s)/s$ is decreasing in $s > 0$, Lemma~\ref{lem:first-eligible} together with $R_n \ge 1/2$ yields
    \[
     \Prob(Y_P^\sigma \ge x)
     \ge R_n\,\frac{1 - s_x}{s_x}
     \ge \frac12 \cdot \frac{1/2}{1/2}
     = \frac12
     \ge \frac12 z_x.
    \]
\end{itemize}
By Lemma~\ref{lem:targets-to-utilities}, $\E[u(Y_P^\sigma)] \ge \frac12 \E[u(M)]$ holds for every $\sigma$ and every $u \in \cU$.

\medskip\noindent\emph{Part~(ii).}
Suppose $x^* \in \mathcal{X}$ satisfies $z_{x^*} = 1/2$. Because $1 - z_{x^*} = \prod_{i=1}^n (1 - p_i(x^*)) = 1/2 > 0$, every factor $1 - p_i(x^*)$ is strictly positive. Fix any subset $S \subseteq \{1,\ldots,n\}$, and write $w_x(S) := D_x(S)/(1 - b_x)$ for each target $x \in \mathcal{X}$. At $x^*$, we have $b_{x^*} = z_{x^*} = 1/2$, so
\[
 w_{x^*}(S)
 = \frac{D_{x^*}(S)}{1 - z_{x^*}}
 = \frac{\prod_{i \notin S}(1 - p_i(x^*))}{\prod_{i=1}^n(1 - p_i(x^*))}
 = \frac{1}{\prod_{i \in S}(1 - p_i(x^*))}
 \ge 1.
\]
We compare every other target $x \in \mathcal{X}$ against $x^*$:
\begin{itemize}
    \item \emph{Case $x > x^*$:} Then $z_x \le z_{x^*} = 1/2$, so $b_x = z_x$, and $p_i(x) \le p_i(x^*)$ for every $i$, implying $1 - p_i(x) \ge 1 - p_i(x^*) > 0$. Hence
    \[
     w_x(S)
     = \frac{D_x(S)}{1 - z_x}
     = \frac{1}{\prod_{i \in S}(1 - p_i(x))}
     \le \frac{1}{\prod_{i \in S}(1 - p_i(x^*))}
     = w_{x^*}(S).
    \]
    \item \emph{Case $x < x^*$:} Then $z_x \ge z_{x^*} = 1/2$, so $b_x = 1/2 = b_{x^*}$, and $p_i(x) \ge p_i(x^*)$ for every $i$, implying $D_x(S) \le D_{x^*}(S)$. Hence
    \[
     w_x(S)
     = \frac{D_x(S)}{1/2}
     \le \frac{D_{x^*}(S)}{1/2}
     = w_{x^*}(S).
    \]
\end{itemize}
Thus $w_{x^*}(S)$ attains the maximum in~\eqref{eq:reach} for every subset $S$, giving
\[
 R(S) = \frac{1}{w_{x^*}(S)} = \prod_{i \in S}\bigl(1 - p_i(x^*)\bigr).
\]
Consequently, for every $S$ and every $i \notin S$, the conditional stopping probability is
\[
 q(S, i) = 1 - \frac{R(S \cup \{i\})}{R(S)} = 1 - \bigl(1 - p_i(x^*)\bigr) = p_i(x^*) = \Prob(X_i \ge x^*).
\]
Because $X_i$ has finite support, the highest realizations of $X_i$ with total probability $\Prob(X_i \ge x^*)$ are precisely $\{X_i \ge x^*\}$. Thus $P$ accepts item $i$ whenever reached if and only if $X_i \ge x^*$.
\end{proof}

\section{Extension of Theorem~\ref{thm:main} to General Distributions} \label{sec:general}

We extend the finite-support proof of
Theorem~\ref{thm:main} to arbitrary nonnegative
distributions and simultaneously handle the endpoint
$\delta=1/2$. The key observation is that our policies
are determined by a finite-dimensional vector of
continuation probabilities, even when the item values
range over a continuum.

Enumerate the positive rational numbers as
$q_1,q_2,\dots$, choosing $q_1$ such that
$\mathbb{P}(M\ge q_1)>0$. For each $\ell\ge 1$,
define the nondecreasing discretization
\[
    \varphi_\ell(x)
    :=\sum_{a=1}^{\ell}\mathbf{1}\{x\ge q_a\},
    \qquad
    \widetilde{X}_i:=\varphi_\ell(X_i).
\]
Since $\varphi_\ell$ is nondecreasing,
$\widetilde{M}:=\max_i\widetilde{X}_i
=\varphi_\ell(M)$.
Moreover, each of the events $\{X_i\ge q_a\}$,
$a\le\ell$, corresponds to a threshold event for
$\widetilde{X}_i$.

For any admissible utility $\widetilde{u}$ on the
discretized instance, the composition
$u=\widetilde{u}\circ\varphi_\ell$ belongs to
$\mathcal{U}$, and the informed dynamic programs
for the two instances have identical Bellman
recursions. Thus, the discretized instance inherits
the informed guarantee of the original instance.

Set $\delta_\ell:=\frac{\ell}{\ell+1}\delta$,
so that $\delta_\ell<1/2$ and
$\delta_\ell\to\delta$.
Applying the finite-support proof of
Theorem~\ref{thm:main} to the discretized instance
with parameter $\delta_\ell$ gives a policy with
continuation schedule $R_\ell(S)$ and guarantee
\[
    B_\ell:=\frac12+\Phi(\delta_\ell).
\]
Running this policy on the original instance by
feeding it the discretized values
$\varphi_\ell(X_i)$ preserves the guarantee at
each threshold $q_a$, $a\le\ell$.

We may further replace its acceptance tests by
upper-tail tests on the original distributions,
while keeping the continuation schedule
$R_\ell(S)$ unchanged. To see why this cannot
hurt, fix an arrival order $\sigma$, and write
$S_j=\{\sigma(1),\dots,\sigma(j)\}$.
For any policy with continuation schedule $R$,
the probability of stopping at step $j$ with
value at least $x>0$ is at most
\[
    \min\left\{
        R(S_{j-1})\mathbb{P}(X_{\sigma(j)}\ge x),
        \ R(S_{j-1})-R(S_j)
    \right\}.
\]
The first term bounds the probability of reaching
the item and observing a value at least $x$, by
independence, while the second term is the
probability of stopping at this step.
Accepting the highest realizations, with
randomized tie-breaking if needed, attains this
bound simultaneously for every $x$.

Consequently, the upper-tail policy with schedule
$R_\ell$ satisfies
\[
    \mathbb{P}(Y^\sigma_\ell\ge q_a)
    \ge B_\ell\,\mathbb{P}(M\ge q_a)
    \qquad
    \text{for every $\sigma$ and $a\le\ell$}.
\]

Each continuation schedule belongs to the compact
set
\[
    \mathcal{R}:=
    \left\{
        R\in[0,1]^{2^n}:
        R(\emptyset)=1,\quad
        R(S\cup\{i\})\le R(S)
        \ \text{for every $S$ and $i\notin S$}
    \right\}.
\]
Hence, some subsequence of $(R_\ell)$ converges to
a schedule $R_*\in\mathcal{R}$.
Let $P$ be the upper-tail policy with schedule
$R_*$: upon reaching item $i$ after observing
the set $S$, it accepts the highest
$1-R_*(S\cup\{i\})/R_*(S)$ fraction of its
distribution, with arbitrary behavior at
unreachable states where $R_*(S)=0$.

For any fixed order $\sigma$ and threshold $x>0$,
the success probability of an upper-tail policy
with schedule $R$ is
\[
    \sum_{j=1}^n
    \min\left\{
        R(S_{j-1})\mathbb{P}(X_{\sigma(j)}\ge x),
        \ R(S_{j-1})-R(S_j)
    \right\}.
\]
This expression is continuous in $R$, including
at schedules with zero continuation probabilities.
Since $B_\ell\to B:=1/2+\Phi(\delta)$, passing to
the limit along the convergent subsequence gives
\[
    \mathbb{P}(Y_P^\sigma\ge x)
    \ge B\,\mathbb{P}(M\ge x)
\]
for every positive rational $x$ and every
arrival order $\sigma$.

For any real $x>0$, taking positive rational
thresholds increasing to $x$ gives the same
inequality for the closed upper interval
$[x,\infty)$ by continuity of probability measures.
Similarly, taking positive rational thresholds
decreasing strictly to $x\ge 0$ gives the inequality
for the open upper interval $(x,\infty)$.
Since every upper level set of a nondecreasing
utility $u\in\mathcal{U}$ is either empty or an
upper interval of one of these two forms,
layer-cake integration yields
\[
    \mathbb{E}[u(Y_P^\sigma)]
    =\int_0^\infty
        \mathbb{P}(u(Y_P^\sigma)>t)\,dt
    \ge B\int_0^\infty
        \mathbb{P}(u(M)>t)\,dt
    =B\,\mathbb{E}[u(M)].
\]
This completes the proof of
Theorem~\ref{thm:main} for general distributions,
including $\delta=1/2$.

\section{Need for Some History: Proof of Theorem~\ref{thm:fixed-threshold}}\label{sec:fixed-threshold}

Recall the class of \emph{history-independent} policies ruled out by Theorem~\ref{thm:fixed-threshold}: before arrivals begin, the policy uses the item distributions and a shared random seed to draw a table of acceptance tests, one for every pair $(t, \ell)$ of arrival position $t$ and item label $\ell$. Whenever item $\ell$ arrives at position $t$ and the policy is still searching, it applies the $(t, \ell)$ test to the item's realized value, ignoring which items arrived earlier. (This class includes randomized fixed thresholds, position-dependent thresholds, item-specific thresholds, and the option of always accepting the last item.)

To separate this class from adaptive rules, consider $m$ positive items $X_1, \ldots, X_m$ that usually take a common baseline value but occasionally spike to distinct rare prizes, together with one zero-valued item $Z$. An adaptive rule earns nearly all of the prophet's utility in every order: skip $Z$, take the first rare prize, and otherwise take the last positive item. Recognizing the last positive item requires only a single bit of history---remembering whether $Z$ has already appeared.

A random table indexed only by $(t, \ell)$ cannot tell whether $Z$ has passed, and is caught in a tug-of-war across $m+1$ orders. First, place $X_1, \ldots, X_m$ in positions $1, \ldots, m$ with $Z$ last. When no rare prize appears, avoiding reward~$0$ at the end forces the table to accept the baseline value at \emph{some} entry $(j, X_j)$. Next, swap $X_i$ and $Z$. This moves $X_i$ to the last position while leaving every \emph{other} positive item $X_j$ ($j \ne i$) at its exact same position~$j$---so the policy must apply the exact same table entries $(j, X_j)$ to them. When $X_i$ is the only item taking its high value, catching it in the last position requires those unchanged entries to reject the baseline value at \emph{every} $j \ne i$. Averaging this conflict over $i = 1, \ldots, m$ caps every random table at $1/2 + O(1/m)$. We now formally prove this.

\begin{proof}[Proof of Theorem~\ref{thm:fixed-threshold}]
Fix an integer $m \ge 2$ and set $\varepsilon := m^{-3}$. Define the $(m+1)$-item instance $I_m$ consisting of $m$ independent positive items $X_1, \ldots, X_m$ together with one deterministic item $Z \equiv 0$, where for each $i \in \{1,\ldots,m\}$,
\[
 X_i =
 \begin{cases}
  i + 1 & \text{with probability } p_i := \varepsilon^i, \\
  1     & \text{with probability } 1 - p_i.
 \end{cases}
\]
We refer to $i+1$ as item $X_i$'s \emph{high value} and $1$ as its \emph{baseline value}. Set $s := \varepsilon/(1 - \varepsilon)$. Comparing against the infinite geometric series yields two elementary bounds that we use throughout:
\begin{equation}
 \sum_{j=1}^m p_j < \sum_{j=1}^\infty \varepsilon^j = s,
 \qquad\text{and}\qquad
 \sum_{j=i+1}^m p_j < \sum_{j=i+1}^\infty \varepsilon^j = \varepsilon^i \frac{\varepsilon}{1 - \varepsilon} = s p_i
 \quad \text{for every } i \in \{1,\ldots,m\}.
 \label{eq:geom-bounds}
\end{equation}
In words, the probability that \emph{any} item takes its high value is at most $s$, and among the items capable of clearing target $i+1$, item $X_i$ is by far the most likely to do so.

\medskip\noindent\emph{Step 1: An adaptive universal rule achieving $1 - s$.}
Consider the following oblivious stopping rule: always reject $Z$, accept the first positive item whose realized value exceeds~$1$, and if all earlier positive items had value~$1$, accept the last positive item. Note that the rule can identify the last positive item simply by counting how many positive items have arrived---equivalently, given the current position $t$, it needs only a single bit of history recording whether $Z$ has already appeared (a positive item at position $t$ is the last positive item if and only if either $t = m+1$, or $t = m$ and $Z$ has not yet arrived).

Fix any arrival order $\sigma$ and let $Y$ denote this rule's stopped reward. The set of strictly positive support values of $I_m$ is $\mathcal{X} = \{1, 2, \ldots, m+1\}$.
\begin{itemize}
    \item \emph{Target $1$:} Because every positive item has value at least~$1$ and the rule always accepts some positive item, $\Prob(Y \ge 1) = 1 = \Prob(M \ge 1) \ge (1 - s)\Prob(M \ge 1)$.
    \item \emph{Target $i+1$ ($1 \le i \le m$):} Because $Z = 0$ and $X_j \le j + 1 < i + 1$ for all $j < i$, the prophet clears target $i+1$ precisely on the event $A_i := \{\exists j \ge i : X_j = j+1\}$. Let $B_i := \{X_j = 1 \text{ for all } j < i\}$ be the event that no lower-index item takes its high value. Whenever $A_i \cap B_i$ occurs, at least one item exceeds~$1$ and \emph{every} item exceeding~$1$ has value at least $i+1$, so in every arrival order the first item exceeding~$1$ yields reward at least $i+1$. Because $A_i$ and $B_i$ depend on disjoint sets of independent items, applying the union bound and~\eqref{eq:geom-bounds} gives
    \begin{align*}
     \Prob(Y \ge i+1)
     & \ge \Prob(A_i \cap B_i)
     = \Prob(A_i)\,\Prob(B_i) 
     = \Prob(M \ge i+1)\prod_{j < i}(1 - p_j) \\
     & \ge \left(1 - \sum_{j < i} p_j\right)\Prob(M \ge i+1) \\
     & \ge (1 - s) \cdot \Prob(M \ge i+1).
    \end{align*}
\end{itemize}
Since this bound holds at every target in $\mathcal{X}$ and every arrival order $\sigma$, Lemma~\ref{lem:targets-to-utilities} ensures that the adaptive rule earns at least $(1 - s)\E[u(M)]$ for every arrival order and every utility $u \in \cU$.

\medskip\noindent\emph{Step 2: What a random table must do to secure value~$1$.}
Now fix any policy defined by a random table of acceptance tests, and let $\gamma$ be its worst-case competitive ratio across all fixed arrival orders and all utilities in $\cU$. Formally, before arrivals begin, the policy draws a private random seed $W$ (independent of the item values) that determines a binary acceptance decision $a_{t,\ell}(v, W) \in \{0,1\}$ for every position $t \in \{1,\ldots,m+1\}$, item label $\ell \in \{1,\ldots,m,Z\}$, and value $v$. Whenever item $\ell$ arrives at position $t$ with value $v$ and the policy is still searching, it accepts if and only if $a_{t,\ell}(v,W) = 1$. All entries of the table may correlate arbitrarily through the shared seed $W$.

Consider first the fixed \emph{baseline order}
\[
 \sigma_0 := (X_1, X_2, \ldots, X_m, Z),
\]
in which each positive item $X_j$ arrives at position~$j$ and $Z$ arrives last at position $m+1$. Define the random subset of positive items whose baseline value~$1$ is accepted in this order:
\[
 S := \bigl\{j \in \{1,\ldots,m\} : a_{j,j}(1, W) = 1\bigr\},
 \qquad\text{and write}\qquad
 q := \Prob(S \ne \varnothing).
\]
Let $E_{\mathrm{high}} := \{\exists j \in \{1,\ldots,m\} : X_j = j+1\}$ be the event that at least one item takes its high value; by the union bound and~\eqref{eq:geom-bounds}, $\Prob(E_{\mathrm{high}}) \le \sum_{j=1}^m p_j \le s$. On the complementary event $\{S = \varnothing\} \cap E_{\mathrm{high}}^c$, every positive item $X_j$ arrives at position~$j$ with value~$1$ and is rejected (since $a_{j,j}(1,W) = 0$), leaving only $Z = 0$ at position $m+1$; hence the table finishes with reward~$0$. Equivalently, reaching target~$1$ in order $\sigma_0$ requires $\{S \ne \varnothing\} \cup E_{\mathrm{high}}$. Since $\Prob(M \ge 1) = 1$, testing the policy on order $\sigma_0$ with the threshold utility $v \mapsto \ind_{\{v \ge 1\}} \in \cU$ yields
\begin{equation}
 \gamma = \gamma\,\Prob(M \ge 1)
 \le \Prob(Y^{\sigma_0} \ge 1)
 \le \Prob(S \ne \varnothing) + \Prob(E_{\mathrm{high}})
 \le q + s.
 \label{eq:table-baseline}
\end{equation}

\medskip\noindent\emph{Step 3: What the same table must do to capture a high value.}
Next, for each $i \in \{1,\ldots,m\}$, define the fixed \emph{swapped order}
\[
 \sigma_i := (X_1, \ldots, X_{i-1}, Z, X_{i+1}, \ldots, X_m, X_i),
\]
obtained from $\sigma_0$ by exchanging $X_i$ and $Z$. Crucially, every other positive item $X_j$ ($j \ne i$) remains at its exact same position~$j$, while $Z$ sits at position~$i$ and $X_i$ arrives last at position $m+1$. Let $Y_i := Y^{\sigma_i}$ denote the table's stopped reward in order $\sigma_i$.

We upper-bound $\Prob(Y_i \ge i+1)$ by partitioning the success event $\{Y_i \ge i+1\}$ into three exhaustive cases:
\begin{enumerate}[label=(\alph*)]
    \item \emph{$X_i = 1$ (at baseline):} Because $Z = 0$ and every item $X_j$ with $j < i$ has maximum value $j + 1 < i + 1$, obtaining a reward $\ge i+1$ requires some higher-index item $X_j$ ($j > i$) to take its high value $j+1$. By the union bound and~\eqref{eq:geom-bounds}, this occurs with probability at most $\sum_{j=i+1}^m p_j \le s p_i$.
    \item \emph{$X_i = i+1$, and at least one other item $X_j$ ($j \ne i$) also takes its high value:} By independence of $X_i$ from $\{X_j : j \ne i\}$, the union bound, and~\eqref{eq:geom-bounds}, this occurs with probability at most $p_i \sum_{j \ne i} p_j \le s p_i$.
    \item \emph{$X_i = i+1$, and every other positive item $X_j$ ($j \ne i$) takes its baseline value~$1$:} In this realization, every item preceding $X_i$ has value $0$ or $1 < i+1$, so obtaining reward $\ge i+1$ requires reaching $X_i$ at position $m+1$ without stopping earlier. In particular, the policy must reject every earlier positive item $X_j$ ($j \ne i$). Since each such $X_j$ still appears at its original position~$j$ with value~$1$, its test is unchanged, forcing $a_{j,j}(1,W) = 0$ for all $j \ne i$---that is, $S \subseteq \{i\}$. (Notice that this necessity holds even if the table always accepts the last item, and stopping on $Z = 0$ at position~$i$ only yields reward~$0$.) By independence of the seed $W$ and $X_i$, the event $\{X_i = i+1\} \cap \{S \subseteq \{i\}\}$ has probability $p_i\,\Prob(S \subseteq \{i\})$.
\end{enumerate}
Summing the three upper bounds gives
\[
 \Prob(Y_i \ge i+1) \le p_i\,\Prob(S \subseteq \{i\}) + 2 s p_i = p_i\bigl(\Prob(S \subseteq \{i\}) + 2s\bigr).
\]
Because $\Prob(M \ge i+1) \ge \Prob(X_i = i+1) = p_i > 0$, testing the policy on the fixed order $\sigma_i$ with the threshold utility $v \mapsto \ind_{\{v \ge i+1\}} \in \cU$ gives $\gamma p_i \le \gamma\,\Prob(M \ge i+1) \le \Prob(Y_i \ge i+1)$, and dividing by $p_i$ yields
\begin{equation}
 \gamma \le \Prob(S \subseteq \{i\}) + 2s \qquad \text{for every } i \in \{1,\ldots,m\}.
 \label{eq:table-high}
\end{equation}

\medskip\noindent\emph{Step 4: Combining the baseline and high-value constraints.}
For any realized subset $S \subseteq \{1,\ldots,m\}$, count how many indices $i \in \{1,\ldots,m\}$ satisfy $S \subseteq \{i\}$: all $m$ indices if $S = \varnothing$, exactly one index if $|S| = 1$, and none if $|S| \ge 2$. Therefore,
\[
 \frac{1}{m}\sum_{i=1}^m \ind_{\{S \subseteq \{i\}\}}
 = \ind_{\{S = \varnothing\}} + \frac{1}{m}\ind_{\{|S| = 1\}}.
\]
Taking expectations and using $\Prob(S = \varnothing) = 1 - q$ together with $\Prob(|S| = 1) \le \Prob(S \ne \varnothing) = q$ yields
\[
 \frac{1}{m}\sum_{i=1}^m \Prob(S \subseteq \{i\})
 = 1 - q + \frac{\Prob(|S| = 1)}{m}
 \le 1 - \left(1 - \frac{1}{m}\right)q.
\]
Averaging~\eqref{eq:table-high} over $i = 1, \ldots, m$ and substituting $q \ge \gamma - s$ from~\eqref{eq:table-baseline} gives
\[
 \gamma
 \le 1 - \left(1 - \frac{1}{m}\right)q + 2s
 \le 1 - \left(1 - \frac{1}{m}\right)(\gamma - s) + 2s.
\]
Collecting the $\gamma$ terms on the left yields $\bigl(2 - \frac{1}{m}\bigr)\gamma \le 1 + \bigl(3 - \frac{1}{m}\bigr)s$. Dividing by $2 - \frac{1}{m} = \frac{2m-1}{m}$ and observing that $\frac{3 - 1/m}{2 - 1/m} \le 2$ for every $m \ge 1$ (since $3 - 1/m \le 4 - 2/m$), we conclude that
\[
 \gamma \le \frac{m}{2m-1} + 2s.
\]
As $m \to \infty$, we have $\varepsilon = m^{-3} \to 0$ and $s = \varepsilon/(1-\varepsilon) \to 0$. Thus the adaptive rule's universal guarantee $1 - s$ tends to~$1$, whereas the upper bound $\frac{m}{2m-1} + 2s$ on every random table of acceptance tests tends to~$1/2$. (Because Samuel-Cahn's median rule is itself a valid table achieving~$1/2$, the best worst-case ratio within this class tends to~$1/2$.)
\end{proof}

\section{Need for Approximation: Proof of Theorem~\ref{thm:strict-loss}}\label{sec:strict-loss}

Having seen why the history matters, we now ask how much of the informed gain an adaptive universal rule can retain. We prove Theorem~\ref{thm:strict-loss} by constructing a family of three-item instances on which every universal stopping rule loses nearly one-fifth of the informed gain.

\paragraph{Intuition for the construction.}
We design three independent items with complementary roles: a safe, moderate item~$A$ that never yields nothing and never hits the top prize, and two risky items~$B$ and~$C$ that each risk a worthless outcome in exchange for a rare jackpot of probability $O(\varepsilon)$, differing in their intermediate outcome ($C$ offers a stronger fallback than~$B$).

The tension appears when~$A$ arrives first, pitting two scenarios against each other: order~$ABC$ under a \emph{capped} utility that saturates at~$A$'s higher value (favoring locking in~$A$ immediately), and order~$ACB$ under a \emph{jackpot-heavy} utility that prizes the rare top outcome (favoring passing~$A$ to hunt for the jackpot). A universal rule observes the exact same first arrival in both scenarios and must commit to a single continuation probability; weighting the two scenarios eliminates that probability and caps the universal guarantee at $2/3$ in the limit, even if both the remaining order and the utility are revealed immediately after the decision on~$A$. An order-aware policy, by contrast, knows whether~$B$ or~$C$ arrives next: it can accept~$A$ more readily in order~$ABC$ (where~$B$ provides only a weak fallback) while passing~$A$ altogether in order~$ACB$ (where~$C$ provides a strong fallback as it hunts for the jackpot), reaching $1/\sqrt{2}$ in the limit.

\begin{proof}[Proof of Theorem~\ref{thm:strict-loss}]
Set $a := 2 - \sqrt{2}$, $b := \sqrt{2} - 1$, and $d := 1/\sqrt{2}$. Note the elementary identities
\[
 a + b = 1, \qquad
 d = 1 - \frac{a}{2} = \frac{1 + b}{2} = \frac{b}{a}, \qquad
 \frac{1}{a} = 1 + d, \qquad
 d^2 = \frac12.
\]
For $0 < \varepsilon < 1/2$, define the three-item instance $I_\varepsilon = (A, B, C)$ with independent distributions:
\[
\begin{array}{c|cccc}
  & 0 & 1 & 2 & 3 \\ \hline
 A & 0 & a & b & 0 \\
 B & 1/2 - a\varepsilon & 1/2 & 0 & a\varepsilon \\
 C & 1/2 - b\varepsilon & 0 & 1/2 & b\varepsilon
\end{array}
\]
Write $z_t := \Prob(M \ge t)$ for $t \in \{1, 2, 3\}$. Since $A \ge 1$ surely, $z_1 = 1$. By independence,
\[
 z_2 = 1 - a(1 - a\varepsilon)\!\left(\frac12 - b\varepsilon\right) \xrightarrow{\varepsilon \downarrow 0} 1 - \frac{a}{2} = d,
 \qquad
 z_3 = 1 - (1 - a\varepsilon)(1 - b\varepsilon) = \varepsilon - ab\varepsilon^2.
\]
On this support, we specify a utility $u \in \cU$ by the vector $(0, u(1), u(2), u(3))$. By the telescoping identity~\eqref{eq:telescope}, its expected value for the prophet is $u(1)z_1 + (u(2) - u(1))z_2 + (u(3) - u(2))z_3$.

\medskip\noindent\emph{Step 1: Upper bound for any universal rule ($\limsup_{\varepsilon \downarrow 0} (1/2 + g^*(I_\varepsilon)) \le 2/3$).}
Consider two scenarios that both begin with item~$A$:
\begin{itemize}
    \item \emph{Scenario 1:} Order $ABC$ with utility $u = (0, 1, 2, 2)$ (increments $1, 1, 0$).
    \item \emph{Scenario 2:} Order $ACB$ with utility $v = \bigl(0, 0, 1, 1/(a\varepsilon)\bigr)$ (increments $0, 1, 1/(a\varepsilon) - 1$; note $1/(a\varepsilon) > 1$).
\end{itemize}
First compute the optimal continuation value in each scenario if $A$ is rejected (even if both the remaining order and the utility are revealed upon rejecting $A$):
\begin{itemize}
    \item In Scenario~1, the last item $C$ has expected utility $\E[u(C)] = \frac12(2) + b\varepsilon(2) = 1 + 2b\varepsilon$. Since $2b\varepsilon < 1$, only $B = 3$ (value $u(3) = 2$) exceeds $1 + 2b\varepsilon$, so the optimal continuation value after rejecting~$A$ is
    \[
     U_\varepsilon := \E\bigl[\max\{u(B), 1 + 2b\varepsilon\}\bigr]
     = (1 - a\varepsilon)(1 + 2b\varepsilon) + 2a\varepsilon
     = 1 + (a + 2b)\varepsilon - 2ab\varepsilon^2.
    \]
    \item In Scenario~2, the last item $B$ has expected utility $\E[v(B)] = a\varepsilon \cdot \frac{1}{a\varepsilon} = 1$. At item~$C$, only $C = 3$ (value $1/(a\varepsilon) > 1$) exceeds~$1$, so the optimal continuation value after rejecting~$A$ is
    \[
     V_\varepsilon := \E\bigl[\max\{v(C), 1\}\bigr]
     = (1 - b\varepsilon) \cdot 1 + b\varepsilon \cdot \frac{1}{a\varepsilon}
     = 1 + \frac{b}{a} - b\varepsilon = \frac{1}{a} - b\varepsilon.
    \]
\end{itemize}

Now fix any universal stopping rule $P$. Because $P$ observes the same first label and realization in both scenarios, let $x := \Prob(P\text{ accepts }A\text{ and }A=1)$, $y := \Prob(P\text{ accepts }A\text{ and }A=2)$, and $r := 1 - x - y \in [0, 1]$ be the probability of continuing past~$A$. Since $x \ge 0$, we have $y \le 1 - r$. By independence of $(B, C)$ from $A$ and $P$'s step-1 randomness,
\begin{align*}
 \E\bigl[u(Y_P^{ABC})\bigr]
 &\le x + 2y + r U_\varepsilon
 = (1 - r) + y + r U_\varepsilon
 \le 2 - r + r(U_\varepsilon - 1)
 \le 2 - r + (a + 2b)\varepsilon, \\
 \E\bigl[v(Y_P^{ACB})\bigr]
 &\le y + r V_\varepsilon
 \le (1 - r) + \frac{r}{a}
 = 1 + \frac{b}{a}\,r = 1 + d r.
\end{align*}
Multiplying the first inequality by $d = b/a$ and adding the second eliminates~$r$:
\[
 d\,\E\bigl[u(Y_P^{ABC})\bigr] + \E\bigl[v(Y_P^{ACB})\bigr]
 \le 2d + 1 + d(a + 2b)\varepsilon.
\]
Meanwhile, by~\eqref{eq:telescope}, the prophet's expected utilities satisfy
\[
 \E[u(M)] = z_1 + z_2 \xrightarrow{\varepsilon \downarrow 0} 1 + d,
 \qquad
 \E[v(M)] = z_2 + \left(\frac{1}{a\varepsilon} - 1\right) z_3 \xrightarrow{\varepsilon \downarrow 0} d + \frac{1}{a} = 1 + 2d,
\]
so $d\,\E[u(M)] + \E[v(M)] \to d(1 + d) + 1 + 2d = 3d + \frac32 = \frac32(2d + 1)$ (using $d^2 = 1/2$). Any common ratio $\gamma$ achieved by $P$ in both scenarios therefore satisfies
\[
 \gamma \le \frac{2d + 1 + d(a + 2b)\varepsilon}{d\,\E[u(M)] + \E[v(M)]}.
\]
Because the right-hand side is independent of $P$ and converges to $\frac{2d + 1}{\frac32(2d + 1)} = \frac23$, we obtain $\limsup_{\varepsilon \downarrow 0} (1/2 + g^*(I_\varepsilon)) \le 2/3$.

\medskip\noindent\emph{Step 2: Upper bound for the informed rule ($\limsup_{\varepsilon \downarrow 0} (1/2 + \Delta(I_\varepsilon)) \le d$).}
Consider order $ABC$ with utility $w = (0, \sqrt{2}, 2, 1/\varepsilon)$ (increments $\sqrt{2}, 2 - \sqrt{2}, 1/\varepsilon - 2$; valid since $1/\varepsilon > 2$). By backward induction:
\begin{itemize}
    \item Reaching the last item $C$ yields $\E[w(C)] = \frac12(2) + b\varepsilon(1/\varepsilon) = 1 + b = \sqrt{2}$.
    \item At item $B$, $w(0) = 0 < \sqrt{2} = w(1) < 1/\varepsilon = w(3)$, so the continuation value entering $B$ is
    \[
     \E\bigl[\max\{w(B), \sqrt{2}\}\bigr] = (1 - a\varepsilon)\sqrt{2} + a\varepsilon \cdot \frac{1}{\varepsilon}
     = (\sqrt{2} + a) - a\sqrt{2}\,\varepsilon = 2 - a\sqrt{2}\,\varepsilon.
    \]
    \item At item $A$, since $\varepsilon < 1/2 < 1/\sqrt{2}$, we have $w(1) = \sqrt{2} < 2 - a\sqrt{2}\,\varepsilon < 2 = w(2)$, so $V_{ABC}(w) = a(2 - a\sqrt{2}\,\varepsilon) + 2b = 2 - a^2\sqrt{2}\,\varepsilon \le 2$.
\end{itemize}
By~\eqref{eq:telescope}, the prophet's expected utility satisfies
\[
 \E[w(M)] = \sqrt{2}\,z_1 + (2 - \sqrt{2})z_2 + \left(\frac{1}{\varepsilon} - 2\right)z_3
 \xrightarrow{\varepsilon \downarrow 0} \sqrt{2} + a d + 1 = \sqrt{2} + (\sqrt{2} - 1) + 1 = 2\sqrt{2}.
\]
Hence $\frac12 + \Delta(I_\varepsilon) \le \frac{V_{ABC}(w)}{\E[w(M)]} \le \frac{2}{\E[w(M)]} \to \frac{2}{2\sqrt{2}} = \frac{1}{\sqrt{2}} = d$, giving $\limsup_{\varepsilon \downarrow 0}(1/2 + \Delta(I_\varepsilon)) \le d$.

\medskip\noindent\emph{Step 3: Matching policies.}
To prove the matching lower bounds $\liminf_{\varepsilon \downarrow 0}(1/2 + \Delta(I_\varepsilon)) \ge d$ and $\liminf_{\varepsilon \downarrow 0}(1/2 + g^*(I_\varepsilon)) \ge 2/3$, we construct both the order-aware rules and the single universal rule inside one simple policy family:
\begin{itemize}
    \item Always accept value~$3$, always reject value~$0$, and always accept any positive value when the third (last) item arrives.
    \item At the first two positions, always reject $A = 1$, and randomize on the remaining intermediate outcome ($A = 2$, $B = 1$, or $C = 2$) with the conditional acceptance probabilities $p_1$ (at position~$1$) and $p_2$ (at position~$2$) listed below.
\end{itemize}
Note that every entry $p_1, p_2$ in the table lies in $[0, 1]$ (since $2a/(3 - b) \approx 0.453$, $2/(3 - b) \approx 0.773$, and $2b/(2 - b) \approx 0.522$).

\begin{center}
\renewcommand{\arraystretch}{1.15}
\begin{tabular}{@{}llcc@{\qquad}ccc@{}}
 & & \multicolumn{2}{c}{Conditional acceptance prob.} & \multicolumn{3}{c}{Limiting tail values}\\
 Order & Rule & $p_1$ & $p_2$ & $L_1$ & $L_2$ & $L_3$\\ \hline
 $ABC$ & Universal & $1/3$ & $2a/(3-b)$ & $2/3$ & $2d/3$ & $(2 + a^2)/3$\\
 $ACB$ & Universal & $1/3$ & $2/(3-b)$ & $2/3 + b/6$ & $2d/3$ & $2/3$\\[2pt]
 $ABC$ & Informed  & $1/2$ & $2b/(2-b)$ & $d$ & $1/2$ & $d$\\
 $ACB$ & Informed  & $0$ & $1$ & $3/4$ & $1/2$ & $d$\\[2pt]
 $BAC$ & Both & $0$ & $1$ & $d$ & $d$ & $a + ab$\\
 $BCA$ & Both & $0$ & $1$ & $1$ & $d$ & $1$\\
 $CAB$ & Both & $1$ & $0$ & $3/4$ & $1/2$ & $d$\\
 $CBA$ & Both & $1$ & $0$ & $1$ & $d$ & $d$
\end{tabular}
\end{center}

Here $L_k := \lim_{\varepsilon \downarrow 0} \Prob(Y^\sigma \ge k)$ for $k \in \{1, 2\}$ and $L_3 := \lim_{\varepsilon \downarrow 0} \Prob(Y^\sigma \ge 3)/\varepsilon$. To verify each row, let $R_i$ denote the probability of reaching label $i \in \{A, B, C\}$ under the zero-jackpot law ($\varepsilon = 0$, where $B \in \{0, 1\}$ and $C \in \{0, 2\}$ are uniform): multiplying $R_i$ by the acceptance probability of values at least~$k$ at item~$i$ and summing over~$i$ gives $L_1$ and $L_2$. For target~$3$, because every realization of value~$3$ is accepted whenever reached, independence and continuity of the reach probabilities give $L_3 = a R_B + b R_C$.
\begin{itemize}
    \item \emph{Universal $ABC$:} Reaching $B$ has probability $R_B = 1 - b/3 = (3 - b)/3$; stopping at $B = 1$ has probability $R_B \cdot \frac12 p_2 = a/3$, leaving $R_C = 1 - (a + b)/3 = 2/3$. Thus $L_1 = b/3 + a/3 + 1/3 = 2/3$, $L_2 = b/3 + 1/3 = (1 + b)/3 = 2d/3$, and $L_3 = a(1 - b/3) + 2b/3 = (2 + a^2)/3 > 2/3$.
    \item \emph{Universal $ACB$:} Here $R_C = (3 - b)/3$, stopping at $C = 2$ has probability $R_C \cdot \frac12 p_2 = 1/3$, and $R_B = (2 - b)/3$. Thus $L_1 = b/3 + 1/3 + (2 - b)/6 = 2/3 + b/6 > 2/3$, $L_2 = b/3 + 1/3 = 2d/3$, and $L_3 = a(2 - b)/3 + b(3 - b)/3 = 2/3$.
    \item \emph{Informed $ABC$ and $ACB$:} In $ABC$, $R_B = (2 - b)/2$, stopping at $B = 1$ has probability $b/2$, and $R_C = 1 - b = a$, giving $L_1 = b + a/2 = d$, $L_2 = (a + b)/2 = 1/2 = d^2$, and $L_3 = a(1 - b/2) + ab = a(1 + b/2) = d$. In $ACB$, $R_C = 1$ and $R_B = 1/2$, giving $L_1 = 3/4 > d$, $L_2 = 1/2 = d^2$, and $L_3 = a/2 + b = d$.
    \item \emph{Orders starting with $B$ or $C$ (Both):} In $BAC$, $R_B = R_A = 1$ and $R_C = a$, giving $L_1 = L_2 = b + a/2 = d$ and $L_3 = a(1 + b) = 2\sqrt{2} - 2 > d$. In $BCA$, $R_B = R_C = 1$ and $R_A = 1/2$, giving $L_1 = L_3 = 1$ and $L_2 = (1 + b)/2 = d$. In $CAB$, $R_C = 1$ and $R_A = R_B = 1/2$, giving $L_1 = 3/4 > d$, $L_2 = 1/2 = d^2$, and $L_3 = a/2 + b = d$. In $CBA$, $R_C = 1$ and $R_B = R_A = 1/2$, giving $L_1 = 1$, $L_2 = (1 + b)/2 = d$, and $L_3 = a/2 + b = d$.
\end{itemize}
Dividing $(L_1, L_2, L_3)$ by the limiting prophet tails $(1, d, 1)$ (noting $z_3/\varepsilon \to 1$ and $d^2 = 1/2$), every \emph{Informed} and \emph{Both} row achieves limiting tail ratios at least $d$ on all three targets, and every \emph{Universal} and \emph{Both} row achieves limiting tail ratios at least $2/3$ (since $d > 2/3$).

\medskip\noindent\emph{Step 4: Verifying consistency and computing the gap.}
To verify that the \emph{Universal} and \emph{Both} rows define a single oblivious online stopping rule, note that at step~$1$ the probability $p_1$ depends only on the first label ($1/3$ for $A$, $0$ for $B$, and $1$ for $C$), and once the second label arrives, the identity of the remaining third label---and hence the complete permutation~$\sigma$---is uniquely determined, allowing the rule to apply $p_2$ for that order.

Because there are finitely many orders and targets, taking the limit as $\varepsilon \downarrow 0$ commutes with the minimum over $(\sigma, t) \in S_3 \times \{1, 2, 3\}$. Applying Lemma~\ref{lem:targets-to-utilities} at each $\varepsilon$ therefore yields $\liminf_{\varepsilon \downarrow 0} (1/2 + \Delta(I_\varepsilon)) \ge d$ and $\liminf_{\varepsilon \downarrow 0} (1/2 + g^*(I_\varepsilon)) \ge 2/3$. Combined with Steps~1 and~2, both limits exist and equal $d = 1/\sqrt{2}$ and $2/3$, respectively. Subtracting $1/2$ from each gives
\[
 \lim_{\varepsilon \downarrow 0} \frac{g^*(I_\varepsilon)}{\Delta(I_\varepsilon)}
 = \frac{2/3 - 1/2}{1/\sqrt{2} - 1/2}
 = \frac{1/6}{(\sqrt{2} - 1)/2}
 = \frac{1 + \sqrt{2}}{3} \approx 0.8047,
\]
completing the proof.
\end{proof}

\end{document}